\documentclass[11pt,english,longbibliography]{article}
\usepackage{url}

\usepackage{draft} 
\usepackage{putex}
\usepackage{comment}

\usepackage{hyperref}

\newcommand{\conn}{\mathrm{\rm conn}}
\newcommand{\full}{\mathrm{full}}
\newcommand{\disc}{\mathrm{disc}}
\newcommand{\OO}{\mathcal O}
\newcommand{\Ft}{\mathcal F_t}
\newcommand{\FD}{\mathcal F_D}
\newcommand{\FM}{\mathcal F_{\mathrm{mix}}}\newcommand{\Gt}{\mathcal G_t}
\newcommand{\GD}{\mathcal G_D}
\newcommand{\G}[1]{\mathcal G_{#1}}

\renewcommand{\vec}[1]{\mathbf{#1}}

\usepackage{amsthm}

\makeatletter
\newcommand*{\rom}[1]{\expandafter\@slowromancap\romannumeral #1@}
\makeatother

\usepackage[utf8]{inputenc}
\usepackage{multirow}
\usepackage{verbatim}
\usepackage{prettyref}
\usepackage[numbers,sort&compress]{natbib}
\usepackage{amsmath}
\usepackage{amssymb}
\usepackage{tikz-cd}
\tikzset{commutative diagrams/row sep/huge=4cm}
\tikzset{commutative diagrams/column sep/huge=4cm}
\tikzcdset{scale cd/.style={every label/.append style={scale=#1},
    cells={nodes={scale=#1}}}}
\usepackage{lmodern}
\usepackage{tcolorbox}
\usepackage{cases}
\usepackage{bbold}
\usepackage{bm}
\usepackage{ytableau}
\usepackage{youngtab}
\usepackage{mathtools}
\usepackage{graphicx}
\usepackage[nottoc]{tocbibind}
\usepackage{mathrsfs}
\usepackage{caption}
\usepackage{subcaption}
\usepackage{cancel}
\usepackage{float}
\usepackage{tikz}

\usetikzlibrary{arrows.meta}
\usetikzlibrary{bending}
\usepackage{tikz}

\tikzset{
    Witten diagram/.style={
        execute at begin picture={
            \draw[blue, line width=1.5pt] circle[radius=\pgfkeysvalueof{/tikz/Witten/radius}];
            \path node (X){\phantom{X}};
        },
        baseline={(X.base)}
    },
    vertex/.style={circle,fill,inner sep=1.5pt,node contents={}},
    Witten/.cd,
    radius/.initial=3cm
}
\usetikzlibrary{patterns}
\usepackage{lipsum}
\usepackage{framed}
\usepackage{adjustbox}
\usepackage{mathtools}
\usepackage{braket}

 \usepackage{slashed}
\usepackage{esvect}
\usepackage{dsfont}

\usepackage{color}
\definecolor{darkgreen}{rgb}{0,0.5,0}
\definecolor{darkblue}{rgb}{0,0,0.6}
\definecolor{purple}{rgb}{0.4,.2,0.7}

\numberwithin{equation}{section}
\numberwithin{figure}{section}
\numberwithin{table}{section}

\DeclareFontShape{OT1}{cmr}{mx}{n}{<->cmr10}{}

\begin{document}

\title{\centering Cusp Sum Rules in CFTs with Line Defects}

\authors{Yagmur Erhan \worksat{\PUJ}, Simone Giombi \worksat{\PUJ}, Anurag Pendse \worksat{\PUJ}}

\institution{PUJ}{Joseph Henry Laboratories, Princeton University, Princeton, NJ 08544, USA}

\abstract{
The cusp anomalous dimension is an interesting observable which encodes non-trivial dynamical information about a line defect. The coefficients of its expansion at small cusp angles can be related to the correlation functions of displacement and tilt operators on a straight conformal line. In this paper we derive three integral identities relating the fourth-order terms in the small-angle expansion of the cusp anomalous dimension to cross-ratio integrals of displacement and tilt four-point functions. These identities provide exact sum rules which constrain the defect conformal data in terms of the cusp anomalous dimension. In perturbation theory, due to a characteristic weak-coupling enhancement of the contribution of exchanged operators with dimensions approaching certain integer values, the identities allow lower-order cusp calculations to constrain higher-order defect data. We illustrate these results for pinning-field defects in scalar and fermionic CFTs, the half-BPS Wilson line in \(\mathcal N=4\) super Yang–Mills theory, and a two-dimensional conformal interface.}

\date{}

\maketitle

\tableofcontents

\section{Introduction}

A cusp in a conformal line defect provides a simple probe of the defect CFT dynamics. Its anomalous dimension encodes information about the response of the line defect to deformations in physical space or, when the defect breaks a continuous global symmetry, in the space of internal couplings. Expanding the cusp anomalous dimension around a straight line relates an observable of the cusped defect to (integrated) correlation functions of local operators on the undeformed defect. At quadratic order, this relation determines the normalizations of the two-point functions of the protected operators associated to the deformations. In this paper we develop the corresponding relations at quartic order and use them to constrain the operator product expansion (OPE) data of conformal line defects.

The operators that generate these deformations have a universal origin. Broken transverse translations give rise to the displacement operator $D_i$, whose dimension on a line is fixed to $\Delta_D=2$ by the stress-tensor Ward identity~\cite{Billo:2016cpy}
\begin{equation}\label{eq:displacementwardidentity}
	\partial_{\mu} T^{\mu\nu}=\delta_{\gamma}^{d-1}n_i^\nu D^i\,.
\end{equation}
If the defect also breaks a continuous internal symmetry, the associated current Ward identities contain tilt operators $t_a$ of dimension $\Delta_t=1$~\cite{Drukker:2022pxk} 
\begin{equation}
	\partial_\mu J_a^{\mu}=\delta_{\gamma}^{d-1}t_a\,.
\end{equation}
Therefore, displacement operators are associated to geometric deformations of the line, while tilts are associated with changes in its internal orientation. The fact that $D_i$ and $t_a$ have protected dimensions does not make their correlation functions trivial: the four-point functions contain nontrivial information about the spectrum and OPE coefficients of unprotected defect operators. They therefore provide a natural setting in which to relate the geometry of a defect to its local conformal data.
\begin{figure}[h!]
	\centering
	\includegraphics[width=0.5\linewidth]{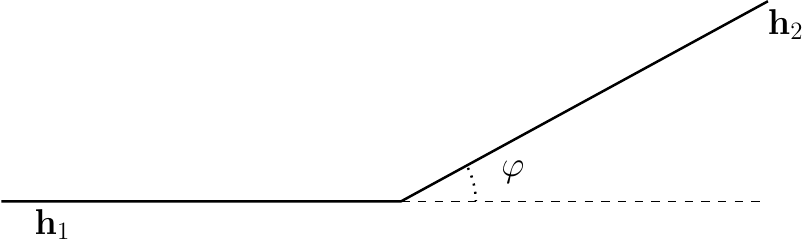}
	\caption{Cusp at angle $\varphi$ with different defect couplings on the two arms. The cusp angle in internal space is given by $\cos\theta=\frac{{\bf h}_1\cdot {\bf h}_2}{|{\bf h}_1| |{\bf h}_2|}$.}
	\label{fig:cuspdiag}
\end{figure}

We consider a conformal line defect in a Euclidean CFT and deform it into two rays meeting at a cusp, with relative geometric angle $\varphi$, with $\varphi=0$ denoting the straight line. When an internal orientation is available, the two rays may also differ by an angle $\theta$, see Fig.~\ref{fig:cuspdiag}. For example, a coupling to a vector of scalar fields can select a direction in an $O(N_s)$ symmetry space. The action of the CFT with the line defect can be written as
\begin{equation}
S = S_{\rm bulk}+S_{\rm defect}(\varphi,\theta)\,.
\end{equation} 
The expansion of the defect action at small angles (i.e. near the conformal straight line with uniform internal couplings) contains the displacement and tilt operators in a universal way\footnote{For a general parametrization $x^{\mu}(\tau)$ of the defect, the linearized change in the action under a small local deformation $\delta x(\tau)$ in space and $\delta \theta(\tau)$ in internal space is given by $\delta S_{\rm defect}=\int d\tau \, |\dot x|\left[\delta x_{\perp}^i D^i(\tau)+\delta\theta^a(\tau)t^a(\tau)\right]$. }
\begin{equation}
S_{\rm defect}(\varphi,\theta)
=S_{\rm straight~def.}
+\varphi\int_0^\infty \mathrm{d}\tau\,\tau D(\tau)
+\theta\int_0^\infty \mathrm{d}\tau\,t(\tau)
+O(\varphi^2,\varphi\theta,\theta^2).
\end{equation}
Here $D$ and $t$ denote the components along the chosen deformation
directions. The factor of $\tau$ reflects the transverse displacement
$\delta x(\tau)=\varphi\tau$. The omitted nonlinear terms are important at higher
orders and will be treated explicitly in Section~2.

The logarithmic term in the normalized defect partition function defines the generalized cusp anomalous dimension,
\begin{equation}
\log\frac{Z_{\mathrm{cusp}}(\varphi,\theta)}{Z_{\mathrm{CFT}}}
=-\Gamma(\varphi,\theta)\log\frac{L}{\mu}+\cdots,
\label{eq:cuspdef}
\end{equation}
where $L$ and $\mu$ are infrared and ultraviolet length scales, respectively.
This observable is familiar for Wilson lines \cite{Polyakov:1980ca,Korchemsky:1992xv} and also arises for pinning-field defects in critical scalar and fermionic theories~\cite{Correa:2012at,Cuomo:2024psk,Giombi:2025evu}.

The near-straight (small-angle) expansion of the cusp anomalous dimension takes the form
\begin{align}
\Gamma(\varphi,\theta)
={}&-\frac{C_D}{12}\varphi^2+\frac{C_t}{2}\theta^2
+\frac{\Gamma^{(4,0)}}{4!}\varphi^4
+\frac{\Gamma^{(2,2)}}{2!\,2!}\varphi^2\theta^2
+\frac{\Gamma^{(0,4)}}{4!}\theta^4
+\cdots,
\label{eq:angexp}
\end{align}
with $\Gamma^{(m,n)}=\partial_\varphi^m\partial_\theta^n\Gamma|_{\varphi=\theta=0}$ and
\begin{equation}
\langle D_i(\tau)D_j(0)\rangle=\frac{C_D\delta_{ij}}{\tau^4},
\qquad
\langle t_a(\tau)t_b(0)\rangle=\frac{C_t\delta_{ab}}{\tau^2}.
\end{equation}
Thus $\Gamma^{(2,0)}=-C_D/6$ and $\Gamma^{(0,2)}=C_t$~\cite{Correa:2012at,Cuomo:2024psk,Giombi:2025evu}. The fourth derivatives in~(\ref{eq:angexp}) probe the next level of defect data: connected four-point functions of displacements, tilts, and their mixed correlators.

Our main results are three cusp sum rules that make this statement precise. We choose one transverse direction and one broken internal direction, writing the corresponding operators as $D$ and $t$. For ordered points $\tau_1<\tau_2<\tau_3<\tau_4$, define
\begin{equation}
\langle O_1(\tau_1)O_2(\tau_2)O_3(\tau_3)O_4(\tau_4)\rangle_c
=\mathcal K_{1234}\,\cG_{1234}(x),
\qquad
x=\frac{\tau_{12}\tau_{34}}{\tau_{13}\tau_{24}},
\end{equation}
where $\tau_{ij}=|\tau_i-\tau_j|$ and
\begin{equation}
\mathcal K_{1234}
=\frac{1}{\tau_{12}^{\Delta_1+\Delta_2}\tau_{34}^{\Delta_3+\Delta_4}}
\left(\frac{\tau_{24}}{\tau_{14}}\right)^{\Delta_1-\Delta_2}
\left(\frac{\tau_{14}}{\tau_{13}}\right)^{\Delta_3-\Delta_4}.
\end{equation}
The functions $\cG$ are connected reduced correlators with the physical operator normalizations retained; in particular, no factors of $C_t$ or $C_D$ have been divided out. Writing $\cG_t=\cG_{tttt}$ and $\cG_D=\cG_{DDDD}$, the identities are
\begin{align}
\Gamma^{(0,4)}
&=4\int_0^1dx\,\frac{\log x}{x^2}\,\cG_t(x),
\label{eq:tilt}\\[3pt]
\Gamma^{(4,0)}
&=\frac1{15}\int_0^1dx\,
\frac{\frac32+2(x^2-x+1)\log x}{x^4}\,\cG_D(x),
\label{eq:displacement}\\[3pt]
\Gamma^{(2,2)}
&=-\frac29\int_0^1dx\,
\Bigg[\log x\left(
\frac{\cG_{DDtt}(x)}{x^2}
+\frac{\cG_{DtDt}(x)+\cG_{DttD}(x)}{x^3}
\right)\notag\\[-2pt]
&\hspace{36mm}
+\frac{1-x}{x^4}\left(x^2\cG_{DtDt}(x)+\cG_{DDtt}(x)\right)\Bigg].
\label{eq:mixed}
\end{align}
The displacement identity applies in cases without an internal symmetry; the tilt and mixed identities require the corresponding broken continuous symmetry. The integrals above may require careful regularization and analytic continuation, as discussed in detail in Sections~2 and~3. 

The four-tilt relation appeared before (in a slightly different but equivalent form) in the study of the half-BPS Maldacena--Wilson line in $\mathcal N=4$ super Yang--Mills theory \cite{Cavaglia:2022qpg,Cavaglia:2022yvv}. Integrated four-point constraints were used there to strengthen the conformal bootstrap and extract perturbative OPE data~\cite{Cavaglia:2022qpg}, and a derivation based on conformal perturbation theory was subsequently given in~\cite{Cavaglia:2022yvv}. Here we derive the tilt cusp relation in a broader setting, valid for a general line defect in CFT, and further obtain the displacement and mixed cusp identities ~(\ref{eq:displacement}) and~(\ref{eq:mixed}), which to our knowledge have not appeared before.

The relation between a deformation and an integrated correlator requires care. The nonlinear completion of the deformation introduces additional local terms, and coincident insertions produce ultraviolet divergences. Our derivation keeps track of these contributions and uses identities associated with global rotations and conformal transformations to eliminate the auxiliary deformation coefficients. The result depends only on the cusp derivatives and the connected correlators of tilts and displacements appearing above. This construction is closely related to the integrated constraints obtained from the geometry of defect conformal manifolds~\cite{Drukker:2022pxk}, from nonlinearly realized ambient conformal symmetry~\cite{Gabai:2025zcs}, and from broken Ward identities or defect soft theorems~\cite{Girault:2025kzt}. Those symmetry constraints also play a role in our derivation. The cusp identities provide additional constraints that relate the integrated correlators to the cusp anomalous dimension $\Gamma(\varphi,\theta)$.

The integral identities also admit a nonperturbative formulation directly in terms of defect OPE data. 
For four identical operators $A$, where $A=t$ or $D$, the full correlator -- including both connected and disconnected contributions -- and normalized by $C_A^2$, has the OPE expansion
\begin{equation}
G^{\mathrm{full}}_{AAAA}(x)
=1+\sum_{\mathcal O\ne\mathbf1}a^A_{\mathcal O}\,g_{\Delta_{\mathcal O}}(x),
\qquad
a^A_{\mathcal O}=C_{AA\mathcal O}^{\,2},
\qquad
g_\Delta(x)=x^\Delta\,{}_2F_1(\Delta,\Delta;2\Delta;x),
\label{eq:intro-ope}
\end{equation}
where the OPE coefficients refer to unit-normalized operators. As shown in Section~3, inserting this OPE decomposition into the integral identities, after appropriately subtracting the disconnected contribution which is part of the full correlator, allows one to derive spectral sum rules relating OPE data to the cusp anomalous dimension. For example, in the case of the tilt, we find the exact sum rule 
\begin{equation}
\sum_{\mathcal O\ne\mathbf1}a^t_{\mathcal O}\,W_t(\Delta_{\mathcal O})
=4\log2-\mathcal F_t,
\qquad
W_t(\Delta)=\frac{1+\mathcal C_\Delta\log4}{2\mathcal C_\Delta^2}\,
g'_\Delta\!\left(\tfrac12\right),
\label{eq:intro-tilt-spectral}
\end{equation}
where $\mathcal C_\Delta=\Delta(\Delta-1)$, the prime denotes differentiation with respect to $x$, and we define the normalized cusp coefficient
\begin{equation}
\mathcal F_t=\frac{\Gamma^{(0,4)}}{4C_t^2}\,.
\end{equation}
The ``weights" $W_t(\Delta_{\cal O})$ arise from integrating the conformal block times the $\log(x)/x^2$ kernel appearing in the identity (\ref{eq:tilt}). 
The displacement and mixed identities give analogous spectral constraints with weights expressible through conformal blocks and their first derivatives at $x=1/2$. These formulas provide constraints at finite coupling that can be combined with the usual crossing equations in the defect conformal bootstrap. The use of integrated constraints in the Wilson-line bootstrap~\cite{Cavaglia:2022qpg} can therefore be extended to the three cusp identities we derive in this paper.

Note that, for a reflection-positive defect, the tilt OPE squares $a^t_{\mathcal O}$ are nonnegative. The explicit weight $W_t(\Delta)$ is positive for $\Delta>0$ (away from its pole at $\Delta=1$). Equation~(\ref{eq:intro-tilt-spectral}) therefore implies $\mathcal F_t<4\log2$. Combining it with the soft identity $\int_0^1dx\,G_{t,\mathrm{\rm conn}}(x)/x^2=0$, where $G_{t,\mathrm{\rm conn}}=\cG_t/C_t^2$, strengthens this bound, as shown in Section~3. The corresponding combination of the displacement cusp and soft identities also has positive spectral weights. Together they give the constraints
\begin{equation}
\mathcal F_t<\log2,\qquad
\mathcal F_D<\frac56+\frac53\log2,
\label{eq:intro-cusp-bounds}
\end{equation}
where $\mathcal F_D=15\Gamma^{(4,0)}/C_D^2$. 
These bounds use positivity of the analytically continued weights for nonidentity exchanges with $\Delta>0$, away from their genuine poles, with a finite set of potential low-dimension exchanges treated by 
analytic continuation, as discussed in more detail below. We do not claim that these bounds are optimal. In fact, in the interacting examples we consider in this paper, both normalized cusp coefficients ${\cal F}_t$ and ${\cal F}_D$ are nonpositive in the regimes where the calculations are controlled. Whether additional crossing or symmetry constraints imply stronger bounds, in particular nonpositivity, remains an interesting question.

The spectral formulation also explains a central perturbative feature of the sum rules: they can access conformal data beyond the order at which the four-point function is explicitly known. The reason is a noncommutativity between perturbative expansion and integration over the OPE endpoints, referred to as the ``weak coupling anomaly" in~\cite{Cavaglia:2022qpg}. To see the mechanism, let $\mathcal I(\Delta)$ denote the appropriate integrated block weight in one of these spectral relations. If it has a pole at $\Delta=k$, an exchanged operator with $\Delta_{\mathcal O}=k+\gamma_{\mathcal O}$ contributes a term of the form
\begin{equation}
a_{\mathcal O}\mathcal I(\Delta_{\mathcal O})
\sim \frac{a_{\mathcal O}}{\gamma_{\mathcal O}^{\,m}},
\label{eq:anomaly}
\end{equation}
where $m$ is the pole order,  and $a_{\mathcal O}$ the squared OPE coefficient or product of OPE coefficients appropriate to that channel. Small anomalous dimensions can therefore enhance contributions that are suppressed in the correlator at fixed cross ratio. For example, a double pole together with $a_{\mathcal O}=\mathcal{O}(\epsilon^2)$ and $\gamma_{\mathcal O}=\mathcal{O}(\epsilon)$ gives an $\mathcal{O}(1)$ contribution to a normalized cusp sum rule. Its next term can depend on OPE data that enter the unintegrated correlator only at $\mathcal{O}(\epsilon^3)$.

This effect provides a practical means of extracting higher-order defect data from lower-order calculations. We implement it by subtracting the relevant OPE contributions before expanding, integrating the remainder perturbatively, and adding back the subtracted terms with their dimensions kept unexpanded until after integration and analytic continuation. Depending on the specific identity and the allowed exchanges, the resulting relations determine individual OPE coefficients or constrain weighted sums of data from several operators. 

We illustrate the method in several settings. For pinning-field defects in Yukawa CFTs and in the critical $O(N)$ model, we combine cusp data~\cite{Cuomo:2024psk,Giombi:2025evu} with perturbative defect correlators~\cite{Gimenez-Grau:2022czc,Barrat:2023ivo}. The tilt identity constrains the next correction to a scalar OPE coefficient, while the displacement and mixed identities give relations among the data of low-dimension exchanges. In the $O(N)$ specialization, the tilt result reproduces the coefficient obtained using symmetry-based constraints in~\cite{Girault:2025kzt}.

For the half-BPS Wilson line in planar $\mathcal N=4$ super Yang--Mills theory, we test the identities at weak and strong coupling using available cusp, correlator, and spectral data~\cite{Cavaglia:2022qpg,Cavaglia:2022yvv,Ferrero:2021bsb,Grabner:2020nis}. The weak-coupling tilt example recovers a known higher-order anomalous dimension, while the displacement and mixed relations constrain further combinations of defect data. At strong coupling, the known four-point functions provide strong checks of the different identities and of the regularization prescription we use to evaluate the integrals. We also discuss the case of interfaces in two-dimensional CFT, where the four-point function of displacement operators as well as the cusp anomalous dimension have a universal form \cite{Lauria:2023uca, Cuomo:2024psk}, and the displacement identity (\ref{eq:displacement}) can be verified exactly. 

The paper is organized as follows. Section~2 derives the tilt, displacement, and mixed cusp sum rules. Section~3 first derives the nonperturbative spectral formulations and their positivity consequences, then develops the weak coupling anomaly and its applications to the examples described above. The appendices collect various technical details for the derivation of the integrated correlator identities, a review and rederivation of the symmetry-based constraints using our approach, and the required data for the Yukawa and critical $O(N)$ models.

\section{Deriving the Cusp Sum Rules}\label{sec:cadderi}
In this section, we present the explicit derivation of the fourth-order cusp identities. The strategy is to evaluate the same relative deformation in two equivalent configurations, which we call the ``asymmetric" and ``symmetric" configurations, see Figures \ref{fig:cuspdiagtiltasym}, \ref{fig:cuspdiagtiltsym}, \ref{fig:cuspdiagdispasym}, \ref{fig:cuspdiagdispsym}, \ref{fig:cuspdiagmixedasym},\ref{fig:cuspdiagmixedsym}. In the asymmetric configuration, only one ray is deformed. In the symmetric configuration, the two rays are deformed by opposite half-angles. The cusp anomalous dimension depends on their relative orientation, so both configurations determine the same function $\Gamma(\varphi,\theta)$.

A crucial point is that, beyond linear order, a deformation couples not only to the tilt and displacement operators but also to additional irrelevant defect operators (such as the the ``longitudinal" scalar in the case of pinning field defects and the 1/2-BPS Wilson line in ${\cal N}=4$ SYM). Their contributions enter through integrated three-point functions with coefficients that are not necessarily known individually. We evaluate these terms in a common prescription and identify the same combination in the two cusp configurations. Comparing the resulting expressions eliminates the contribution of the irrelevant operators and leaves a relation involving only the cusp anomalous dimension and connected four-point functions of tilt and displacement operators. We apply this procedure to internal rotations, geometric deformations, and their mixture.

For the explicit calculations in the symmetric cusp setup, we will find it convenient to normalize the partitition function of the cusp by the straight uniform defect partition functions corresponding to the directions and couplings defined by each half ray. In other words, we use the definition
\begin{equation}
	-\log\frac{Z_{\mathbf{h}_1\mathbf{h}_2}(\varphi,\theta)}{\sqrt{Z_{\mathbf{h}_1\mathbf{h}_1}(0,0)Z_{\mathbf{h}_2\mathbf{h}_2}(0,0)}}=\Gamma(\varphi,\theta)\log\frac{L}{\mu}+\dots
\label{normalized-Z}
\end{equation}
This is the natural definition when one maps the problem to the cylinder \cite{Cuomo:2024psk}. But one can also use the same definition in flat space, since the denominator does not contribute to the logarithmic divergence and hence it does not modify the result for the cusp anomalous dimension. On the other hand, expanding numerator and denominator in powers of the deformation parameters, one gets partial cancellation of several integrals, making the calculation easier. This normalization is not essential,  but we find it convenient in practice for the calculations in the symmetric cusp setup (for the asymmetric cusp, it does not yield useful simplifications and we will not use it). 

Let us start by summarizing our notations and conventions. We take $\varphi$ to be the cusp angle in space, and $\theta$ the internal rotation angle, with the undeformed line at $\varphi=\theta=0$. The angular derivatives $\Gamma^{(m,n)}$ are defined by $\Gamma(\varphi,\theta)=\sum_{m,n}\frac{\Gamma^{[m,n]}}{m!n!}\,\varphi^m \theta^n$, see eq.~(\ref{eq:angexp}) For the calculation in the asymmetric configuration it is convenient to use $\mathbf{t}=\tan\varphi$ and $\mathbf{s}=\sin\theta$, and to write
\begin{equation}
\Gamma(\varphi,\theta)=\sum_{m,n}\frac{\Gamma^{[m,n]}}{m!n!}\,\mathbf{t}^m \mathbf{s}^n .\label{eq:fulltrigexp}
\end{equation}
For the symmetric calculation we instead use $\widetilde{\mathbf{t}}=\tan(\varphi/2)$ and $\widetilde{\mathbf{s}}=\sin(\theta/2)$, and write
\begin{equation}
\Gamma(\varphi,\theta)=\sum_{m,n}\frac{\Gamma^{\{m,n\}}}{m!n!}\,
\widetilde{\mathbf{t}}^{\,m}\widetilde{\mathbf{s}}^{\,n}.\label{eq:halfangexp}
\end{equation}
The round, square, and curly brackets therefore label three expansions of the same function, rather than three different observables. We can easily derive relations among them from their definition. For instance, we have 
\begin{equation}
\begin{aligned}
\Gamma^{(0,4)}&=\Gamma^{[0,4]}-4\Gamma^{[0,2]},&
\Gamma^{(4,0)}&=\Gamma^{[4,0]}+8\Gamma^{[2,0]},\\
\Gamma^{(2,2)}&=\Gamma^{[2,2]},&
\Gamma^{\{2,2\}}&=16\Gamma^{[2,2]}.
\label{Gamma-rel}
\end{aligned}
\end{equation}

Suppressing for simplicity the fixed internal and transverse indices selected by the deformation, the two-point functions are
\begin{equation}
\langle t(\tau_1)t(\tau_2)\rangle=\frac{C_t}{|\tau_{12}|^{2\Delta_t}},
\qquad
\langle D(\tau_1)D(\tau_2)\rangle=\frac{C_D}{|\tau_{12}|^{2\Delta_D}},
\qquad \Delta_t=1,\quad\Delta_D=2.\label{2.7}
\end{equation}
Here $\tau_{ij}=\tau_j-\tau_i$. The three-point coefficients are defined by
\begin{equation}
\langle \mathcal{O}_1(\tau_1)\mathcal{O}_2(\tau_2)\mathcal{O}_3(\tau_3)\rangle
=\frac{\sqrt{C_{\mathcal{O}_1}C_{\mathcal{O}_2}C_{\mathcal{O}_3}}\,C_{123}}
{|\tau_{12}|^{\Delta_1+\Delta_2-\Delta_3}
 |\tau_{23}|^{\Delta_2+\Delta_3-\Delta_1}
 |\tau_{13}|^{\Delta_1+\Delta_3-\Delta_2}}.\label{2.8}
\end{equation}
All four-point functions denoted by $\mathcal G$ in this section are connected and contain the two-point normalizations. For ordered points $\tau_1<\tau_2<\tau_3<\tau_4$, define
\begin{equation}
x=\frac{\tau_{12}\tau_{34}}{\tau_{13}\tau_{24}},\qquad 0<x<1.\label{2.10}
\end{equation}
Then
\begin{equation}
\langle t_1t_2t_3t_4\rangle_c=
\frac{\Gt(x)}{\tau_{12}^{2\Delta_t}\tau_{34}^{2\Delta_t}},
\qquad
\langle D_1D_2D_3D_4\rangle_c=
\frac{\GD(x)}{\tau_{12}^{2\Delta_D}\tau_{34}^{2\Delta_D}}.\label{2.9}
\end{equation}
For mixed correlators we use
\begin{align}
\langle \mathcal{O}_1\mathcal{O}_2\mathcal{O}_3\mathcal{O}_4\rangle_c
&=K(\tau_i)\,\G{1234}(x),\label{2.11}\\
K(\tau_i)&=\frac{1}{\tau_{12}^{\Delta_1+\Delta_2}\tau_{34}^{\Delta_3+\Delta_4}}
\left(\frac{\tau_{24}}{\tau_{14}}\right)^{\Delta_1-\Delta_2}
\left(\frac{\tau_{14}}{\tau_{13}}\right)^{\Delta_3-\Delta_4}.\label{2.12}
\end{align}
The subscripts on $\mathcal G$ specify the operator ordering. Thus $\G{DDtt}$, $\G{DtDt}$, and $\G{DttD}$ denote distinct orderings with their corresponding kinematic prefactors. 

The integrated correlators we encounter in the derivations contain both short-distance singularities and an infrared divergence due to the fact that we work with infinite lines. In \cite{Cavaglia:2022qpg}, the UV divergences were regulated using a hard UV cutoff. While this approach is 
manageable for the case of pure tilt deformations, it becomes increasingly cumbersome in practice when dealing with displacement and mixed identities. In our derivations, we will adopt a more convenient regulator, defined by shifting the dimension of the protected operators by an amount $-\delta$, while including a factor of $\mu^{-\delta}$ for each insertion. In this scheme, $\mu$ plays the role of the UV scale, and the cusp anomalous dimension is extracted from the coefficient of $\log(L/\mu)$, where $L$ is the IR cutoff.  After separating an overall scale $u$, the typical integral we encounter has the form
\begin{equation}
\mu^{-n\delta}\int_0^L du\,u^{n\delta-1}
=\frac{(L/\mu)^{n\delta}}{n\delta}
=\frac{1}{n\delta}+\log\frac{L}{\mu}+O(\delta),
\label{eq:scale-int}
\end{equation}
where we evaluate the integral by analytic continuation and expand it near $\delta=0$. The cusp anomalous dimension is then extracted from the coefficient of the logarithm, with the sign convention
$\log Z_{\mathrm{normalized}}=-\Gamma\log(L/\mu)+\cdots$.

For the three-point integrals involving the irrelevant operators $\mathcal{O}_n$ that appear in the general deformed defect action, we use $\mu$ as a short-distance cutoff and integrate over the position of $\mathcal{O}_n$ first, following the same prescription as in \cite{Cavaglia:2022qpg}. The general three-point integrals we encounter have the schematic form
\begin{equation}
	\mu^{\Delta-1}\int d\tau_1d\tau_2d\tau_3 \frac{f_1(\tau_3)f_2(\tau_1)f_2(\tau_2)}{|\tau_3-\tau_1|^{\Delta}|\tau_3-\tau_2|^{\Delta}|\tau_1-\tau_2|^{2-2\delta-\Delta}}
\end{equation}
where $\Delta$ is the dimension of $\mathcal{O}_n$, and $\delta$ comes from the regulator shift to the dimension of the 
protected insertion. 
The contributions relevant for the cusp anomalous dimension come from the behavior of the integral in the regions where $\tau_3$ (the position of $\mathcal{O}_n$) approaches the protected insertions at $\tau_1$ or $\tau_2$. Extracting these contributions reduces these terms to two-point integrals over $\tau_1$ and $\tau_2$, which we then evaluate using the analytic $\delta$ regulator introduced above. 

As we will see in the derivations below, after choosing an operator ordering and separating an overall scale integral, the four-point integrals reduce to a cross-ratio integral. The remaining integrations can be expressed in terms of 
the following integrals
\begin{equation}
I_{k,l,m}^{(n,\Delta)}(x)=x^{-n}\int_0^1\dd y\,
y^{1-n+k}(1-y)^{1-n+l}
\bigl[x+(1-x)y\bigr]^{n-2\Delta+m}.\label{2.3}
\end{equation}
This can be evaluated in terms of Euler's Beta function and hypergeometric functions as
\begin{equation}
\begin{split}
I_{k,l,m}^{(n,\Delta)}(x)
={}&x^{m-2\Delta}B(2-n+k,2-n+l)\\
&\times{}_2F_1\!\left(2-n+k,2\Delta-n-m;
4-2n+k+l;1-\frac1x\right).
\end{split}\label{2.4}
\end{equation}
In the calculations below, we will need the case $n=2\Delta-2\delta$, for which we define
$I_{k,l,m}^{(\Delta)}\equiv I_{k,l,m}^{(2\Delta-2\delta,\Delta)}$. The explicit expansions  near $\delta=0$ of the needed integrals are collected in App.\ref{app:aapIbl}, including cases in which the indices depend on $\delta$.
Appendix \ref{App:AppB} gives the changes of variables and the reduction to the master integrals above for each  or each operator ordering. The ``soft identities" of \cite{Girault:2025kzt,PhysRevD.109.L061701,Drukker:2022pxk}, which are needed to eliminate some terms in our derivation, are collected in Appendix C, where we also rederive them independently using our approach and regularization scheme. In the following subsections, we turn to the 
details of the derivation of the identities in the case of internal space, real space, and mixed deformations.

\subsection{Tilt Cusp Sum Rule }\label{sec:cuspcalctilt}
\begin{figure}[h!]
	\centering
	\includegraphics[width=0.8\linewidth]{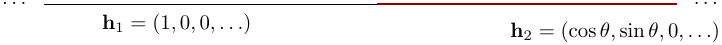}
	\caption{In the asymmetric setup for the tilt operator calculation, we turn on an internal space deformation that sets the cusp angle to be $\theta$, on one arm of the defect. The other arm is left undeformed.}
	\label{fig:cuspdiagtiltasym}
\end{figure}

\begin{figure}
	\centering
	\includegraphics[width=0.8\linewidth]{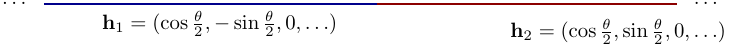}
	\caption{In the symmetric setup for the tilt operator calculation, we turn on an internal space deformation that sets the cusp angle to be $\theta$, on both arms of the defect. One arm has an internal space coupling of $\frac{\theta}{2}$ while the other has a coupling of $-\frac{\theta}{2}$.}
	\label{fig:cuspdiagtiltsym}
\end{figure}

In this subsection, we present the derivation of the fourth-order identity corresponding to purely internal space deformations. As explained above, we will consider two setups, the asymmetric one in Fig.\ref{fig:cuspdiagtiltasym} and the symmetric one in Fig.\ref{fig:cuspdiagtiltsym}, and eliminate the contribution of the irrelevant operators by comparing the results in the two setups.  
Let us start from the asymmetric setup. In this case, the general deformation action can be written as
\begin{equation}
	\delta S = \int_0^\infty d\tau \Bigg(\mu^{-\delta}\mathbf{s}t(\tau)+\sum_{n,k\geq2}b_{n,k}\mu^{\Delta_n-1}\mathbf{s}^{k}\mathcal{O}_n(\tau)\Bigg)
\end{equation}
where we used the shorthand $\mathbf{s}=\sin\theta$, and the coefficients $b_{n,k}$ encode the contributions of the irrelevant operators $\mathcal{O}_n$ which appear at non-linear orders in the deformation parameter.  
As a warmup, we first perform the calculation to second order in $s$. In this asymmetric setup, we obtain\footnote{The ellipses on the right hand side indicate non logarithmic terms that do not contribute to the cusp anomalous dimension.}
\begin{equation}\label{eq:zerotwocalc}
	\frac{\mu^{-2\delta}}{2}\int d\tau_1d\tau_2 \langle t(\tau_1)t(\tau_2)\rangle=-\Gamma^{[0,2]}\log\frac{L}{\mu}+\ldots
\end{equation}
The factor of $\frac{1}{2}$ on the LHS of Eq.(\ref{eq:zerotwocalc}) comes from the fact that using a sharp IR cutoff $0<\tau_i <L$ on the half-line is essentially equivalent to working on an interval, and the integration then picks up a logarithmic divergence from both endpoints. These give equal contributions, therefore we can extract the logarithmic divergence due to the physical cusp at the origin by including a factor of $1/2$ on the LHS of the above equation.\footnote{One way to think about this is to imagine some configuration of the positions we are integrating over near the cusp at the origin. The domain of integration includes that exact configurations appropriately reflected to be near the endpoint at the large IR cutoff $L$. This means that we effectively see logarithmic contributions from two ``cusps", like in the interval calculations done in \cite{Cavaglia:2022yvv}. Since these contributions are equal, we can simply remove them with a factor of half.} To compute the integral, we can first reduce it to the ordered domain $0<\tau_1<\tau_2<L$, and then introduce a scale variable by $\tau_1 = u \tau_2$
\begin{equation}\label{eq:tiltasym2pt}
\begin{aligned}
&\frac{\mu^{-2\delta}}{2}\int_0^L d\tau_1d\tau_2 \langle t(\tau_1)t(\tau_2)\rangle
=\mu^{-2\delta} C_t \int_0^L d\tau_2 \tau_2^{2\delta-1} \int_0^1 du (1-u)^{2\delta-2}\\
&=\frac{C_t (L/\mu)^{2\delta}}{\delta(2\delta-1)}
=-C_t\Big(\frac{1}{2\delta}+\log\frac{L}{\mu}+\mathcal{O}(\delta)\Big)
\end{aligned}
\end{equation}
Thus, we obtain
\begin{equation}\label{eq:cad2dasym}
	\Gamma^{[0,2]}=C_t
\end{equation}
Converting from trigonometric variable to the angles, we simply have $\Gamma^{[0,2]}=\Gamma^{(0,2)}$, hence we obtain the previously known relation $\Gamma^{(0,2)}=C_t$. 

We can now move on to the computation of the fourth-order deformation. Using the definition of the cusp anomalous dimension in Eq.~(\ref{eq:cuspdef}), we have
\begin{equation}
	\begin{split}
		\Gamma^{[0,4]}\log\frac{L}{\mu}+\ldots=\lim_{\delta\rightarrow0}&\frac{12}{2}\sum_{n}b_{n,2}\mu^{\Delta_n-1-2\delta}\int d\tau_1d\tau_2d\tau_3 \langle t(\tau_1)t(\tau_2)\mathcal{O}_{n}(\tau_3)\rangle\\&-\frac{\mu^{-4\delta}}{2}\int d\tau_1d\tau_2d\tau_3d\tau_4 \langle t(\tau_1)t(\tau_2)t(\tau_3)t(\tau_4) \rangle_c
	\end{split}
\end{equation}
Here, the prefactors have a factor of $\frac{1}{2}$ in order to account for the fact that the full integrals would effectively account for two cusps due to IR cutoff, as explained earlier, while we are concerned with only the cusp at the origin. We begin with the computation of the integrated three point function. 
In the regularization scheme described above, after performing the integration over the position of $\mathcal{O}_n$ we obtain
\begin{equation}
	\frac{1}{2}\mu^{\Delta_n-1-2\delta}\int d\tau_1d\tau_2d\tau_3 \langle t(\tau_1)t(\tau_2)\mathcal{O}_{n}(\tau_3)\rangle=\frac{2C_tC_{tt\mathcal{O}_n}\mu^{-2\delta}}{\Delta_n-1}\int d\tau_1d\tau_2 \frac{1}{(\tau_1-\tau_2)^{2-2\delta}}
\end{equation}
Performing the integral as in (\ref{eq:tiltasym2pt}), we obtain
\begin{equation}\label{eq:tiltasymthreept}
	\frac{1}{2}\mu^{\Delta_n-1-2\delta}\int d\tau_1d\tau_2d\tau_3 \langle t(\tau_1)t(\tau_2)\mathcal{O}_{n}(\tau_3)\rangle=-\frac{4C_tC_{tt\mathcal{O}_n}}{\Delta_n-1}\log\frac{L}{\mu}+\dots
\end{equation}
Including the sum over all of the $\mathcal{O}_n$ operators, we can write 
\begin{equation}
	\frac{1}{2}\sum_{n}b_{n,2}\mu^{\Delta_n-1-2\delta}\int d\tau_1d\tau_2d\tau_3 \langle t(\tau_1)t(\tau_2)\mathcal{O}_{n}(\tau_3)\rangle=-I_{\rm 3pt}^{\rm tilt}\log\frac{L}{\mu}+\ldots
\end{equation}
where we defined
\begin{equation}
	I_{\rm 3pt}^{\rm tilt}=\sum_{n}b_{n,2}\frac{4C_tC_{tt\mathcal{O}_n}}{\Delta_n-1}\,.
\end{equation}

Next, we can consider the contribution of the four point function of the tilt operators. We have
\begin{equation}
	\frac{1}{2}\int d\tau_1d\tau_2d\tau_3d\tau_4 \langle t(\tau_1)t(\tau_2)t(\tau_3)t(\tau_4) \rangle_c=12\mu^{-4\delta}\int_{0<p<q<r<s} dpdqdrds\frac{\mathcal{G}_t(x)}{(q-p)^n(s-r)^n}
\end{equation} 
where $n=2-2\delta$, $x=\frac{(q-p)(s-r)}{(r-p)(s-q)}$, and we have reduced the integral over an ordered domain, which greatly simplifies the calculation. 
After performing two of the integrations, we obtain (see App.\ref{App:AppB1} for more details) the result:
\begin{equation}
	\frac{1}{2}\int d\tau_1d\tau_2d\tau_3d\tau_4 \langle t(\tau_1)t(\tau_2)t(\tau_3)t(\tau_4) \rangle_c=12\mu^{-4\delta}\int_0^Lds s^{-1+4\delta}\int_0^1dx\mathcal{G}_t(x)\frac{I_{0,0,0}^{(1)}(x)}{-1+4\delta}
\end{equation}
where $I_{0,0,0}^{(1)}(x)$ is one of the master integrals defined in (\ref{2.3}). After extracting its expansion near $\delta=0$, we finally obtain
\begin{equation}
	\frac{1}{2}\int d\tau_1d\tau_2d\tau_3d\tau_4 \langle t(\tau_1)t(\tau_2)t(\tau_3)t(\tau_4) \rangle_c=-12\log(L/\mu) \int_0^1dx\frac{\mathcal{G}_t(x)}{x^2}\Big(\frac{1}{\delta}+\log x\Big)
\end{equation}
Not that the coefficient of the $\frac{1}{\delta}$ pole is $\int_0^1dx\frac{G_t(x)}{x^2}$, which precisely vanishes using 
the soft sum rule \cite{Cavaglia:2022qpg, Girault:2025kzt}
\begin{equation}
	\int_0^1dx\frac{\mathcal{G}_t(x)}{x^2}=0
\end{equation}
Putting the calculated components together, we find that 
the fourth-order coefficients in the small angle expansion of the cusp anomalous dimension is equal to
\begin{equation}\label{eq:cadtiltasym}
	\Gamma^{[0,4]}=-12I_{\rm 3pt}^{\rm tilt}+12\int_0^1dx\frac{\mathcal{G}_t(x)}{x^2}\log x
\end{equation}

In order to eliminate the 3-point contributions, we now perform the analogous calculation in the symmetric setup. The deformed action in this case can be written as
\begin{equation}
	\begin{split}
		\delta S =& \int_0^\infty d\tau \Bigg(\mu^{-\delta}\tilde{\mathbf{s}}t(\tau)+\sum_{n,k\geq2}b_{n,k}\mu^{\Delta_n-1}\tilde{\mathbf{s}}^{k}\mathcal{O}_n(\tau)\Bigg)\\&+\int_{-\infty}^0 d\tau \Bigg(-\mu^{-\delta}\tilde{\mathbf{s}}t(\tau)+\sum_{n,k\geq2}b_{n,k}\mu^{\Delta_n-1}(-\tilde{\mathbf{s}})^{k}\mathcal{O}_n(\tau)\Bigg)
	\end{split}
\end{equation}
where we define $\tilde{\mathbf{s}}=\sin\frac{\theta}{2}$.  As before, let us first perform the calculation to second order in the deformation, as a consistency check. 
After normalizing by the straight uniform line contributions as in (\ref{normalized-Z}), we have
\begin{equation}
	\frac{\Gamma^{\{0,2\}}}{2}\log\frac{L}{\mu}+\ldots =2\mu^{-2\delta}\int_{-\infty}^{0}d\tau_1 \int_0^{\infty}d\tau_2\langle t(\tau_1)t(\tau_2)\rangle
\end{equation}
We can change variables $\tau_1\rightarrow-\tau_1$ to make both the integrals from $0$ to infinity (strictly speaking, the integrals are cut off at the IR regulator $L$). This gives us
\begin{equation}
	\frac{\Gamma^{\{0,2\}}}{2}\log\frac{L}{\mu}+\ldots =2\mu^{-2\delta}\int_{0}^{\infty}d\tau_1 \int_0^{\infty}d\tau_2\langle t(-\tau_1)t(\tau_2)\rangle
\end{equation} 
Note that in this case, we do not need to include an extra factor of 1/2.\footnote{Here, we do not have the issue of seeing logarithmic divergences at the endpoints associated to the IR cutoff.  Since at least one point being integrated over lies on the other side of the origin relative to the others, we cannot find equivalent configurations near both cusps. In fact, as one point goes to infinity, the contribution to the integrated correlator vanishes.} This integral can be computed exactly to give\footnote{Here, we use a change of variables to $R=\tau_1+\tau_2$ and $\tau_1=\lambda R$ in order to extract a scale integral over $R$.}
\begin{equation}\label{eq:tiltsym2pt}
	\frac{\Gamma^{\{0,2\}}}{2}\log\frac{L}{\mu}+\ldots =2C_t\Big(\frac{1}{2\delta}+\log\frac{L}{\mu}+\mathcal{O}(\delta)\Big)
\end{equation}
Thus, we obtain
\begin{equation}
	\frac{\Gamma^{\{0,2\}}}{2}=2C_t
\end{equation}
Since we have the relation $\frac{\Gamma^{\{0,2\}}}{2}=2\Gamma^{[0,2]}$
we obtain, as in the asymmetric setup, the expected relation
\begin{equation}
	\Gamma^{[0,2]}=\Gamma^{(0,2)}=C_t
\end{equation}

Next, we move on to the fourth derivative of the cusp anomalous dimension in this setup. We have
\begin{equation}
	\begin{split}
		\frac{1}{24}\Gamma^{\{0,4\}}\log\frac{L}{\mu}+\ldots=&\frac{2\mu^{-4\delta}}{3}\int_{-\infty}^{0} d\tau_1 \int_0^{\infty} d\tau_2d\tau_3d\tau_4\langle t(\tau_1)t(\tau_2)t(\tau_3)t(\tau_4)\rangle_c\\&-2\sum_n b_{n,2}\mu^{\Delta_n-1-2\delta}\int_{-\infty}^{0}d\tau_1\int_{0}^{\infty}d\tau_2\int_{-\infty}^{\infty}d\tau_3\langle t(\tau_1)t(\tau_2)\mathcal{O}_n(\tau_3)\rangle
	\end{split}
\end{equation}
As before, we first analyze the integrated three point function. Upon performing the integral over the position of the irrelevant operator, we obtain
\begin{equation}
	\int_{-\infty}^{0}d\tau_1\int_{0}^{\infty}d\tau_2\int_{-\infty}^{\infty}d\tau_3\langle t(\tau_1)t(\tau_2)\mathcal{O}_n(\tau_3)\rangle=\frac{4C_tC_{tt\mathcal{O}_n}\mu^{-2\delta}}{\Delta_n-1}\int_{-\infty}^{0}d\tau_1\int_{0}^{\infty}d\tau_2\frac{1}{(\tau_1+\tau_2)^{2-2\delta}}
\end{equation}
Here, we have performed a variable change of the positions of the tilt operators make it clear that the left over integral is just the integrated two point function. Computing the integral as above, we find
\begin{equation}
	\int_{-\infty}^{0}d\tau_1\int_{0}^{\infty}d\tau_2\int_{-\infty}^{\infty}d\tau_3\langle t(\tau_1)t(\tau_2)\mathcal{O}_n(\tau_3)\rangle=\frac{4C_tC_{tt\mathcal{O}_n}}{\Delta_n-1}\log\frac{L}{\mu}+\dots
\end{equation}
Thus, we see that the three-point contribution involves the same coefficient $I_{\rm 3pt}^{\rm tilt}$ appearing in the asymmetric setup calculation
\begin{equation}
	\sum_n b_{n,2}\mu^{\Delta_n-1-2\delta}\int_{-\infty}^{0}d\tau_1\int_{0}^{\infty}d\tau_2\int_{-\infty}^{\infty}d\tau_3\langle t(\tau_1)t(\tau_2)\mathcal{O}_n(\tau_3)\rangle=I_{\rm 3pt}^{\rm tilt}\log\frac{L}{\mu}+\dots
\end{equation}
Moving on to the computation of the integrated four point function, we have
\begin{equation}
	\mu^{-4\delta}\int_{-\infty}^{0} d\tau_1 \int_0^{\infty} d\tau_2d\tau_3d\tau_4\langle t(\tau_1)t(\tau_2)t(\tau_3)t(\tau_4)\rangle_c=6\mu^{-4\delta}\int_{p>0,0<q<r<s} dpdqdrds\frac{\mathcal{G}_t(x)}{(p+q)^{n}(s-r)^n}
\end{equation}
Upon performing the integrations (see App.\ref{App:AppB1} for details), we obtain
\begin{equation}
	\begin{split}
		\mu^{-4\delta}\int_{-\infty}^{0} d\tau_1 \int_0^{\infty} d\tau_2d\tau_3d\tau_4\langle t(\tau_1)&t(\tau_2)t(\tau_3)t(\tau_4)\rangle_c\\&=6\mu^{-4\delta}\int_0^Ldss^{-1+4\delta}\int_0^1dx\mathcal{G}_t(x)\frac{I_{1-4\delta,0,-1+4\delta}^{(1)}(x)-I_{0,0,0}^{(1)}(x)}{-1+4\delta}
	\end{split}
\end{equation}
We can use the expansions of the integral blocks near $\delta=0$ to extract the coefficient of $\log \frac{L}{\mu}$, which gives us the final result
\begin{equation}
	\mu^{-4\delta}\int_{-\infty}^{0} d\tau_1 \int_0^{\infty} d\tau_2d\tau_3d\tau_4\langle t(\tau_1)t(\tau_2)t(\tau_3)t(\tau_4)\rangle=6\log\frac{L}{\mu}\int_0^1dx\frac{\mathcal{G}_t(x)}{x^2}\log x+\dots
\end{equation}
Putting everything together, the result of the calculation in the symmetric setup gives us
\begin{equation}\label{eq:cadtiltsym}
\frac{\Gamma^{\{0,4\}}}{24}=-2I_{\rm 3pt}+4\int_0^1dx\frac{\mathcal{G}_t(x)}{x^2}\log x
\end{equation}
Using the relation
\begin{equation}
	\frac{\Gamma^{\{0,4\}}}{24}=\frac{2}{3}\Gamma^{[0,4]}-2\Gamma^{[0,2]}=\frac{2}{3}\Gamma^{[0,4]}-2C_t
\end{equation}
we obtain 
\begin{equation}
\Gamma^{[0,4]} = 3C_t -3I_{\rm 3pt}+6\int_0^1dx\frac{\mathcal{G}_t(x)}{x^2}\log x
\label{eq:cadtiltsym1}
\end{equation}
Combining this result with the one in (\ref{eq:cadtiltasym}) obtained from the asymmetric setup, we can eliminate the three-point contribution and obtain our final result
\begin{equation}\label{eq:cadtilttrig}
	\Gamma^{[0,4]}=4C_t+4\int_0^1dx\frac{\mathcal{G}_t(x)}{x^2}\log x\,.
\end{equation}
In terms of the small angle expansion coefficients defined in  (\ref{eq:angexp}), using (\ref{Gamma-rel}) this can be written as 
\begin{equation}\label{eq:cadtiltang}
	\Gamma^{(0,4)}=4\int_0^1dx\frac{\mathcal{G}_t(x)}{x^2}\log x\,.
\end{equation}

\subsection{Displacement Cusp Sum Rule }\label{sec:cuspcalcdisp}
\begin{figure}[h!]
	\centering
	\includegraphics[width=0.8\linewidth]{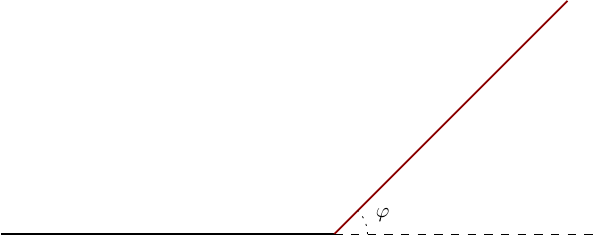}
	\caption{In the asymmetric setup for the displacement operator calculation, we turn on an real space deformation that sets the cusp angle to be $\varphi$, on one arm of the defect. The other arm is left undeformed.}
	\label{fig:cuspdiagdispasym}
\end{figure}

\begin{figure}
	\centering
	\includegraphics[width=0.8\linewidth]{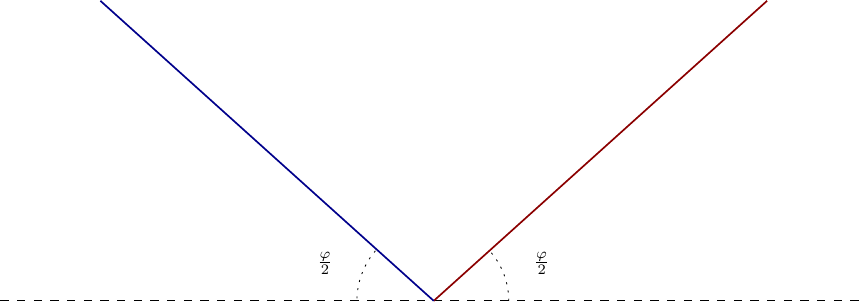}
	\caption{In the symmetric setup for the displacement operator calculation, we turn on an real space deformation that sets the cusp angle to be $\varphi$, on both arms of the defect. One arm has a real space orientation of $\frac{\varphi}{2}$ while the other has real space orientation of $-\frac{\varphi}{2}$.}
	\label{fig:cuspdiagdispsym}
\end{figure}

In this subsection, we consider a purely real-space deformation, and derive the corresponding integrated 
correlator identity involving the displacement four-point function. As in the tilt case discussed previously,  we consider two setups, the asymmetric one in Fig.\ref{fig:cuspdiagdispasym} and the symmetric one in Fig.\ref{fig:cuspdiagdispsym}. Combining the two setups will allows us as before to eliminate the contribution 
of three-point integrals involving the additional operators appearing in the deformed defect action. 

Let us start with the asymmetric case. We parametrize the defect on the deformed arm as $(\tau,\mathbf{t}\tau)$ where $\mathbf{t}=\tan\varphi$, and the deformed defect action can be written in general as
\begin{equation}\label{eq:defacdispasym}
	\delta S=\int_0^\infty d\tau \Bigg(\sqrt{1+\mathbf{t}^2}\Big(\mu^{-\delta}\mathbf{t}\tau D(\tau)+\sum_{n,k\geq2}b_{n,k,k}\mu^{\Delta_n-1-k}\mathbf{t}^{k}\tau^k\mathcal{O}_n(\tau)\Big)+\sum_{n,k\geq2}b_{n,k,0}\mu^{\Delta_n-1}\mathbf{t}^{k}\mathcal{O}_n(\tau)\Bigg)
\end{equation}
The last sum originates from the non-trivial $|\dot{x}|$ factor in the line measure and encode contributions from $(|\dot{x}|-1)\mathcal{L}_{0}$ where $\mathcal{L}_0$ is the undeformed defect Lagrangian. 

At second order in the deformation, we find
\begin{equation}
	\Gamma^{[2,0]}\log\frac{L}{\mu}+\ldots =-\frac{\mu^{-2\delta}}{2}\int_0^\infty d\tau_1 \int_0^\infty d\tau_2 \tau_1\tau_2\langle D(\tau_1)D(\tau_2)\rangle
\end{equation}
The factor of $\frac{1}{2}$ extracts the contribution of a single cusp, as in Eq.(\ref{eq:zerotwocalc}). Proceeding as before to evaluate the integral and extract its logarithmic term, we obtain
\begin{equation}
	\Gamma^{[2,0]}\log\frac{L}{\mu}+\ldots =-\frac{C_D}{6}\Big(\frac{1}{2\delta}+\log\frac{L}{\mu}+\mathcal{O}(\delta)\Big)
\end{equation}
Thus, we obtain the expected relation 
\begin{equation}\label{eq:caddispasym2pt}
	\Gamma^{[2,0]}=\Gamma^{(2,0)}=-\frac{C_D}{6}
\end{equation}
To fourth order in the deformation, Eq.(\ref{eq:defacdispasym}) contains integrated two, three and four point functions
\begin{equation}
	\begin{split}
		\Gamma^{[4,0]}\log\frac{L}{\mu}+\ldots=&-\frac{12\mu^{-2\delta}}{2}\int_0^\infty d\tau_1 d\tau_2 \tau_1\tau_2\langle D(\tau_1)D(\tau_2)\rangle\\&+\frac{12}{2}\sum_{n,m=0,2}b_{n,2,m}\mu^{\Delta_n-m-1-2\delta}\int_0^\infty d\tau_1d\tau_2d\tau_3 \tau_1\tau_2\tau_3^m\langle D(\tau_1)D(\tau_2)\mathcal{O}_n(\tau_3)\rangle\\&-\frac{\mu^{-4\delta}}{2}\int_0^\infty d\tau_1d\tau_2d\tau_3d\tau_4 \tau_1\tau_2\tau_3\tau_4\langle D(\tau_1)D(\tau_2)D(\tau_3)D(\tau_4)\rangle_c
	\end{split}
\end{equation}
The two point contribution can be inherited from the previous second derivative calculation, and gives
\begin{equation}
	-\frac{12\mu^{-2\delta}}{2}\int_0^\infty d\tau_1 d\tau_2 \tau_1\tau_2\langle D(\tau_1)D(\tau_2)\rangle=-2C_D\log\frac{L}{\mu}+\dots
\end{equation}
There are two three-point contributions, corresponding to $m=0,2$. As before, we perform the $\tau_3$ integral first and extract the logarithmic scale integral. For the $m=0$ contribution, this gives
\begin{equation}
	\begin{split}
		&\frac{1}{2}\mu^{\Delta_n-1-2\delta}
		\int_0^\infty d\tau_1\,d\tau_2\,d\tau_3\,
		\tau_1\tau_2
		\langle D(\tau_1)D(\tau_2)\mathcal{O}_n(\tau_3)\rangle
		\\
		&\quad =
		\frac{4C_D C_{DD\mathcal{O}_n}\mu^{-2\delta}}
		{\Delta_n-1}
		\int_0^\infty d\tau_1\,d\tau_2\,
		\frac{\tau_1\tau_2}
		{(\tau_1-\tau_2)^{4-2\delta}}=\frac{4C_{D}C_{DD\mathcal{O}_n}}{6(\Delta_n-1)}\log\frac{L}{\mu}+\dots
	\end{split}
\end{equation}
Similarly, for the $m=2$ contribution we obtain
\begin{equation}
	\begin{split}
		\frac{1}{2}\mu^{\Delta_n-3-2\delta}&\int_0^\infty d\tau_1d\tau_2d\tau_3 \tau_1\tau_2\tau_3^2\langle D(\tau_1)D(\tau_2)\mathcal{O}_n(\tau_3)\rangle\\&=\frac{2C_DC_{DD\mathcal{O}_n}\mu^{-2\delta}}{\Delta_n-3}\int_0^\infty d\tau_1d\tau_2\frac{\tau_1\tau_2}{(\tau_2-\tau_1)^{4-2\delta}}\Big(1+\frac{8\Delta_n\tau_1\tau_2}{(\tau_2-\tau_1)^2}+\frac{(\Delta_n^2-3\Delta_n)(\tau_1^2+\tau_2^2)}{(\tau_2-\tau_1)^2}\Big)
	\end{split}
\end{equation}
where we evaluated these two integrals via setting the ordering $\tau_2>\tau_1$ and introducing the dimensionless scale variable $\lambda$ so that $\tau_1=\lambda\tau_2$ and $0<\lambda<1$. The $\tau_2$ integral then isolates the overall logarithmic scale dependence $\log(L/ \mu)$ while the remaining $\lambda$ integral gives the $\Delta_n$-dependent coefficients. Thus, summing over all operators $\mathcal{O}_n$, we see that the three point contribution to $\Gamma^{[4,0]}$ involves the combination 
\begin{equation}
	I_{\rm 3pt}^{\rm displ.}=\sum_{n}b_{n,2,0}\frac{2C_DC_{DD\mathcal{O}_n}}{3(\Delta_n-1)}+\sum_{n}b_{n,2,2}\frac{4C_DC_{DD\mathcal{O}_n}}{\Delta_n-3}\Big(\frac{4}{3}-\frac{8\Delta_n}{15}+\frac{\Delta_n^2-3\Delta_n}{10}\Big)
\label{I3pt-displ}
\end{equation}
We will see that the same combination appears in the symmetric setup calculation, allowing us to eventually eliminate it. 

For the connected four point contribution, permutation symmetry allows us to restrict the ordered region 
\begin{equation}
	\begin{split}
		\frac{\mu^{-4\delta}}{2}\int_0^\infty d\tau_1d\tau_2d\tau_3d\tau_4 \tau_1\tau_2\tau_3\tau_4\langle D(\tau_1)&D(\tau_2)D(\tau_3)D(\tau_4)\rangle_c\\&=12\mu^{-4\delta}\int_{0<p<q<r<s} dpdqdrds\frac{\mathcal{G}_D(x)pqrs}{(q-p)^n(s-r)^n}
	\end{split}
\end{equation}
where $n=4-2\delta$ and $x=\frac{(q-p)(s-r)}{(r-p)(s-q)}$. The details for this calculation are given in App.\ref{App:AppB2}. The logarithmic contribution of this integral is found to be
\begin{equation}
	\begin{split}
		-12\log\frac{L}{\mu}\int_0^1dx\frac{79x^2-64x+79+30(x^2-x+1)\log x}{900x^4}\mathcal{G}_D(x)
	\end{split}
\end{equation}
Putting all the components together, we obtain the relation
\begin{equation}
	\Gamma^{[4,0]}=-2C_D+12I_{\rm 3pt}^{\rm displ.}+12\int_0^1dx\frac{79x^2-64x+79+30(x^2-x+1)\log x}{900x^4}\mathcal{G}_D(x)
\end{equation}
We can simplify this by using the Displacement soft sum rule \cite{Girault:2025kzt,Gabai:2025zcs}  
\begin{equation}
\int_0^1dx\frac{(1-x+x^2)}{x^4}\mathcal{G}_D(x)=0
\end{equation}
to obtain
\begin{equation}\label{eq:cadasymfourthdisp}
	\Gamma^{[4,0]}=-2C_D+12I_{\rm 3pt}^{\rm displ.}+\int_0^1dx\frac{x^2+1+2(x^2-x+1)\log x}{5x^4}\mathcal{G}_D(x)
\end{equation}
We now repeat the calculation in the symmetric set up of Fig.\ref{fig:cuspdiagdispsym}.
We parametrize the two arms as $(\tau,-\tilde{\mathbf{t}}\tau)$ for $\tau<0$, and $(\tau,\tilde{\mathbf{t}}\tau)$ for $\tau>0$, where $\tilde{\mathbf{t}}=\tan\frac{\varphi}{2}$. The deformed action can now be written as
\begin{equation}\label{eq:defacdispsym}
	\begin{split}
		\delta S =&\int_{-\infty}^0 d\tau \Bigg(\sqrt{1+\tilde{\mathbf{t}}^2}\Big(-\mu^{-\delta}\tilde{\mathbf{t}}\tau D(\tau)+\sum_{n,k\geq2}b_{n,k,k}\mu^{\Delta_n-1-k}(-\tilde{\mathbf{t}})^{k}\tau^k\mathcal{O}_n(\tau)\Big)+\sum_{n,k\geq2}b_{n,k,0}\mu^{\Delta_n-1}(-\tilde{\mathbf{t}})^{k}\mathcal{O}_n(\tau)\Bigg)\\&+\int_0^\infty d\tau \Bigg(\sqrt{1+\tilde{\mathbf{t}}^2}\Big(\mu^{-\delta}\tilde{\mathbf{t}}\tau D(\tau)+\sum_{n,k\geq2}b_{n,k,k}\mu^{\Delta_n-1-k}\tilde{\mathbf{t}}^{k}\tau^k\mathcal{O}_n(\tau)\Big)+\sum_{n,k\geq2}b_{n,k,0}\mu^{\Delta_n-1}\tilde{\mathbf{t}}^{k}\mathcal{O}_n(\tau)\Bigg)
	\end{split} 
\end{equation}
As before, let us start from the second order in the deformation parameter. 
We have
\begin{equation}
	\frac{\Gamma^{\{2,0\}}}{2}\log\frac{L}{\mu}+\ldots =2\mu^{-2\delta}\int_{-\infty}^{0}d\tau_1\int_0^\infty d\tau_2 \tau_1\tau_2\langle D(\tau_1)D(\tau_2)\rangle
\end{equation}
which gives
\begin{equation}\label{eq:caddispsym2pt}
	\frac{\Gamma^{\{2,0\}}}{2}=-\frac{C_D}{3}
\end{equation}
Since we have $\frac{\Gamma^{\{2,0\}}}{2}=2\Gamma^{[2,0]}$, we see that Eq.(\ref{eq:caddispasym2pt}) and Eq.(\ref{eq:caddispsym2pt}) agree. We now move on to the fourth order deformation. From the deformed action given in Eq.(\ref{eq:defacdispsym}), we obtain
\begin{equation}
	\begin{split}
		\dots+\frac{\Gamma^{\{4,0\}}}{24}\log\frac{L}{\mu}=&2\mu^{-2\delta}\int_{-\infty}^{0}d\tau_1\int_0^\infty d\tau_2\tau_1\tau_2\langle D(\tau_1)D(\tau_2)\rangle\\&-2\sum_{n,m=0,2}b_{n,2,m}\mu^{\Delta_n-1-m}\int_{-\infty}^0d\tau_1\int_0^\infty d\tau_2 \int_{-\infty}^\infty d\tau_3 \tau_1\tau_2\tau_3^m\langle D(\tau_1)D(\tau_2)\mathcal{O}_{n}(\tau_3)\rangle\\&+\frac{2\mu^{-4\delta}}{3}\int_{-\infty}^0 d\tau_1\int_0^\infty d\tau_2d\tau_3d\tau_4\tau_1\tau_2\tau_3\tau_4\langle D(\tau_1)D(\tau_2)D(\tau_3)D(\tau_4)\rangle_c
	\end{split}
\end{equation}

After the change of variables $\tau_1\rightarrow-\tau_1$, the integrated two point term, from Eq.(\ref{eq:caddispsym2pt}), gives
\begin{equation}
	2\mu^{-2\delta}\int_{-\infty}^{0}d\tau_1\int_0^\infty d\tau_2\tau_1\tau_2\langle D(\tau_1)D(\tau_2)\rangle=-\frac{C_D}{3}\log\frac{L}{\mu}+\dots
\end{equation}
We evaluate the $m=0,2$ contributions from the integrated three point identically with the method we've outlined and we find
\begin{equation}
	\sum_{n,m=0,2}b_{n,2,m}\mu^{\Delta_n-1-m}\int_{-\infty}^0d\tau_1\int_0^\infty d\tau_2 \int_{-\infty}^\infty d\tau_3 \tau_1\tau_2\tau_3^m\langle D(\tau_1)D(\tau_2)\mathcal{O}_{n}(\tau_3)\rangle=-I_{\rm 3pt}^{\rm displ.}\log\frac{L}{\mu}+\dots
\end{equation}
where $I_{\rm 3pt}^{\rm displ.}$ is the same combination defined in (\ref{I3pt-displ}). 

The four point contribution is evaluated by permuting the three insertions on the same side of the cusp. As shown in App.\ref{App:AppB2}, we obtain
\begin{equation}
	\begin{split}
		\frac{2\mu^{-4\delta}}{3}\int_{-\infty}^0 d\tau_1\int_0^\infty& d\tau_2d\tau_3d\tau_4\tau_1\tau_2\tau_3\tau_4\langle D(\tau_1)D(\tau_2)D(\tau_3)D(\tau_4)\rangle_c\\&=4\log\frac{L}{\mu}\int_0^1dx\frac{32x^2-32x+47+30(x^2-x+1)\log x}{900x^4}\mathcal{G}_D(x)+\dots
	\end{split}
\end{equation}
Using the relation
\begin{equation}
	\frac{\Gamma^{\{4,0\}}}{24}=\frac{2}{3}\Gamma^{[4,0]}+4\Gamma^{[2,0]}=\frac{2}{3}\Gamma^{[4,0]}-\frac{2}{3}C_D
\end{equation}
the final result of the symmetric setup calculation is
\begin{equation}\label{eq:cadsymfourthdisp}
	\frac{2}{3}\Gamma^{[4,0]}=\frac{C_D}{3}+2I_{\rm 3pt}+4\int_0^1dx\frac{32x^2-32x+47+30(x^2-x+1)\log x}{900x^4}\mathcal{G}_D(x)
\end{equation}

Combining Eq.(\ref{eq:cadasymfourthdisp}) and Eq.(\ref{eq:cadsymfourthdisp}) allows us to cancel the term involving the $I_{\rm 3pt}^{\rm displ.}$. Using the soft sum rule $\int_0^1dx\frac{1-x+x^2}{x^4}\mathcal{G}_D(x)=0$ to further simplify the result, we obtain
\begin{equation}\label{eq:caddispfourthderi}
	\Gamma^{[4,0]}=\frac{4}{3}C_D+\frac{1}{15}\int_0^1dx\frac{\frac{3}{2}+2(x^2-x+1)\log x}{x^4}\mathcal{G}_D(x)
\end{equation}
In terms of the angular coefficients in (\ref{eq:angexp}), this gives our final result 
\begin{equation}\label{eq:caddispfourthderiang}
	\Gamma^{(4,0)}=\frac{1}{15}\int_0^1dx\frac{\frac{3}{2}+2(x^2-x+1)\log x}{x^4}\mathcal{G}_D(x)
\end{equation}
\subsection{Mixed Cusp Sum Rule }\label{sec:MI4}
\begin{figure}[h!]
	\centering
	\includegraphics[width=0.8\linewidth]{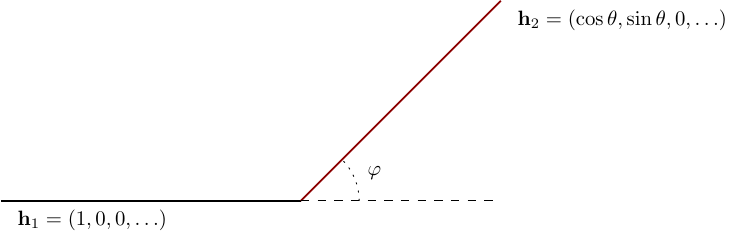}
	\caption{In the asymmetric setup for the mixed operator calculation, we turn on an real space deformation that sets the cusp angle to be $\varphi$, on one arm of the defect, and an internal space deformation by an angle $\theta$ on the same arm . The other arm is left undeformed.}
	\label{fig:cuspdiagmixedasym}
\end{figure}

\begin{figure}
	\centering
	\includegraphics[width=0.8\linewidth]{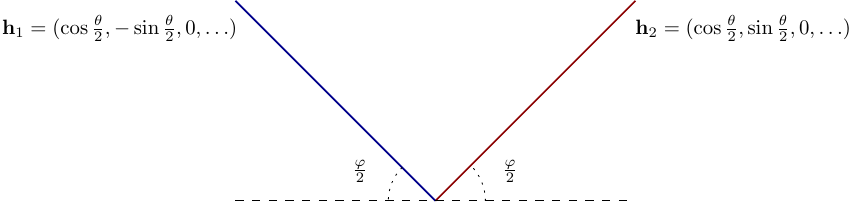}
	\caption{In the symmetric setup for the displacement operator calculation, we turn on an real space deformation that sets the cusp angle to be $\varphi$, on both arms of the defect. One arm has a real space orientation of $\frac{\varphi}{2}$ while the other has real space orientation of $-\frac{\varphi}{2}$. We also turn on a deformation such that the cusp angle to be $\theta$ on both arms of the defect. One arm has an internal space orientation of $\frac{\theta}{2}$ and the other has an internal space orientation of $-\frac{\theta}{2}$.}
	\label{fig:cuspdiagmixedsym}
\end{figure}

In this subsection, we turn on both the real space and internal space deformations, and derive the corresponding mixed sum rule. As in the previous subsections, we look at an asymmetric and a symmetric setup, shown in Fig.\ref{fig:cuspdiagmixedasym} and Fig.\ref{fig:cuspdiagmixedsym} respectively. 

For the asymmetric setup, we write the general deformed action as
\begin{equation}
	\begin{split}
		\delta S =& \int_0^\infty d\tau \Bigg(\sqrt{1+\mathbf{t}^2}\Big(\mathbf{t}\tau\mu^{-\delta} D(\tau)+ \mathbf{s}\mu^{-\delta}t(\tau)\\&+\sum_{n,k_1,k_2;k_1+k_2\geq2}b_{n,k_1,k_2,k_1}\mu^{\Delta_n-1-k_1}\mathbf{s}^{k_2}\mathbf{t}^{k_1}\tau^{k_1}\mathcal{O}_n(\tau)\Big)\\&+\sum_{n,k_1\geq2}b_{n,k_1,0,0}\mu^{\Delta_n-1}\mathbf{t}^{k_1}\mathcal{O}_n(\tau)\Bigg)
	\end{split}
\end{equation}
At order $\mathcal{O}(\mathbf{t}^2\mathbf{s}^2)$, we obtain 
\begin{equation}
	\begin{split}
		\Gamma^{[2,2]}\log\frac{L}{\mu}+\dots=&-\int_0^\infty d\tau_1d\tau_2\langle t(\tau_1)t(\tau_2)\rangle\\&-\frac{1}{2}\int_0^\infty d\tau_1d\tau_2d\tau_3d\tau_4 \tau_1\tau_2\langle D(\tau_1)D(\tau_2)t(\tau_3)t(\tau_4)\rangle_c \\&+\sum_{n}b_{n,2,0,2}\mu^{\Delta_n-3}\int_0^\infty d\tau_1d\tau_2d\tau_3 \tau_3^2\langle t(\tau_1)t(\tau_2)\mathcal{O}_n(\tau_3)\rangle\\&+\sum_{n}b_{n,2,0,0}\mu^{\Delta_n-1}\int_0^\infty d\tau_1d\tau_2d\tau_3 \langle t(\tau_1)t(\tau_2)\mathcal{O}_n(\tau_3)\rangle\\&+\sum_{n}b_{n,0,2,0}\mu^{\Delta_n-1}\int_0^\infty d\tau_1d\tau_2d\tau_3 \tau_1\tau_2\langle D(\tau_1)D(\tau_2)\mathcal{O}_n(\tau_3)\rangle\\&+2\sum_{n}b_{n,1,1,1}\mu^{\Delta_n-2}\int_0^\infty d\tau_1d\tau_2d\tau_3 \tau_1 \tau_3\langle D(\tau_1)t(\tau_2)\mathcal{O}_n(\tau_3)\rangle
	\end{split}
\end{equation}
The evaluation of the two point integral of the tilt operators was performed in Eq.(\ref{eq:tiltasym2pt}), and gives 
\begin{equation}
	\int_0^\infty d\tau_1d\tau_2\langle t(\tau_1)t(\tau_2)\rangle=-C_t
\end{equation}
Next, we evaluate the three point functions, following the same steps as before. Firstly, we have
\begin{equation}
	\sum_{n}b_{n,2,0,0}\mu^{\Delta_n-1}\int_0^\infty d\tau_1d\tau_2d\tau_3 \langle t(\tau_1)t(\tau_2)\mathcal{O}_n(\tau_3)\rangle=-2C_t\log\frac{L}{\mu}\sum_{n}b_{n,2,0,0}\frac{4C_{tt\mathcal{O}_n}}{\Delta_n-1}+\dots
\end{equation}
This calculation is identical to the one leading to Eq.(\ref{eq:tiltasymthreept}).
The remaining three point functions can be similarly computed following the same methods. We have
\begin{equation}
	\begin{split}
		\sum_{n}b_{n,2,0,2}\mu^{\Delta_n-3}&\int_0^\infty d\tau_1d\tau_2d\tau_3 \tau_3^2\langle t(\tau_1)t(\tau_2)\mathcal{O}_n(\tau_3)\rangle\\&=2C_t\log\frac{L}{\mu}\sum_{n}b_{n,2,0,2}\frac{C_{tt\mathcal{O}_n}}{\Delta_n-3}\Big(-8+\frac{4}{3}(5\Delta_n-\Delta_n^2)\Big)+\dots
	\end{split}
\end{equation}
Next, we have
\begin{equation}
	\begin{split}
		\sum_{n}b_{n,1,1,1}\mu^{\Delta_n-2}&\int_0^\infty d\tau_1d\tau_2d\tau_3 \tau_1 \tau_3\langle D(\tau_1)t(\tau_2)\mathcal{O}_n(\tau_3)\rangle\\&=2\sqrt{C_DC_t}\log\frac{L}{\mu}\sum_n b_{n,1,1,1}\frac{C_{tD\mathcal{O}_n}}{\Delta_n-2}\Big(\frac{1}{6}+\frac{(\Delta_n-1)(\Delta_n-3)}{3}\Big)+\dots
	\end{split}
\end{equation}
Lastly, we have
\begin{equation}
	\begin{split}
		\sum_{n}b_{n,0,2,0}\mu^{\Delta_n-1}\int_0^\infty d\tau_1d\tau_2d\tau_3 \tau_1\tau_2\langle D(\tau_1)D(\tau_2)\mathcal{O}_n(\tau_3)\rangle=2C_D\log\frac{L}{\mu}\sum_{n}b_{n,0,2,0}\frac{2C_{DD\mathcal{O}_n}}{3(\Delta_n-1)}+\dots
	\end{split}
\end{equation}
Thus, as before, we define
\begin{equation}
	\begin{split}\label{eq:mixedI3pdef}
		I_{\rm 3pt}^{\rm mixed}=&-2C_t\sum_{n}b_{n,2,0,0}\frac{4C_{tt\mathcal{O}_n}}{\Delta_n-1}+2C_D\sum_{n}b_{n,0,2,0}\frac{2C_{DD\mathcal{O}_n}}{3(\Delta_n-1)}\\&+2C_t\sum_{n}b_{n,2,0,2}\frac{C_{tt\mathcal{O}_n}}{\Delta_n-3}\Big(-8+\frac{4}{3}(5\Delta_n-\Delta_n^2)\Big)\\&4\sqrt{C_DC_t}\sum_n b_{n,1,1,1}\frac{C_{tD\mathcal{O}_n}}{\Delta_n-2}\Big(\frac{1}{6}+\frac{(\Delta_n-1)(\Delta_n-3)}{3}\Big)
	\end{split}
\end{equation}
so that the contribution of the three point functions to the logarithmic divergence is given by $I_{\rm 3pt}^{\rm mixed}\log\frac{L}{\mu}$. Next, we turn to the computation of the four point function. We have six inequivalent permutations of the operators as
\begin{equation}
	\begin{split}
		\frac{1}{2}&\int_0^\infty d\tau_1d\tau_2d\tau_3d\tau_4 \tau_1\tau_2\langle D(\tau_1)D(\tau_2)t(\tau_3)t(\tau_4)\rangle_c\\&= 2\int_0^1 dx (K_{DDtt}(x)\mathcal{G}_{DDtt}(x)+K_{DtDt}(x)\mathcal{G}_{DtDt}(x)+K_{DttD}(x)\mathcal{G}_{DttD}(x)\\&+K_{tDDt}(x)\mathcal{G}_{tDDt}(x)+K_{tDtD}(x)\mathcal{G}_{tDtD}(x)+K_{ttDD}(x)\mathcal{G}_{ttDD}(x)) 
	\end{split}
\end{equation}
The computation of the kernels $K$'s is explicitly done in App.\ref{App:AppB3}. We obtain
\begin{equation}
	\begin{split}
		\frac{1}{2}&\int_0^\infty d\tau_1d\tau_2d\tau_3d\tau_4 \tau_1\tau_2\langle D(\tau_1)D(\tau_2)t(\tau_3)t(\tau_4)\rangle_c\\&=\frac{2}{3}\int_0^1 dx \Bigg(\log x  (\frac{\mathcal{G}_{DDtt}(x)}{x^2}+\frac{\mathcal{G}_{DtDt}(x)}{x^3}+\frac{\mathcal{G}_{DttD}(x)}{x^3})+(1-x)(\frac{\mathcal{G}_{DtDt}(x)}{x^2}-\frac{\mathcal{G}_{DDtt}(x)}{x^4})\Bigg)
	\end{split}
\end{equation}
Putting all the components together, we obtain for the asymmetric case
\begin{equation}\label{eq:mixedasym}
	\begin{split}
		\Gamma^{[2,2]}&=2C_t+I_{\rm 3pt}^{\rm mixed}\\&-\frac{2}{3}\int_0^1 dx \Bigg(\log x  (\frac{\mathcal{G}_{DDtt}(x)}{x^2}+\frac{\mathcal{G}_{DtDt}(x)}{x^3}+\frac{\mathcal{G}_{DttD}(x)}{x^3})+(1-x)(\frac{\mathcal{G}_{DtDt}(x)}{x^2}-\frac{\mathcal{G}_{DDtt}(x)}{x^4})\Bigg)
	\end{split}
\end{equation}
Next, we look at the symmetric setup.
In this case, we have
\begin{equation}
	\begin{split}
		\frac{\Gamma^{\{2,2\}}}{4}\log\frac{L}{\mu}+\ldots=&2\int_0^\infty d\tau_1\int_{-\infty}^0d\tau_2\langle t(\tau_1)t(\tau_2)\rangle\\&+2\int_0^\infty d\tau_1\int_0^\infty d\tau_2\int_0^\infty d\tau_3 \int_{-\infty}^0d\tau_4 \tau_4\tau_3\langle t(\tau_1)t(\tau_2)D(\tau_3)D(\tau_4)\rangle_c\\&+2\int_0^\infty d\tau_1\int_0^\infty d\tau_2\int_0^\infty d\tau_3 \int_{-\infty}^0d\tau_4 \tau_1\tau_2\langle D(\tau_1)D(\tau_2)t(\tau_3)t(\tau_4)\rangle_c\\&-2\sum_{n}b_{n,2,0,2}\mu^{\Delta_n-3}\int_0^\infty d\tau_1 \int_{-\infty}^{0}d\tau_2\int_{-\infty}^{\infty}d\tau_3\tau_3^2\langle t(\tau_1)t(\tau_2)\mathcal{O}_n(\tau_3) \rangle\\&-2\sum_{n}b_{n,2,0,0}\mu^{\Delta_n-1}\int_0^\infty d\tau_1 \int_{-\infty}^{0}d\tau_2\int_{-\infty}^{\infty}d\tau_3\langle t(\tau_1)t(\tau_2)\mathcal{O}_n(\tau_3) \rangle\\&-2\sum_n b_{n,0,2,0}\mu^{\Delta_n-1}\int_0^\infty d\tau_1 \int_{-\infty}^{0}d\tau_2\int_{-\infty}^{\infty}d\tau_3 \tau_1\tau_2\langle D(\tau_1)D(\tau_2)\mathcal{O}_n(\tau_3)\rangle\\&-2\sum_{n}b_{n,1,1,1}\mu^{\Delta_n-2}\int_0^\infty d\tau_1 \int_{-\infty}^{0}d\tau_2\int_{-\infty}^{\infty}d\tau_3\tau_1\tau_3\langle D(\tau_1)t(\tau_2)\mathcal{O}_n(\tau_3)\rangle\\&-2\sum_{n}b_{n,1,1,1}\mu^{\Delta_n-2}\int_0^\infty d\tau_1 \int_{-\infty}^{0}d\tau_2\int_{-\infty}^{\infty}d\tau_3\tau_2\tau_3\langle D(\tau_2)t(\tau_1)\mathcal{O}_n(\tau_3)\rangle
	\end{split}
\end{equation}
The evaluation of the integral of the two point function of the tilt operators was done in Eq.(\ref{eq:tiltsym2pt}), and gives
\begin{equation}
	\int_0^\infty d\tau_1\int_{-\infty}^0d\tau_2\langle t(\tau_1)t(\tau_2)\rangle=C_t\log\frac{L}{\mu}+\dots
\end{equation}
The three point functions can be calculated similar to the previous case. We obtain
\begin{equation}
	\begin{split}
		\sum_{n}b_{n,2,0,2}\mu^{\Delta_n-3}&\int_0^\infty d\tau_1 \int_{-\infty}^{0}d\tau_2\int_{-\infty}^{\infty}d\tau_3\tau_3^2\langle t(\tau_1)t(\tau_2)\mathcal{O}_n(\tau_3) \rangle\\&=C_t\log\frac{L}{\mu}\sum_{n}b_{n,2,0,2}\frac{C_{tt\mathcal{O}_n}}{\Delta_n-3}\Big(8-\frac{4}{3}(5\Delta_n-\Delta_n^2)\Big)+\dots
	\end{split}
\end{equation}
Next, we have
\begin{equation}
	\begin{split}
		\sum_{n}b_{n,2,0,0}\mu^{\Delta_n-1}\int_0^\infty d\tau_1 \int_{-\infty}^{0}d\tau_2\int_{-\infty}^{\infty}d\tau_3\langle t(\tau_1)t(\tau_2)\mathcal{O}_n(\tau_3) \rangle=C_t\log\frac{L}{\mu}\sum_{n}b_{n,2,0,0}\frac{4C_{tt\mathcal{O}_n}}{\Delta_n-1}+\dots
	\end{split}
\end{equation}
Moving on to the next type of the three point function, we get
\begin{equation}
	\sum_n b_{n,0,2,0}\mu^{\Delta_n-1}\int_0^\infty d\tau_1 \int_{-\infty}^{0}d\tau_2\int_{-\infty}^{\infty}d\tau_3 \tau_1\tau_2\langle D(\tau_1)D(\tau_2)\mathcal{O}_n(\tau_3)\rangle=-C_D\log\frac{L}{\mu}\sum_{n}b_{n,0,2,0}\frac{2C_{DD\mathcal{O}_n}}{3(\Delta_n-1)}+\dots
\end{equation}
The last kind of three-point integrals appear in the combination
\begin{equation}
	\begin{split}
		\sum_{n}b_{n,1,1,1}\mu^{\Delta_n-2}&\int_0^\infty d\tau_1 \int_{-\infty}^{0}d\tau_2\int_{-\infty}^{\infty}d\tau_3\tau_1\tau_3\langle D(\tau_1)t(\tau_2)\mathcal{O}_n(\tau_3)\rangle\\&+\sum_{n}b_{n,1,1,1}\mu^{\Delta_n-2}\int_0^\infty d\tau_1 \int_{-\infty}^{0}d\tau_2\int_{-\infty}^{\infty}d\tau_3\tau_2\tau_3\langle D(\tau_2)t(\tau_1)\mathcal{O}_n(\tau_3)\rangle\\&=\sqrt{C_DC_t}\log\frac{L}{\mu}\sum_n b_{n,1,1,1}\frac{C_{tD\mathcal{O}_n}}{\Delta_n-2}\Big(-\frac{1}{3}-\frac{2(\Delta_n-1)(\Delta_n-3)}{3}\Big)+\dots
	\end{split}
\end{equation} 
Putting all of these together, we see that the overall contribution of the three point functions comes out to be $I_{\rm 3pt}^{\rm mixed}\log\frac{L}{\mu}$, with the same $I_{\rm 3pt}^{\rm mixed}$ defined in Eq.(\ref{eq:mixedI3pdef}). 

For the four point function, the six inequivalent orderings can be divided into two classes: three in which a tilt lies on the opposite side of the cusp and three in which a displacement does. After mapping all insertion points to the positive half-line, the latter class acquires an additional minus sign. Including the overall and permutation symmetric factors, we get
\begin{equation}
	\begin{split}
		&\int_0^\infty d\tau_1\int_0^\infty d\tau_2\int_0^\infty d\tau_3 \int_{-\infty}^0d\tau_4 \tau_4\tau_3\langle t(\tau_1)t(\tau_2)D(\tau_3)D(\tau_4)\rangle\\&+2\int_0^\infty d\tau_1\int_0^\infty d\tau_2\int_0^\infty d\tau_3 \int_{-\infty}^0d\tau_4 \tau_1\tau_2\langle D(\tau_1)D(\tau_2)t(\tau_3)t(\tau_4)\rangle \\&= 4\int_0^1 dx \Big(-K_{DDtt}(x)\mathcal{G}_{DDtt}(x)-K_{DtDt}(x)\mathcal{G}_{DtDt}(x)-K_{DttD}(x)\mathcal{G}_{DttD}(x)\\&+K_{tDDt}(x)\mathcal{G}_{tDDt}(x)+K_{tDtD}(x)\mathcal{G}_{tDtD}(x)+K_{ttDD}(x)\mathcal{G}_{ttDD}(x)\Big) 
	\end{split}
\end{equation}
We relegate the details of the calculation in App.\ref{App:AppB3}, and here quote the final result
\begin{equation}
	\begin{split}
		&\int_0^\infty d\tau_1\int_0^\infty d\tau_2\int_0^\infty d\tau_3 \int_{-\infty}^0d\tau_4 \tau_4\tau_3\langle t(\tau_1)t(\tau_2)D(\tau_3)D(\tau_4)\rangle_c\\&+2\int_0^\infty d\tau_1\int_0^\infty d\tau_2\int_0^\infty d\tau_3 \int_{-\infty}^0d\tau_4 \tau_1\tau_2\langle D(\tau_1)D(\tau_2)t(\tau_3)t(\tau_4)\rangle_c \\&=-\frac{4}{3}t\int_0^1dx\Bigg(\log x (\frac{\mathcal{G}_{DDtt}(x)}{x^2}+\frac{\mathcal{G}_{DtDt}(x)}{x^3}+\frac{\mathcal{G}_{DttD}(x)}{x^3})+\frac{1-x}{x^2}\mathcal{G}_{DtDt}(x)\Bigg)
	\end{split}
\end{equation}
Putting all of these together, we obtain
\begin{equation}\label{eq:mixedsym}
	\frac{\Gamma^{\{2,2\}}}{4}=2C_t+I_{\rm 3pt}^{\rm mixed}-\frac{4}{3}\int_0^1dx\Bigg(\log x (\frac{\mathcal{G}_{DDtt}(x)}{x^2}+\frac{\mathcal{G}_{DtDt}(x)}{x^3}+\frac{\mathcal{G}_{DttD}(x)}{x^3})+\frac{1-x}{x^2}\mathcal{G}_{DtDt}(x)\Bigg)
\end{equation}

From the definitions Eq.(\ref{eq:fulltrigexp}) and Eq.(\ref{eq:halfangexp}), we have the relation $\Gamma^{\{2,2\}}=16\Gamma^{[2,2]}$. Thus, we have
\begin{equation}
	4\Gamma^{[2,2]}=2C_t+I_{\rm 3pt}^{\rm mixed}-\frac{4}{3}\int_0^1dx\Bigg(\log x (\frac{\mathcal{G}_{DDtt}(x)}{x^2}+\frac{\mathcal{G}_{DtDt}(x)}{x^3}+\frac{\mathcal{G}_{DttD}(x)}{x^3})+\frac{1-x}{x^2}\mathcal{G}_{DtDt}(x)\Bigg)
\end{equation}
Thus, we can put together the two expressions of the cusp anomalous dimension we got Eq.(\ref{eq:mixedasym}) and Eq.(\ref{eq:mixedsym}), and we obtain
\begin{equation}\label{eq:mixedid}
	\Gamma^{[2,2]}=-\frac{2}{9}\int_0^1dx\Bigg(\log x \Big(\frac{\mathcal{G}_{DDtt}(x)}{x^2}+\frac{\mathcal{G}_{DtDt}(x)}{x^3}+\frac{\mathcal{G}_{DttD}(x)}{x^3}\Big)+\frac{1-x}{x^2}\mathcal{G}_{DtDt}(x)+\frac{(1-x)}{x^4}\mathcal{G}_{DDtt}(x)\Bigg)
\end{equation}
The conversion of this identity to one in terms of the angular coefficients is trivial, and we get our final result
\begin{equation}
	\Gamma^{(2,2)}=-\frac{2}{9}\int_0^1dx\Bigg(\log x \Big(\frac{\mathcal{G}_{DDtt}(x)}{x^2}+\frac{\mathcal{G}_{DtDt}(x)}{x^3}+\frac{\mathcal{G}_{DttD}(x)}{x^3}\Big)+\frac{1-x}{x^2}\mathcal{G}_{DtDt}(x)+\frac{(1-x)}{x^4}\mathcal{G}_{DDtt}(x)\Bigg)
\end{equation}

\section{Applications and Checks of the Identities}\label{sec:WCA}
In Section \ref{sec:cadderi}, we derived integral relations between four-point functions of tilt and displacement operators on a conformal line and the fourth order coefficients in the small-angle expansion of the cusp anomalous dimension. Inserting the conformal block expansion of the four-point functions into the integral identities, we obtain convergent sum rules that yield constraints on the spectrum and OPE coefficients of the conformal defect in terms of the cusp anomalous dimension. These sum rules apply at finite coupling and make the dependence on individual exchanged operators transparent. 
We then study the applications of the identities in perturbative expansions. At weak coupling, an exchanged operator’s dimension can approach a pole of its integrated conformal block. The pole enhances that operator’s contribution to the sum rule, allowing a lower-order calculation of the cusp anomalous dimension to constrain OPE data that enter the four-point function at higher orders in the coupling. 

\subsection{Nonperturbative spectral sum rules}
Let us consider normalized four-point functions $G_{1234}(x)$ related to the ones used in Sec. \ref{sec:cadderi} by 
factoring out the two-point normalizations:
\begin{equation}
\mathcal G_{1234}(x)
=\sqrt{C_{O_1}C_{O_2}C_{O_3}C_{O_4}}\,G_{1234,\conn}(x),
\qquad
G_{1234,\conn}=G^{\full}_{1234}-G^{\disc}_{1234}.
\label{eq:normalization}
\end{equation}
It is useful to define the corresponding normalized cusp quantities as
\begin{equation}
\Ft=\frac{\Gamma^{(0,4)}}{4C_t^2},\qquad
\FD=\frac{15\Gamma^{(4,0)}}{C_D^2},\qquad
\FM=-\frac{9\Gamma^{(2,2)}}{2C_DC_t}.
\label{eq:cusp-normalization}
\end{equation}

In these conventions the three identities derived in the previous section read
\begin{align}
\Ft
&=\int_0^1dx\,\frac{\log x}{x^2}\,G_{t,\conn}(x),
\label{eq:normalized-tilt}\\[3pt]
\FD
&=\int_0^1dx\,
\frac{\frac32+2(x^2-x+1)\log x}{x^4}\,G_{D,\conn}(x),
\label{eq:normalized-displacement}\\[3pt]
\FM
&=\int_0^1dx\,\Bigg[
\log x\left(
\frac{G_{DDtt,\conn}(x)}{x^2}
+\frac{G_{DtDt,\conn}(x)+G_{DttD,\conn}(x)}{x^3}
\right)\notag\\[-2pt]
&\hspace{32mm}
+\frac{1-x}{x^4}\left(x^2G_{DtDt,\conn}(x)+G_{DDtt,\conn}(x)\right)
\Bigg].
\label{eq:normalized-mixed}
\end{align}
Here $G_{t,\conn}=G_{tttt,\conn}$ and $G_{D,\conn}=G_{DDDD,\conn}$. 

The conformal block expansion applies to the full correlator. Our block convention is
\begin{equation}
g_\Delta^{a,b}(x)=x^\Delta\,{}_2F_1(\Delta-a,\Delta+b;2\Delta;x),
\qquad a=\Delta_{12},\quad b=\Delta_{34},
\label{eq:blocks}
\end{equation}
where $\Delta_{ij}=\Delta_i-\Delta_j$. For the four-point function of identical operators, we write $g_\Delta(x)=g_\Delta^{0,0}(x)$ for the corresponding blocks. In these conventions, the full reduced correlator has the expansion
\begin{equation}
G^{\full}_{1234}(x)=\sum_{\OO}
C_{12\OO}C_{34\OO}\,
g_{\Delta_{\OO}}^{\Delta_{12},\Delta_{34}}(x),
\label{eq:general-ope}
\end{equation}
with the products understood in the ordered three-point conventions appropriate to the correlator. For identical Hermitian external operators $A$, this becomes
\begin{equation}
G^{\full}_{AAAA}(x)=1+\sum_{\OO\ne\mathbf1}
a^A_{\OO}\,g_{\Delta_{\OO}}(x),
\qquad a^A_{\OO}=C_{AA\OO}^{\,2}\geq0.
\label{eq:identical-ope}
\end{equation}
In the followins subsections, we insert the OPE expansion into the integrated correlator identities (\ref{eq:normalized-tilt})-(\ref{eq:normalized-mixed}), and derive 
a set of spectral sum rules relating the defect OPE data to the cusp anomolous dimension.

Crossing symmetry maps the integration region $1/2<x<1$ to $0<x<1/2$, allowing us to ``fold" our integral identities to the region $0<x<1/2$. On this interval the OPE expansion converges rapidly, including near the upper endpoint $x=1/2$ \cite{Pappadopulo:2012jk}. Folding our identities to the $0<x<1/2$ region and inserting the conformal block expansion then allows us to obtain spectral sum rules which are rapidly convergent at large exchanged dimension. We derive these sum rules in the following subsections.

\subsubsection*{The tilt identity}
For one real tilt component, the full correlator has the expansion~(\ref{eq:identical-ope}) with $A$ being the tilt. Its disconnected part is
\begin{equation}
G_t^{\disc}(x)=1+x^2+\frac{x^2}{(1-x)^2}.
\end{equation}
Since $G_{t,\conn}(x)/x^2$ is invariant under $x\leftrightarrow1-x$, using crossing we can rewrite the tilt 
identity in the ``folded" form
\begin{equation}
\Ft=\int_0^{1/2}dx\,
\frac{\log[x(1-x)]}{x^2}\,G_{t,\conn}(x).
\label{eq:tilt-folded}
\end{equation}
Note that, writing $G_{t,\conn}(x)=G_{t,\full}(x)-G_{t,\disc}(x)$, and writing $G_{t,\full}$ in terms of its OPE expansion, the contribution of the identity exchange cancels before integration. The remaining disconnected integral is finite and elementary:
\begin{equation}
\int_0^{1/2}dx\,\log[x(1-x)]
\left(1+\frac1{(1-x)^2}\right)=-4\log2.
\end{equation}
Define the weights
\begin{equation}
W_t(\Delta)=-\int_0^{1/2}d x\,
\frac{\log[x(1-x)]}{x^2}g_\Delta(x).
\end{equation}
These are positive and finite for $\Delta>1$, where the integral is convergent.\footnote{The integral can also be 
evaluated by analytic continuation for $0<\Delta<1$, and $W_t(\Delta)$ remains positive for that range of dimensions.} 
Using the fact that the conformal blocks satisfy the Casimir equation 
\begin{equation}
\bigl[(1-x)g'_\Delta(x)\bigr]'=\mathcal C_\Delta\frac{g_\Delta(x)}{x^2},\qquad {\cal C}_{\Delta}=\Delta(\Delta-1)
\end{equation}
after two integrations by parts (with vanishing lower boundary terms for $\Delta>1$), one finds the explicit expression
\begin{equation}
W_t(\Delta)=\frac{1+\mathcal C_\Delta\log4}{2\mathcal C_\Delta^2}
g'_\Delta\!\left(\tfrac12\right)\,,
\end{equation}
where the prime denotes differentiation with respect to the cross ratio. Putting everything together, we can express (\ref{eq:tilt-folded}) as the spectral sum rule 
\begin{equation}
\sum_{\OO\ne\mathbf1}a^t_{\OO}W_t(\Delta_{\OO})=4\log2-\Ft.
\label{eq:tilt-spectral}
\end{equation}
Thus the cusp identity supplies an explicit sum rule over the ordinary defect spectrum. The spectral sum in this identity is 
exponentially convergent at large exchanged
dimension. Indeed, the integrated weights can be shown to satisfy
$W_t(\Delta)\lesssim g_\Delta(1/2)/\Delta$ as
$\Delta\to\infty$,\footnote{This follows from the fact that $g_{\Delta}(x)\le (2x)^{\Delta}g_{\Delta}(1/2)$ on $0<x<1/2$, and from the form of the kernel appearing in the integral identity: $-\int_0^{1/2}dx (2x)^{\Delta}\log(x(1-x))/x^2 \sim 1/\Delta$ at large $\Delta$.} so convergence of the sum follows from the known
OPE bounds~\cite{Pappadopulo:2012jk}. 
\footnote{For $x=1/2$, the contribution $\sum_{\Delta>\Lambda} a^t_{\OO} g_{\Delta}(1/2)$ of
operators above a dimension cutoff $\Lambda$ is exponentially
suppressed as $(3-2\sqrt{2})^\Lambda\approx (0.17)^{\Lambda}$, up to polynomial
factors in $\Lambda$ \cite{Pappadopulo:2012jk}. }
Any low-dimension exchanges requiring
analytic continuation are treated separately and do not affect convergence of the spectral sum. 

Note that, since the weights are positive and $a^t_{\OO}=C^2_{tt\OO}>0$, eq.~(\ref{eq:tilt-spectral}) implies the non-perturbative bound $\Ft<4\log2$.  This bound can be strengthened using the soft identity 
\begin{equation}
0=\int_0^1\mathrm d x\,\frac{G_{t,\mathrm{\rm conn}}(x)}{x^2}
=2\int_0^{1/2}\mathrm d x\,\frac{G_{t,\mathrm{\rm conn}}(x)}{x^2}.
\end{equation}
Following similar steps as above, the direct-channel identity again cancels against its disconnected
counterpart. The remaining disconnected contribution is
$2\int_0^{1/2}\mathrm d x\,[1+(1-x)^{-2}]=3$.
Using the Casimir equation to integrate each nonidentity block gives
\begin{equation}
\int_0^{1/2}\mathrm d x\,\frac{g_\Delta(x)}{x^2}
=\frac{g'_\Delta(1/2)}{2\mathcal C_\Delta}.
\end{equation}
From the soft identity we therefore obtain the spectral sum rule
\begin{equation}
\sum_{\mathcal O\ne\mathbf1}a^t_{\mathcal O}
\frac{g'_{\Delta_{\mathcal O}}(1/2)}
{\mathcal C_{\Delta_{\mathcal O}}}=3.
\end{equation}
Since
$W_t(\Delta)=\log2\,g'_\Delta(1/2)/\mathcal C_\Delta
+g'_\Delta(1/2)/(2\mathcal C_\Delta^2)$,
combining the soft and cusp identities gives
\begin{equation}
\mathcal F_t=\log2-\frac12
\sum_{\mathcal O\ne\mathbf1}a^t_{\mathcal O}
\frac{g'_{\Delta_{\mathcal O}}(1/2)}
{\mathcal C_{\Delta_{\mathcal O}}^{\,2}}
<\log2.
\end{equation}
Here $g'_\Delta(1/2)>0$, so the subtracted sum is strictly positive and we get the bound 
\begin{equation}
{\cal F}_t < \log 2
\end{equation}
or $\Gamma^{(0,4)}<4 C_t^2 \log 2$. 
The interacting examples examined below in fact have $\mathcal F_t<0$
in the regimes where the expansions are controlled (in the case of the half-BPS Wilson 
loop in planar ${\cal N}=4$ SYM, ${\mathcal F}_t <0$ for any finite $\lambda$,  
with ${\cal F}_t$ approaching zero from below 
in the limit $\lambda\rightarrow \infty$). It would be interesting to determine
the optimal upper bound, and in particular whether crossing and the tilt
Ward identities imply the stronger inequality $\mathcal F_t\leq0$.

For the perturbative applications discussed in later sections, it is also useful to note that, when the dimension of an exchanged operator approaches 1,  i.e. $\Delta=1+\gamma$, with $\gamma\rightarrow 0$, the weights $W_t(\Delta)$ develop a double pole
\begin{equation}
W_t(1+\gamma)=\frac1{\gamma^2}+O(1).
\label{eq:tilt-pole}
\end{equation}
This will be responsible for the perturbative enhancement discussed below.

\subsubsection*{The displacement identity}
The same steps apply to four displacements, using~(\ref{eq:identical-ope}) with $A$ being the displacement operator $D$. The disconnected part is now
\begin{equation}
G_D^{\disc}(x)=1+x^4+\frac{x^4}{(1-x)^4}.
\end{equation}
Using the symmetry of $G_{D,\conn}(x)/x^4$ gives
\begin{equation}
\FD=\int_0^{1/2}d x\,K_D(x)G_{D,\conn}(x),
\qquad
K_D(x)=\frac{3+2(x^2-x+1)\log[x(1-x)]}{x^4}.
\label{eq:displacement-folded}
\end{equation}
Let
\begin{equation}
W_D(\Delta)=\int_0^{1/2}dx\,K_D(x)g_\Delta(x),
\label{eq:WD}
\end{equation}
whose defining integral converges for $\Delta>3$, and can be evaluted by analytic continuation for $\Delta<3$. Using the Casimir equation, the integral above can be performed and one gets $W_D(\Delta)$ as a linear combination of $g_{\Delta}(1/2)$ and $g'_{\Delta}(1/2)$. The explicit expression for $W_D(\Delta)$ is a bit lengthy and is given in Appendix \ref{app:weights}. After cancellation of the identity exchange, the disconnected contribution is
\begin{equation}
\int_0^{1/2}d x\,
\bigl[3+2(x^2-x+1)\log[x(1-x)]\bigr]
\left(1+\frac1{(1-x)^4}\right)
=\frac{49}{6}-\frac{32}{3}\log2.
\end{equation}
The spectral sum rule is therefore
\begin{equation}
\sum_{\OO\ne\mathbf1}a^D_{\OO}W_D(\Delta_{\OO})
=\FD+\frac{49}{6}-\frac{32}{3}\log2.
\label{eq:displacement-spectral}
\end{equation}
Combining this relation with the displacement soft identity gives a positive
spectral sum and an upper bound on $\mathcal F_D$. We first assume reflection
positivity and a nonidentity gap strictly above three, so that the block
integrals converge. Folding the soft identity gives
\begin{equation}
0=\int_0^1\mathrm d x\,\frac{1-x+x^2}{x^4}G_{D,\mathrm{\rm conn}}(x)
=2\int_0^{1/2}\mathrm d x\,
\frac{1-x+x^2}{x^4}G_{D,\mathrm{\rm conn}}(x).
\end{equation}
After cancellation of the direct-channel identity, the disconnected
contribution on the half interval is
$\int_0^{1/2}\mathrm d x\,(1-x+x^2)[1+(1-x)^{-4}]=9/4$.
The resulting soft spectral sum rule is
\begin{equation}
\sum_{\mathcal O\ne\mathbf1}a^D_{\mathcal O}
S_D(\Delta_{\mathcal O})=\frac94,
\end{equation}
where the Casimir equation gives
\begin{equation}
\begin{aligned}
S_D(\Delta)
&=\int_0^{1/2}\mathrm d x\,\frac{1-x+x^2}{x^4}g_\Delta(x)\\
&=\frac{3\mathcal C_\Delta-5}
{2\mathcal C_\Delta(\mathcal C_\Delta-6)}g'_\Delta(1/2)
+\frac6{\mathcal C_\Delta-6}g_\Delta(1/2).
\end{aligned}
\end{equation}
The combination
\begin{equation}
v_D(\Delta)=(4-4\log2)S_D(\Delta)-W_D(\Delta)
\end{equation}
has the expression
\begin{equation}
v_D(\Delta)=
\frac{5(\mathcal C_\Delta^2+6\mathcal C_\Delta+6)}
{\mathcal C_\Delta^2(\mathcal C_\Delta-6)^2}g'_\Delta(1/2)
+\frac{60}{(\mathcal C_\Delta-6)^2}g_\Delta(1/2).
\end{equation}
Both terms are positive. Combining the two spectral identities therefore yields
\begin{equation}
\mathcal F_D=\frac56+\frac53\log2
-\sum_{\mathcal O\ne\mathbf1}a^D_{\mathcal O}
v_D(\Delta_{\mathcal O})
<\frac56+\frac53\log2.
\end{equation}
As for the case of tilts, it would be interesting to determine whether additional
crossing or symmetry constraints strengthen this bound.

Note that positivity of the weights in the above sum survives analytic continuation below the
convergence domain $\Delta>3$. For real $\Delta>0$, the block and its derivative are
positive, while $\mathcal C_\Delta\geq-1/4$ implies
$\mathcal C_\Delta^2+6\mathcal C_\Delta+6>0$.
Thus $v_D(\Delta)>0$ away from its poles at $\Delta=1,3$; in particular,
it is regular at $\Delta=2$.  The original cusp weight $W_D$ can likewise be written in terms of $g_\Delta(1/2)$ and $g'_\Delta(1/2)$ (see the appendix for the explicit expressions); it can be analytically continued below $\Delta<3$ and its analytic continuation is regular at $\Delta=2$, despite the divergence of its defining integral there. This distinction between the convergence domain and actual poles will be important in the examples discussed below.

\subsubsection*{The mixed identity}
Write the three full reduced correlators as
\begin{equation}
A(x)=G^{\full}_{DDtt}(x),\qquad
B(x)=G^{\full}_{DtDt}(x),\qquad
C(x)=G^{\full}_{DttD}(x).
\end{equation}
For the orderings and kinematic prefactors used here, crossing gives
\begin{equation}
A(1-x)=\frac{(1-x)^2}{x^3}C(x),\qquad
B(1-x)=\frac{(1-x)^3}{x^3}B(x),\qquad
C(1-x)=\frac{(1-x)^3}{x^2}A(x).
\label{eq:mixed-crossing}
\end{equation}
These relations also hold for the connected correlators. Folding all three terms of the original identity together yields
\begin{equation}
\FM=\int_0^{1/2}dx\,
\bigl[K_A(x)A_\conn(x)+K_B(x)B_\conn(x)+K_C(x)C_\conn(x)\bigr],
\label{eq:mixed-folded}
\end{equation}
where
\begin{equation}
\begin{aligned}
K_A(x)&=\frac{\log[x(1-x)]}{x^2}+\frac{1-x}{x^4},\\
K_B(x)&=\frac{\log[x(1-x)]}{x^3}+\frac{2(1-x)}{x^2},\\
K_C(x)&=\frac{\log[x(1-x)]}{x^3}+\frac1{x^2(1-x)^2}.
\end{aligned}
\label{eq:mixed-kernels}
\end{equation}
The disconnected functions are particularly simple:
\begin{equation}
A_\disc(x)=1,\qquad B_\disc(x)=x^3,\qquad
C_\disc(x)=\frac{x^3}{(1-x)^2}.
\label{eq:mixed-disconnected}
\end{equation}

To keep ordering conventions explicit, define the spectral coefficients by
\begin{align}
A(x)&=1+\sum_{\OO\ne\mathbf1}p_{\OO}g_{\Delta_{\OO}}(x),\notag\\
B(x)&=\sum_{\OO\in D\times t}q_{\OO}g^{1,1}_{\Delta_{\OO}}(x),\qquad
C(x)=\sum_{\OO\in D\times t}r_{\OO}g^{1,-1}_{\Delta_{\OO}}(x).
\label{eq:mixed-ope}
\end{align}
In ordered three-point conventions these are the products
$p_{\OO}=C_{DD\OO}C_{tt\OO}$,
$q_{\OO}=C_{Dt\OO}C_{Dt\OO}$, and
$r_{\OO}=C_{Dt\OO}C_{tD\OO}$.\footnote{
One should retain the distinction between $q_{\OO}$ and $r_{\OO}$: writing a coefficient as a square does not in general make it positive in an ordered mixed correlator. In reflection-positive Hermitian conventions $r_{\OO}=|C_{Dt\OO}|^2\geq0$, while $q_{\OO}$ can carry ordering or parity signs~\cite{Cavaglia:2024dkk}. The definitions~(\ref{eq:mixed-ope}) fix the coefficients independently of how those signs are assigned to three-point structures.}

Define
\begin{equation}
\begin{aligned}
W_A(\Delta)&=\int_0^{1/2}dx\,K_A(x)g_\Delta(x),\\
W_B(\Delta)&=\int_0^{1/2}dx\,K_B(x)g_\Delta^{1,1}(x),\\
W_C(\Delta)&=\int_0^{1/2}dx\,K_C(x)g_\Delta^{1,-1}(x).
\end{aligned}
\label{eq:mixed-weights}
\end{equation}
The ordinary integrals converge for $\Delta>3$ in $W_A$ and $\Delta>2$ in $W_B,W_C$. Each weight again reduces to a linear combination of its block and its first derivative at $x=1/2$, with explicit coefficients given in Appendix \ref{app:weights}.

The identity exchange in $A$ cancels against $A_\disc$. The remaining disconnected integral is
\begin{equation}
\int_0^{1/2}dx\,
\left[K_B(x)x^3+K_C(x)\frac{x^3}{(1-x)^2}\right]
=1-4\log2.
\end{equation}
Consequently, the mixed cusp identity becomes
\begin{equation}
\sum_{\OO\ne\mathbf1}p_{\OO}W_A(\Delta_{\OO})
+\sum_{\OO\in D\times t}
\bigl[q_{\OO}W_B(\Delta_{\OO})+r_{\OO}W_C(\Delta_{\OO})\bigr]
=\FM+1-4\log2.
\label{eq:mixed-spectral}
\end{equation}
Similarly to Equations~(\ref{eq:tilt-spectral}) and (\ref{eq:displacement-spectral}), this gives an additional 
exact constraint on defect conformal data in terms of fourth-order near-straight expansion of the cusp anomalous dimension. 

\subsection{Perturbative expansion and the ``weak coupling anomaly"}
We now discuss applications of the identities in situations where we have a perturbative expansion parameter, which we denote by $\epsilon$. 
The spectral formulas make clear why expanding in powers of $\epsilon$ at fixed cross ratio can miss terms in an integrated identity. An integrated block is a meromorphic function of the exchanged dimension, with poles appearing at special integer values. If the exchange operator dimension approaches a pole, an OPE coefficient that is small in the unintegrated correlator can nevertheless give a leading contribution after integration. This noncommutativity of expansion and integration is the \emph{weak coupling anomaly} discussed in~\cite{Cavaglia:2022qpg}. 
While this is not an anomaly in the usual sense, we will use this terminology following previous literature. 

The mechanism is already visible in the elementary integral
\begin{equation}
\gamma^2\int_0^1 dx\,x^{-1+\gamma}\log x=-1,
\qquad \gamma>0.
\label{eq:toy}
\end{equation}
At every fixed $x>0$, its integrand tends to zero as $\gamma\to0$. The integral nevertheless remains finite and nonzero. Expanding $x^\gamma=1+\gamma\log x+\cdots$ inside the integral produces divergent terms near $x=0$; no finite truncation captures the result. The small shift in the exponent must be retained until this endpoint ($x=0$) contribution has been integrated.

For the following discussion, let $\mathcal I(\Delta)$ denote one of the integrated weights defined above ($\mathcal I=-W_t$ for tilts, $\mathcal I=W_D$ for displacements, and $W_A,W_B,W_C$ for the corresponding mixed terms). Let $a_{\OO}$ denote the corresponding squared OPE coefficient or ordered product: $a^t_{\OO}$, $a^D_{\OO}$, or one of $p_{\OO},q_{\OO},r_{\OO}$. With $\epsilon$ as the perturbative expansion parameter, we write any of the identities schematically as $\mathcal F(\epsilon)=\int_0^{1/2}d x\,K(x)G(x;\epsilon)$, where $G$ is connected and the mixed case includes a sum over orderings, and we have already ``folded" the integration to $0<x<1/2$. 

Suppose an integrated block has a pole of order $m$ at $\Delta=k$:
\begin{equation}
\mathcal I(\Delta)=\frac{A_{-m}}{(\Delta-k)^m}
+\frac{A_{-(m-1)}}{(\Delta-k)^{m-1}}+\cdots .
\end{equation}
For an exchange with
\begin{equation}
a_{\OO}(\epsilon)=a_{\OO}^{(p)}\epsilon^p+\cdots,\qquad
\Delta_{\OO}(\epsilon)-k=\gamma_r\epsilon^r+\cdots,\qquad\gamma_r\ne0,
\end{equation}
its leading pole contribution scales as
\begin{equation}
a_{\OO}(\epsilon)\mathcal I(\Delta_{\OO}(\epsilon))
=\frac{A_{-m}a_{\OO}^{(p)}}{\gamma_r^m}\,\epsilon^{p-rm}+\cdots .
\label{eq:power}
\end{equation}
Here $p$ is the leading order of the block coefficient $a_{\OO}$. For the common case $r=1$, a pole of order $m$ therefore lowers the apparent perturbative order by $m$. 

For tilts, equation~(\ref{eq:tilt-pole}) gives $\mathcal I_t(1+\gamma)=-\gamma^{-2}+O(1)$. 
Thus an OPE coefficient $C_{tt\OO}=O(\epsilon)$ and a dimension shift $\gamma=O(\epsilon)$ produce
\begin{equation}
-\frac{C_{tt\OO}^2}{\gamma^2}=O(1),
\end{equation}
even though this exchange first appears at $\mathcal{O}(\epsilon^2)$ in the correlator at fixed cross ratio. This is the situation in the Yukawa (or $O(N)$ model) example below, where $\epsilon$ is the usual Wilson-Fisher expansion parameter defined by $d=4-\epsilon$. The exact spectral identity keeps this contribution, whereas a fixed-cross-ratio expansion followed by integration would miss it. In practice, this mechanism allows to fix the order $\epsilon$ OPE data from the cusp anomalous dimension at $\mathcal{O}(1)$. 

The relevant dimensions where divergences near $x=0$ can appear are $\Delta=1$, $\Delta=2$, and $\Delta=3$. They need not all produce poles in every identity. Their actual contributions depend on the specific form the kernel and the external operators. For instance, from the explicit expressions for the integrated weights introduced above, one can see that in the case of the tilts there are poles at $\Delta=1$, in the case of displacement there are poles at $\Delta=1$ and $\Delta=3$ (while $\Delta=2$ gives a finite contribution upon analytic continuation), and for the mixed correlators poles can appear at either $\Delta=1,2,3$. 

To deal with these contributions, we isolate the problematic terms of the connected correlator before expanding in $\epsilon$. The most direct way to do this is to subtract from the correlator $G(x)$ the conformal block $a_{O_{\Delta}}g_{\Delta}(x)$ for the operator whose dimension $\Delta$ approaches the problematic values,  then evaluate separately the integral of the subtracted term by analytic continuation in $\Delta$ (this gives the integrated weights computed above), and expand the result in $\epsilon$ afterward. For the difference $G(x) -a_{O_{\Delta}}g_{\Delta}(x)$, the integral is finite and one can directly expand the integrand in $\epsilon$ before integrating. 

In practice, one may also adopt a simpler procedure where instead of subtracting the full block we just subtract enough terms in its expansion near $x=0$ such that the difference becomes integrable. This gives the same result and it is sometimes simpler to implement.

\subsection{Yukawa CFTs and the critical O(N) model CFT}\label{sec:Yukfourth}
We first consider pinning defects in Yukawa CFTs in $d=4-\epsilon$, including the critical $O(N_s)$ scalar model obtained by removing the fermions. The bulk theory contains $N_s$ real scalars and $N_f=N/4$ Dirac fermions, with the action and defect coupling given below. We collect the fixed-point couplings and other input data in Appendix D. After introducing the cusp anomalous dimension, we apply the tilt, displacement, and mixed identities in turn. We also compare the resulting relations with the large-$N$ expansion.

The class of models we consider have $N_f=\frac{N}{4}$ fermion fields, and $N_s$ scalar fields, with action given by (we follow the conventions in  \cite{Giombi:2025evu})
\begin{equation}\label{Sfull}
	S_{N,N_s}=\int d^dx\left[\frac{1}{2}(\partial\vec{\phi})^2-\Bar{\Psi}\slashed{\partial}\Psi + \frac{g_2}{24}(\vec{\phi}\cdot\vec{\phi})^2+g_1\sum_a \phi_a\Bar{\Psi}\Sigma_a\Psi\right]
\end{equation}
Here,
\begin{equation}\label{phidef}
	\vec{\phi}=\begin{pmatrix}
		\phi_1 & \phi_2 &\dots &\phi_{N_s}
	\end{pmatrix}
\end{equation}
\begin{equation}\label{psidef}
	\Psi=\begin{pmatrix}
		\psi_1 & \dots & \psi_{N_f}
	\end{pmatrix}
\end{equation}
where each $\phi_i$ is a real scalar field, and each $\psi_i$ is a Dirac spinor field. We define the defect to be
\begin{equation}
	S_{defect}=\int_\gamma d\tau \vec{h}\cdot\vec{\phi}
\end{equation}
where $\gamma$ denotes the contour on which the defect is supported and the defect coupling $\vec{h}$ is a $N_s$-dimensional vector. The fixed point values of the coupling constants, as well as some more data from these theories is given in App. \ref{App:AppD}.  We specially state results in the Nambu Jona Lasinio Yukawa (NJLY) model and the Chiral Heisenberg model that are specified by $N_s=2$ and $N_s=3$ respectively, as these theories show interesting properties and map to other known models \cite{Fei:2016sgs,Gracey:1994ux,Gracey:1993cq,PhysRev.122.345,HASENFRATZ199179,PhysRevB.89.205403}.  Here, we further assume that the matrices that enter the Yukawa couplings satisfy
\begin{equation}\label{trcond}
	{\rm tr}_{flavor}{\rm tr}_{spinor}(\Sigma_a\gamma^\mu\Sigma_b\gamma^\nu)=N\eta^{\mu\nu}\delta_{ab} \quad \forall a,b=1,\dots,N_s
\end{equation}
where $\gamma^\mu$ are matrices satisfying the Clifford algebra in $d$ dimensions. Furthermore, for the purpose of our calculation, we also assume the $\Sigma_a$ to additionally obey
\begin{equation}
	\Sigma_a\gamma^\mu\Sigma_b\gamma^\nu\Sigma_a\gamma^\lambda\Sigma_b=(2\delta_{ab}-1)\gamma^\mu\gamma^\nu\gamma^\lambda \quad \forall a,b=1,\dots,N_s
\end{equation}
While these two conditions restrict the allowed $\Sigma_a$, they are sufficient to describe the interesting GNY, NJLY and chiral Heisenberg models.
The cusp anomalous dimension in these theories is given by
\begin{equation}\label{eq:cadYuk}
	\begin{split}
		\Gamma_{\mathbf{h}_1,\mathbf{h}_2}(\varphi=\pi-\Theta)=&-\frac{h_*^2}{4\pi^2}\left(\hat{m}_1\cdot\hat{m}_2\frac{\pi-\Theta}{\sin\Theta}-1\right) \\& +\frac{h_*^2}{64\pi^4}\left(\hat{m}_1\cdot\hat{m}_2\frac{\pi-\Theta}{\sin\Theta}-1\right)\left( g_{1*}^2N+\frac{g_{2*}h_*^2}{6}\log(64e^{-1})\right)\\&
		-\left(\epsilon\frac{h_*^2}{8\pi^2}-\frac{g_{1*}^2Nh_*^2}{128\pi^4}\right)((\hat{m}_1\cdot\hat{m}_2)F'_0(\cos\Theta)-2)\\&        +\frac{g_{2*}h_*^4}{768\pi^8}((\hat{m}_1\cdot\hat{m}_2)I_{11}(\cos\Theta)-8\pi^4+4\pi^4\log8+24\pi^2\zeta(3))\\&
		+\frac{g_{2*}h_*^4}{1024\pi^8}(\left(\frac{1+2(\hat{m}_1\cdot\hat{m}_2)^2}{3}\right)I_{12}(\cos\Theta)-24\pi^2\zeta(3))
	\end{split}
\end{equation}
where $\mathbf{h}_i=h_*\hat{m}_i$ the various constituent functions are given by \cite{Giombi:2025evu,Cuomo:2024psk}
\begin{equation}
	\begin{split}
		I_{11}(\hat{n}_1\cdot\hat{n}_2)&=\int d^{3}\hat{n}\Big[f_4^3(\hat{n}\cdot\hat{n}_1)f_4(\hat{n}\cdot\hat{n}_2)-\frac{\pi^3f_4(\hat{n}_1\cdot\hat{n}_2)}{(2-2\hat{n}\cdot\hat{n}_1)^{\frac{3}{2}}}\Big]\\
		I_{12}(\hat{n}_1\cdot\hat{n}_2)&=\int d^3\hat{n}f_{4}^2(\hat{n}\cdot\hat{n}_1)f_4^2(\hat{n}\cdot\hat{n}_2)\\
		F_{\epsilon}(x)&=\int d\tau \frac{ \exp(-(1-\epsilon)|\tau|)}{(1-2x\exp(-|\tau|)+\exp(-2|\tau|))^{1-\epsilon}}\\
		F'_0(x)&=\frac{dF_{\epsilon}}{d\epsilon} \Big|_{ \epsilon=0}
	\end{split}
\end{equation}
We will be concerned with the expansion of the cusp anomalous dimension in the $\hat{m}_1\sim\hat{m}_2$ limit, as well as the $\varphi\sim0$ limit. The former is simple to extract as the dependence on the internal space angle $\theta=\cos^{-1}(\hat{m}_1\cdot\hat{m}_2)$ is in terms of simple trigonometric functions. The $\varphi\sim0$ is easier to extract in terms of the angle $\Theta\sim\pi$, and hence we have added that notation into the expression given. The expansions of some functions are straightforward to extract, and we give those as
\begin{equation}
	\begin{split}
		\frac{\Pi-\Theta}{\sin\Theta}&=1+\frac{1}{6}(\Pi-\Theta)^2+\frac{7}{360}(\Pi-\Theta)^4+\mathcal{O}((\Pi-\Theta)^6)\\
		F'_0(\cos\Theta)=&2+\frac{1}{9}(\Pi-\Theta)^2-\frac{19}{2700}(\Pi-\Theta)^4+\mathcal{O}((\Pi-\Theta)^6)
	\end{split}
\end{equation}
The expansion of the integral $I_{11}$ is given by
\begin{equation}
	\begin{split}
		I_{11}(\cos\Theta)=&(8\pi^4-4\pi^4\log8-24\pi^2\zeta(3))-\frac{2}{3}(\pi^2(1+6\zeta(3))-2\pi^4+\pi^4\log8)(\pi-\Theta)^2\\&+\frac{1}{90}(14\pi^4-7\pi^4\log8-16\pi^2-42\pi^2\zeta(3))(\pi-\Theta)^4+\mathcal{O}((\pi-\Theta)^6)
	\end{split}
\end{equation}
The expansion for $\mathcal{I}_{12}$ is more non-trivial, and the quadratic coefficient is derived as was done in \cite{Giombi:2025evu}. The quartic coefficient is obtained numerically, and we fit that value to powers of $\pi$ and zeta functions. Doing this, we obtain
\begin{equation}
	\begin{split}
		I_{12}(\cos\Theta)=&24\pi^2\zeta(3)+\frac{8}{9}\pi^2(1+6\zeta(3))(\pi-\Theta)^2+\frac{4}{675}\pi^2(31+132\zeta(3))(\pi-\Theta)^4+\mathcal{O}((\pi-\Theta)^6)
	\end{split}
\end{equation}
In the case of Yukawa CFTs, we can investigate the large N limit as well by looking the theory with a quartic fermion vertex
\begin{equation}
	S=-\int d^{d}x\Big[\Bar{\Psi}\slashed{\partial}\Psi +\frac{g}{2}\Big(\sum_{a=1}^{N_s} (\Bar{\Psi}\Sigma_a\Psi)^2\Big)\Big]
\end{equation}
To develop the large $N$ expansion, we can perform a Hubbard-Stratanovich transformation to obtain the action in terms of auxiliary scalar fields $\{ \sigma_a \}$
\begin{equation}
	S=-\int d^dx\Big[\Bar{\Psi}\slashed{\partial}\Psi +\sum_{a=1}^{N_s} \Big(\frac{1}{\sqrt{N}}\sigma_a\Bar{\Psi}\Sigma_a\Psi -\frac{\sigma_a^2}{2gN}\Big)\Big]
\end{equation}
In this large $N$ treatment, the line defect is obtained by coupling the line to the auxiliary field \cite{giombi2025linedefectsfermioniccfts}
\begin{equation}
	S_{\text{defect}} = h\int_\gamma d\tau \sigma_1
\end{equation}
Here, $\gamma$ is the contour on which the defect is supported, and we have chosen for simplicity the basis in the defect coupling space such that the defect couples to the first auxiliary field $\sigma_1$. For the calculation of the beta function, the contour $\gamma$ will just be a straight line along the $\tau$ direction. We later promote this to a line with a cusp to calculate the cusp anomalous dimension as done earlier. \begin{equation}\label{eq:dsig}
	\Delta_{\sigma}=1+\frac{(b_1+b_2)}{N\pi\mathcal{N}_\sigma}+O(\frac{1}{N^2})
\end{equation}
where we obtain explicitly \cite{Giombi:2025evu,Fei:2016sgs,Gracey:1994ux,Gracey:1993cq}
\begin{equation}
	b_1=\pi\mathcal{N}_\sigma(2-N_s)(\alpha_1-\alpha_2)
\end{equation}
\begin{equation}
	b_2=\pi\mathcal{N}_\sigma N_s\alpha_2\,,
\end{equation}
where
\begin{equation}
	\alpha_1=\frac{2^{d+1}(d-1)\sin(\frac{\pi d}{2})\Gamma(\frac{d-1}{2})}{d(d-2)\pi^{\frac{3}{2}}\Gamma(\frac{d}{2}-1)}
\end{equation}
\begin{equation}
	\alpha_2=\frac{2\Gamma(d-1)}{\Gamma(\frac{d}{2}-1)\Gamma(1-\frac{d}{2})\Gamma(1+\frac{d}{2})\Gamma(\frac{d}{2})}
\end{equation}
\begin{equation}
	\mathcal{N}_\sigma=-\frac{2^d\sin(\frac{\pi d}{2})\Gamma(\frac{d-1}{2})}{\pi^{\frac{3}{2}}\Gamma(\frac{d}{2}-1)}
\end{equation}
We also have the defect coupling fixed point to be
\begin{equation}
	h_*^2=\frac{b_1+b_2}{3c}+O(\frac{1}{N})
\end{equation}
where 
\begin{equation} \label{LargeNc}
	c =  -\frac{\mathcal{N}_{\sigma}^4 \pi^{4}   \Gamma \left(\frac{d - 2 }{2} \right)^2 \left[ (d - 3) \left(\psi \left(\frac{d}{2}-1\right)-\psi (d-3)\right) - 1  \right] }{12  (d - 3) \Gamma(d - 2) \sin \left(\frac{d \pi}{2} \right) } .
\end{equation}
We also have the dimension of the defect scalar to be
\begin{equation}
	\Delta_{\sigma_1}=1-2\frac{b_1+b_2}{N\pi\mathcal{N}_\sigma}
\end{equation}
The cusp anomalous dimension was derived \cite{Giombi:2025evu}. The cusp anomalous dimension at large N is given by
\begin{equation}
	\Gamma_{\hat{m}_1\hat{m}_2}(\theta)=-h_*^2\mathcal{N}_\sigma \Big(\hat{m}_1\cdot\hat{m}_2\frac{\pi-\theta}{\sin\theta}-1\Big)
\end{equation}
When we compute this near $d=4-\epsilon$, we obtain
\begin{equation}
	\Gamma_{\hat{m}_1,\hat{m}_2}(\varphi=\pi-\Theta)=-\frac{1}{8\pi^2}\Bigg[4-N_s+\epsilon\Big(\frac{\pi^2(4-N_s)+3N_s-24}{12}\Big)\Bigg]\Bigg(\hat{m}_1\cdot\hat{m}_2\frac{\pi-\Theta}{\sin\Theta}-1\Bigg)+\mathcal{O}(\frac{1}{N})
\end{equation}
We can now use these in the various cusp sum rules we have derived.
\subsubsection*{Tilt Cusp Sum Rule}\label{sec:WCAsimpCusp}
The tilt identity provides a simple example of the enhancement described above. We use its folded form~(\ref{eq:tilt-folded}) and write $G_t=G_{t,\conn}$ in this example:
\begin{equation}
	\int_{0}^1dx\frac{G_t(x)}{x^2}\log x = \int_0^\frac{1}{2}dx\frac{G_t(x)}{x^2}(\log x+ \log (1-x))
\end{equation}

In the Yukawa theories considered here, the connected correlator begins at $\mathcal{O}(\epsilon)$ \cite{Gimenez-Grau:2022czc,Barrat:2023ivo}:
\begin{equation}
G_t(x)=\frac{g_{2*,0}\epsilon}{8\pi^2}
\left[x\log(1-x)+\frac{x^2}{1-x}\log x\right]+O(\epsilon^2).
\end{equation}
The cusp derivative, however, already has a nonzero $\mathcal{O}(1)$ term. The difference is accounted for by the exchange of the defect scalar $\varphi_1$, which approaches dimension one and produces the ``anomalous" or enhanced contribution discussed in the previous section. 

From the small $x$ behavior of $G_t(x)$ at order $\epsilon$,  we see that there is no contribution coming from an exchanged $\phi_1$ operator to this order. This is consistent with the fact that this block appears with a factor of $C_{tt\phi_1}^2$ which goes as $\mathcal{O}(\epsilon^2)$, and hence first enters in $G_t(x)$ at $\mathcal{O}(\epsilon^2)$. Thus, we see that the subtraction of the problematic block has no effect on the four point function to $\mathcal{O}(\epsilon)$. However, the integral of the block corresponding to $\varphi_1$has the double pole in~(\ref{eq:tilt-pole}), so its contribution starts at order one. Putting everything together, the integrated identity to order $\mathcal{O}(\epsilon)$ becomes
\begin{equation}
	\Gamma^{(0,4)}=-4C_t^2\frac{C_{tt\phi_1}^2}{(\Delta_{\phi_1}-1)^2}+4C_t^2\int_0^\frac{1}{2}dx\frac{G_t(x)(\log x+\log(1-x))}{x^2} + \mathcal{O}(\epsilon^2)
\end{equation}
First, we investigate this identity to $\mathcal{O}(\epsilon^0)$. We can compute the fourth derivative of the cusp anomalous dimension given in Eq.(\ref{eq:cadYuk}) to be
\begin{equation}
	\Gamma^{(0,4)}=-\frac{h_{*,0}^2}{4\pi^2}+\mathcal{O}(\epsilon)
\end{equation}
We have \cite{Barrat:2023ivo,Giombi:2025evu}
\begin{equation}
	C_t=\frac{h_{*,0}^2}{4\pi^2}+\mathcal{O}(\epsilon)
\end{equation}
We also denote
\begin{equation}
	\begin{split}
		C_{tt\phi_1}&=\sum_{n=1}C_{tt\phi_1}^{(n)}\epsilon^n\\
		\Delta_{\phi_1}&=1+\sum_{n=1}\Delta_{\phi_1}^{(n)}\epsilon^n
	\end{split}
\end{equation}
Thus, we obtain
\begin{equation}
	4C_t^2\frac{(C_{tt\phi_1}^{(1)})^2}{(\Delta_{\phi_1}^{(1)}-1)^2}=\frac{h_{*,0}^2}{4\pi^2}
\end{equation}
This gives us
\begin{equation}
	\frac{(C_{tt\phi_1}^{(1)})^2}{(\Delta_{\phi_1}^{(1)})^2}=\frac{\pi^2}{h_{*,0}^2}
\end{equation}
By diagrammatic calculations to one loop \cite{Barrat:2023ivo,Giombi:2025evu}, we have
\begin{equation}
	\Delta_{\phi}=1+\epsilon\frac{2(4-N_s)}{(N+8-2N_s)}+\mathcal{O}(\epsilon^2)
\end{equation}
\begin{equation}\label{eq:Ctto1eps1}
	C_{tt\phi_1}=\epsilon\frac{2\pi(4-N_s)}{h_{*,0}(N+8-2N_s)}+\mathcal{O}(\epsilon^2)
\end{equation}
Using these, we can compute 
\begin{equation}
	\frac{(C_{tt\phi1}^{(1)})^2}{(\Delta_{\phi_1}^{(1)}-1)^2}=\frac{\pi^2}{h_{*,0}^2}
\end{equation}
Thus, we explicitly see the identity is satisfied to $\mathcal{O}(\epsilon^0)$. Next, we can use the identity to $\mathcal{O}(\epsilon)$. The expression for $\Gamma^{(0,4)}$ is 
\begin{equation}
	\Gamma^{(0,4)}=-\frac{h_{*}^2}{4\pi^2}+\frac{h_{*,0}^2\epsilon}{4\pi^2}\Big(-\frac{h_{*,1}^2}{h_{*,0}^2}+3+\frac{2N+(4-N_s)(1+\frac{4\zeta(3)}{\pi^2})}{N+8-2N_s}\Big)+\mathcal{O}(\epsilon^2)
\end{equation}
We also have
\begin{equation}
	C_t=\frac{h_{*,0}^2}{4\pi^2}\Big(1+\epsilon\Big[\frac{h_{*,1}^2}{h_{*,0}^2}-\frac{N+4-N_s}{N+8-2N_s}\Big]\Big)+\mathcal{O}(\epsilon^2)
\end{equation}
Integrating the four point function gives us
\begin{equation}
	\int_0^\frac{1}{2}dx\frac{G_t(x)}{x^2}(\log x+\log(1-x))=\frac{3g_{2*,0}\epsilon\zeta(3)}{8\pi^2}
\end{equation}
We can now use these expressions to obtain
\begin{equation}
	4C_t^2\frac{C_{tt\phi_1}^2}{(\Delta_{\phi}-1)^2}=\frac{h_{*,0}^2}{4\pi^2}+\epsilon\Big[\frac{h_{*,1}^2}{4\pi^2}-\frac{h_{*,0}^2}{4\pi^2}\Big(\frac{4+N-N_s}{N+8-2N_s}\Big)\Big]+\mathcal{O}(\epsilon^2)
\end{equation}
We can look at the $\mathcal{O}(\epsilon)$ terms on both sides to obtain
\begin{equation}
	\Bigg[\frac{C_{tt\phi_1}^2}{(\Delta_{\phi}-1)^2}\Bigg]^{(1)}=\frac{\pi^2}{h_{*,0}^2}\Big(\frac{4+N-N_s}{N+8-2N_s}\Big)-\frac{h_{*,1}^2\pi^2}{h_{*,0}^4}
\end{equation}
This gives us
\begin{equation}\label{eq:Ctto1eps2}
	C_{tt\mathcal{O}_1}^{(2)}=\frac{C_{tt\mathcal{O}_1}^{(1)}}{2}\Bigg(\Big(\frac{4+N-N_s}{N+8-2N_s}\Big)-\frac{h_{*,1}^2}{h_{*,0}^2}+2\frac{\Delta_1^{(2)}}{\Delta_1^{(1)}}\Bigg)
\end{equation}
Thus, we see that, due to weak coupling anomaly effect, the identity allows one to fix the $\mathcal{O}(\epsilon^2)$ term in the OPE coefficient, from the knowledge of the cusp anomalous dimension to $\mathcal{O}(\epsilon)$ and the anomalous dimension of $\varphi_1$ to $\mathcal{O}(\epsilon^2)$ (which is known and easier to compute 
than the OPE coefficient). 

In the special case of the $O(N_s)$ model, setting $N=0$, we obtain
\begin{equation}
	C_{tt\phi_1}^{(2)}=-\frac{\pi(9N_s^2+127N_s+494)}{4(N_s+8)^{\frac{5}{2}}}
\end{equation}
This matches what was obtained in \cite{Girault:2025kzt} using the analogous weak coupling anomaly effect in the double-soft (or Riemann tensor) constraint.

We can also investigate the use of the identity in the large N limit of the theory, where we have $G_{t}\sim\mathcal{O}(\frac{1}{N})$. We have 
\begin{equation}
	\Gamma_{\hat{m}_1,\hat{m}_2}(\varphi=\pi-\Theta)=-h_*^2\mathcal{N}_\sigma\Bigg(\hat{m}_1\cdot\hat{m}_2\frac{\pi-\Theta}{\sin\Theta}-1\Bigg)+\mathcal{O}(\frac{1}{N})
\end{equation}
From the relation between the second derivative of the cusp anomalous dimension and $C_t$, we obtain
\begin{equation}
	C_t=h_*^2\mathcal{N}_\sigma
\end{equation}
We also have $\Gamma^{(0,4)}=-h_*^2\mathcal{N}_\sigma$. Since $G_{t}\sim\mathcal{O}(\frac{1}{N})$\footnote{One can see this by noticing that the diagram contributing to the four point function at lowest order contains four Yukawa interaction vertices (interactions between two fermions and the auxiliary field), and thus, the diagram goes as $\mathcal{O}(\frac{1}{N})$}, the only contribution from the integral will be the anomalous term. Unlike the earlier calculation where the anomalous term came from the perturbative series in the dimensional regulator, we have the anomalous term to come from a perturbative series in $\frac{1}{N}$. We already know the dimension of the defect scalar field of dimension near 1 has corrections at $\mathcal{O}(\frac{1}{N})$, and we know this correction precisely. Thus, we can compute the OPE coefficient similarly to how we did earlier. We have at $\mathcal{O}(N^0)$
\begin{equation}
	\Gamma^{(0,4)}=-h_*^2\mathcal{N}_\sigma=-\frac{4C_t^2C_{tt\sigma_1}^2}{(\Delta_{\sigma_1}-1)^2}
\end{equation}
Thus, we obtain
\begin{equation}
	C_{tt\sigma_1}^2=\frac{(\Delta_{\sigma_1}-1)^2}{4h_*^2\mathcal{N}_\sigma}+\mathcal{O}(\frac{1}{N^3})
\end{equation}
Expanding this at $d=4-\epsilon$, and taking $\epsilon\rightarrow0$ gives us
\begin{equation}
	C_{tt\sigma_1}=\Big(\pi\sqrt{8-2N_s}\epsilon-\frac{\pi(\pi^2(4-N_s)+3(8-N_s))}{6\sqrt{8-2N_s}}\epsilon^2+\mathcal{O}(\epsilon^3)\Big)\frac{1}{N}+\mathcal{O}(\frac{1}{N^2})
\end{equation}
This matches what we would obtain if we take the large N limit in Eq.(\ref{eq:Ctto1eps1}) and Eq.(\ref{eq:Ctto1eps2}).
\subsubsection*{Displacement Cusp Sum Rule}
We can now similarly analyze the displacement cusp sum rule. In this case, the integral constraint requires subtractions from several low-dimensional exchanges. We organize them by their limiting dimensions $\Delta_{\OO}\to k$, with $k=1,2,3$, and denote their squared OPE coefficients and dimension shifts by the expansions below. When several operators share a limiting dimension, the identity generally constrains a weighted sum of their data rather than each operator individually.

From \cite{Gimenez-Grau:2022czc}, we have
\begin{equation}
	G_D(x)=\frac{g_{2*,0}\epsilon}{40\pi^2}I_3(x)
\end{equation}
where
\begin{equation}
	I_3(x)=\frac{(x^2-x+1)x^2}{(1-x)^2}+\frac{1}{2}(2x^2+x+2)x\log(1-x)+\frac{(2x^2-5x+5)x^4}{2(1-x)^2}\log x
\end{equation}
Unlike in the case of the tilt operator identity, we have several anomalous dimensions. Thus, to avoid cluttering the equations, we define the following
\begin{equation}
	\begin{split}
		C_{DD\mathcal{O}_1}^2=\sum_{n=0}p_{1n}^{\mathcal{O}_1}\epsilon^n,\quad
		C_{DD\mathcal{O}_2}^2=\sum_{n=0}p_{2n}^{\mathcal{O}_2}\epsilon^n,\quad
		C_{DD\mathcal{O}_3}^2=\sum_{n=0}p_{3n}^{\mathcal{O}_3}\epsilon^n\quad
	\end{split}
\end{equation}
as well as
\begin{equation}
	\begin{split}
		\Delta_{\mathcal{O}_1}=1+\sum_{n=1}q_{1n}^{\mathcal{O}_1}\epsilon^n, \quad
		\Delta_{\mathcal{O}_2}=2+\sum_{n=1}q_{2n}^{\mathcal{O}_2}\epsilon^n,\quad
		\Delta_{\mathcal{O}_3}=3+\sum_{n=1}q_{3n}^{\mathcal{O}_3}\epsilon^n
	\end{split}
\end{equation}
Here, $\mathcal{O}_k$ indicates a generic operator of dimension near $k$, and $\Delta_{\mathcal{O}_k}$ denotes its dimension. We have $p_{10}^{\mathcal{O}_1}=p_{20}^{\mathcal{O}_2}=p_{30}^{\mathcal{O}_3}=p_{11}^{\mathcal{O}_1}=p_{21}^{\mathcal{O}_2}=p_{31}^{\mathcal{O}_3}=0$. Unlike in the case of the tilt operator identity where we could subtract the entire anomalous conformal block without it becoming computationally cumbersome, we cannot do that in this case. Thus, we perform the partial subtraction where we only subtract terms up to cubic polynomial power. We have
\begin{equation}
	\begin{split}
		\Gamma^{(4,0)}=&-\frac{7h_{*,0}^2}{60\pi^2}+\epsilon\Bigg(-\frac{7h_{*,1}^2}{60\pi^2}+\frac{19h_{*,0}^2}{900\pi^2}+\frac{43g_{1*,0}^2Nh_{*,0}^2}{7500\pi^4}\\&+\frac{g_{2*,0}h_{*,0}^4}{800\pi^6}\Big(3\zeta(3)-1+\frac{35\pi^2}{12}\Big)\Bigg)
	\end{split}
\end{equation} 
We also know \cite{Giombi:2025evu}
\begin{equation}
	C_D=\frac{h_{*,0}^2}{2\pi^2}+\epsilon\Big(\frac{h_{*,1}^2}{2\pi^2}+\frac{h_{*,0}^2(4-N_s)}{6\pi^2(8+N-2N_s)}\Big)
\end{equation}
We can evaluate integral of the four point function after incorporating all anomalous terms, and we obtain
\begin{equation}
	\begin{split}
		\int_{0}^1dx\frac{\frac{3}{2}+2(x^2-x+1)\log x}{x^4}G_D(x)&=-2\sum_{\mathcal{O}_3}\frac{p_{32}^{\mathcal{O}_3}}{(q_{31}^{\mathcal{O}_3})^2}-\frac{5}{3}\sum_{\mathcal{O}_1}\frac{p_{12}^{\mathcal{O}_1}}{(q_{11}^{\mathcal{O}_1})^2}\\&+\frac{g_{2*,0}\epsilon}{40\pi^2}\Big(9\zeta(3)-3-\frac{\pi^2}{2}\Big)\\&-\epsilon\frac{
			5\left(
			3p_{12}^{\phi_1}q_{11}^{\phi_1}
			-2p_{11}^{\phi_1}\left(q_{11}^{\phi_1}\right)^2
			-6p_{11}^{\phi_1}q_{12}^{\phi_1}
			\right)
		}{
			9\left(q_{11}^{\phi_1}\right)^3
		}\\&+\epsilon\sum_{\mathcal{O}_3}\Bigg(-\frac{2p_{32}^{\mathcal{O}_3}}
		{\left(q_{31}^{\mathcal{O}_3}\right)^2}
		+
		p_{31}^{\mathcal{O}_3}
		\left(
		\frac{4q_{32}^{\mathcal{O}_3}}
		{\left(q_{31}^{\mathcal{O}_3}\right)^3}
		+
		\frac{3}
		{q_{31}^{\mathcal{O}_3}}
		\right)\Bigg)
	\end{split}
\end{equation}
We equate this to 
\begin{equation}
	\begin{split}
		\frac{15\Gamma^{(4,0)}}{C_D^2}=&-\frac{7\pi^2}{h_{*,0}^2}+\epsilon\Bigg(\frac{\pi^2}{h_{*,0}^2}\Big[\frac{7h_{*,1}^2}{h_{*,0}^2}+\frac{35N+36(4-N_s)}{5(N+8-2N_s)}\Big]\\&+\frac{g_{2*,0}}{40\pi^2}\Big[3\zeta(3)-1+\frac{35\pi^2}{12}\Big]\Bigg)+\mathcal{O}(\epsilon^2)
	\end{split}
\end{equation}
First, we look at the leading order terms i.e. the terms of $\mathcal{O}(\epsilon^0)$. We have
\begin{equation}
	-\frac{7\pi^2}{h_{*,0}^2}=-2\sum_{\mathcal{O}_3}\frac{p_{32}^{\mathcal{O}_3}}{(q_{31}^{\mathcal{O}_3})^2}-\frac{5}{3}\sum_{\mathcal{O}_1}\frac{p_{12}^{\mathcal{O}_1}}{(q_{11}^{\mathcal{O}_1})^2}
\end{equation}
There is only one operator of dimension near one, and it is $\phi_1$. From the known leading order OPE coefficients\cite{Gimenez-Grau:2022czc}, we know that
\begin{equation}
	\sum_{\mathcal{O}_1}\frac{p_{12}^{\mathcal{O}_1}}{(q_{11}^{\mathcal{O}_1})^2}=\frac{\pi^2}{h_{*,0}^2}
\end{equation}
Thus, we obtain 
\begin{equation}
	\sum_{\mathcal{O}_3}\frac{p_{32}^{\mathcal{O}_3}}{(q_{31}^{\mathcal{O}_3})^2}=\frac{8\pi^2}{3h_{*,0}^2}
\end{equation}
Next, we look at the terms of $\mathcal{O}(\epsilon)$. We have
\begin{equation}
	\begin{split}
		&\Bigg(\frac{\pi^2}{h_{*,0}^2}\Big[\frac{7h_{*,1}^2}{h_{*,0}^2}+\frac{35N+36(4-N_s)}{5(N+8-2N_s)}\Big]+\frac{g_{2*,0}}{40\pi^2}\Big[3\zeta(3)-1+\frac{35\pi^2}{12}\Big]\Bigg)\\&=\frac{g_{2*,0}}{40\pi^2}\Big(9\zeta(3)-3-\frac{\pi^2}{2}\Big)-\frac{
			5\left(
			3p_{12}^{\phi_1}q_{11}^{\phi_1}
			-2p_{11}^{\phi_1}\left(q_{11}^{\phi_1}\right)^2
			-6p_{11}^{\phi_1}q_{12}^{\phi_1}
			\right)
		}{
			9\left(q_{11}^{\phi_1}\right)^3
		}\\&+\sum_{\mathcal{O}_3}\Bigg(-\frac{2p_{32}^{\mathcal{O}_3}}
		{\left(q_{31}^{\mathcal{O}_3}\right)^2}
		+
		p_{31}^{\mathcal{O}_3}
		\left(
		\frac{4q_{32}^{\mathcal{O}_3}}
		{\left(q_{31}^{\mathcal{O}_3}\right)^3}
		+
		\frac{3}
		{q_{31}^{\mathcal{O}_3}}
		\right)\Bigg)
	\end{split}
\end{equation}
Simplifying this, we obtain
\begin{equation}
	\begin{split}
		\Bigg(\frac{\pi^2}{h_{*,0}^2}\Big[\frac{7h_{*,1}^2}{h_{*,0}^2}+\frac{35N+36(4-N_s)}{5(N+8-2N_s)}\Big]+\frac{37g_{2*,0}}{160}\Bigg)&=-\frac{
			5\left(
			3p_{12}^{\phi_1}q_{11}^{\phi_1}
			-2p_{11}^{\phi_1}\left(q_{11}^{\phi_1}\right)^2
			-6p_{11}^{\phi_1}q_{12}^{\phi_1}
			\right)
		}{
			9\left(q_{11}^{\phi_1}\right)^3
		}\\&+\sum_{\mathcal{O}_3}\Bigg(-\frac{2p_{32}^{\mathcal{O}_3}}
		{\left(q_{31}^{\mathcal{O}_3}\right)^2}
		+
		p_{31}^{\mathcal{O}_3}
		\left(
		\frac{4q_{32}^{\mathcal{O}_3}}
		{\left(q_{31}^{\mathcal{O}_3}\right)^3}
		+
		\frac{3}
		{q_{31}^{\mathcal{O}_3}}
		\right)\Bigg)
	\end{split}
\end{equation}
We cannot simplify this beyond this point, and we leave this relation as a sum rule we obtain from the identity.\\
We can also look at the large N limit of Yukawa CFTs, and apply the identity in that case. As before, the cusp anomalous dimension is given by 
\begin{equation}
	\Gamma_{\hat{m}_1,\hat{m}_2}(\varphi=\pi-\Theta)=-h_*^2\mathcal{N}_\sigma\Bigg(\hat{m}_1\cdot\hat{m}_2\frac{\pi-\Theta}{\sin\Theta}-1\Bigg)+\mathcal{O}(\frac{1}{N})
\end{equation}
As was the case for the tilt operators, we have $G_D\sim\mathcal{O}(\frac{1}{N})$. We shall only concern ourselves with using the identity $\mathcal{O}(N^0)$. First, we use the relation between $C_D$ and the second derivative of the cusp anomalous dimension to obtain
\begin{equation}
	C_D=2h_*^2\mathcal{N}_\sigma
\end{equation} 
We also have
\begin{equation}
	\Gamma^{(4,0)}=-\frac{7}{15}h_*^2\mathcal{N}_\sigma+\mathcal{O}(\frac{1}{N})
\end{equation}
Define the OPE coefficients and dimensions in a perturbative series in $\frac{1}{N}$
\begin{equation}
	\begin{split}
		C_{DD\mathcal{O}_1}^2=\sum_{n=2}u_{1n}^{\mathcal{O}_1}\frac{1}{N^n},\quad
		C_{DD\mathcal{O}_2}^2=\sum_{n=2}u_{2n}^{\mathcal{O}_2}\frac{1}{N^n},\quad
		C_{DD\mathcal{O}_3}^2=\sum_{n=2}u_{3n}^{\mathcal{O}_3}\frac{1}{N^n},\quad
	\end{split}
\end{equation}
and
\begin{equation}
	\begin{split}
		\Delta_{\mathcal{O}_1}=1+\sum_{n=1}v_{1n}^{\mathcal{O}_1}\frac{1}{N^n},\quad
		\Delta_{\mathcal{O}_2}=2+\sum_{n=1}v_{2n}^{\mathcal{O}_2}\frac{1}{N^n},\quad
		\Delta_{\mathcal{O}_3}=3+\sum_{n=1}v_{3n}^{\mathcal{O}_3}\frac{1}{N^n},\quad
	\end{split}
\end{equation}
where $\mathcal{O}_k$ denote operators of dimension near $k$. The leading terms in the OPE coefficients are at quadratic order as the three point functions of the operators vary linearly in $\frac{1}{N}$. Thus, we obtain
\begin{equation}
	-\frac{7}{4h_*^2\mathcal{N}_\sigma}=-2\sum_{\mathcal{O}_3}\frac{u_{32}^{\mathcal{O}_3}}{(v_{31}^{\mathcal{O}_3})^2}-\frac{5}{3}\frac{u_{12}^{\sigma_1}}{(v_{11}^{\sigma_1})^2}
\end{equation}
where we use the fact that there is only one operator $\sigma_1$ of dimension near one. This can then be expanded at $d=4-\epsilon$ to obtain a relation between the $u$ and $v$ coefficients at different orders in $\epsilon$. We omit writing the explicit expressions, but they may be obtained by standard series expansion techniques. 

\subsubsection*{Mixed Cusp Sum Rule}\label{sec:MOI4}
Let us now analyze the consequences of the mixed cusp sum rule. 
The mixed identity involves the common-channel products $p_{\OO}$ and the ordered $D\times t$ coefficients $q_{\OO},r_{\OO}$ defined in~(\ref{eq:mixed-ope}). The relevant subtractions involve operators with dimension near 1,2,3, and their contributions are analyzed in detail below.  

We have \cite{Gimenez-Grau:2022czc}
\begin{equation}
	G_{DDtt}(x)=-\frac{g_{2*,0}\epsilon}{144\pi^2}I_{2}(x)
\end{equation}
where
\begin{equation}
	I_{2}(x)=\frac{x^2}{1-x}-x(x+2)\log|1-x|+\frac{x^4}{(1-x)^2}\log x
\end{equation}
From this, we can use crossing relations to obtain the other two four point functions as
\begin{equation}
	\begin{split}
		&G_{DttD}(x)=\frac{x^3}{(1-x)^2}G_{DDtt}(1-x)\\
		&G_{DtDt}(x)=x^3G_{DDtt}(\frac{1}{x})
	\end{split}
\end{equation}
As before, we introduce some notation to avoid clutter. We keep it more descriptive than earlier due to the presence of multiple types of OPE coefficients. We define
\begin{equation}
	\begin{split}
		C_{DD\mathcal{O}_k}C_{tt\mathcal{O}_k}=\sum_{n=0}p_{DDtt,kn}^{\mathcal{O}_k}\epsilon^n,\quad
		C_{Dt\mathcal{O}_k}C_{Dt\mathcal{O}_k}=\sum_{n=0}p_{DtDt,kn}^{\mathcal{O}_k}\epsilon^n
	\end{split}
\end{equation}
as well as
\begin{equation}
	\begin{split}
		\Delta_{\mathcal{O}_k}=k+\sum_{n=1}q_{kn}^{\mathcal{O}_k}\epsilon^n
	\end{split}
\end{equation}
where $\mathcal{O}_k$ are generic operators of dimension near $k$ with dimension $\Delta_{\mathcal{O}_k}$. We will be concerned with anomalies coming from terms with $k=1,2,3$. We have $p_{DDtt,10}^{\mathcal{O}_1}=p_{DDtt,20}^{\mathcal{O}_2}=p_{DDtt,30}^{\mathcal{O}_3}=p_{DDtt,11}^{\mathcal{O}_1}=p_{DDtt,31}^{\mathcal{O}_3}=p_{DtDt,20}^{\mathcal{O}_2}=p_{DtDt,21}^{\mathcal{O}_2}=0$. By symmetry, we also have $p_{DtDt,1n}^{\mathcal{O}_1}=0$ for all $n$. By looking at the function $G_{DDtt}$, we also have $\sum_{\mathcal{O}_2} p_{DDtt,21}^{\mathcal{O}_2}=-\frac{g_{2*,0}}{48\pi^2}$\\
We have
\begin{equation}
	\begin{split}
		\Gamma^{(2,2)}=&\frac{h_{*0}^2}{12\pi^2}+\epsilon\Bigg(\frac{h_{*,1}^2}{12\pi^2}+\frac{h_{*,0}^2}{36\pi^2}\\&-\frac{g_{1*,0}^2Nh_{*,0}^2}{144\pi^4}-\frac{g_{2*,0}h_{*,0}^4}{1728\pi^6}\Big[1+\frac{9\pi^2}{2}+6\zeta(3)\Big] \Bigg)+\mathcal{O}(\epsilon^2)
	\end{split}
\end{equation}
We also have \cite{Giombi:2025evu}
\begin{equation}
	\begin{split}
		&C_D=\frac{h_{*,0}^2}{2\pi^2}+\epsilon\Big(\frac{h_{*,1}^2}{2\pi^2}+\frac{h_{*,0}^2(4-N_s)}{6\pi^2(8+N-2N_s)}\Big)+\mathcal{O}(\epsilon^2)\\&
		C_t=\frac{h_{*,0}^2}{4\pi^2}+\epsilon\Big(\frac{h_{*,1}^2}{4\pi^2}-\frac{h_{*,0}^2(4+N-N_s)}{4\pi^2(8+N-2N_s)}\Big)+\mathcal{O}(\epsilon^2)
	\end{split}
\end{equation}
We evaluate the integral of the four point functions to be
\begin{equation}
	\begin{split}
		&\int_0^1dx\Bigg(\log x \Big(\frac{G_{DDtt}(x)}{x^2}+\frac{G_{DtDt}(x)}{x^3}+\frac{G_{DttD}(x)}{x^3}\Big)+\frac{1-x}{x^2}G_{DtDt}(x)+\frac{(1-x)}{x^4}G_{DDtt}(x)\Bigg)\\&=-\sum_{\mathcal{O}_1}\frac{p_{DDtt,12}^{\mathcal{O}_1}}{(q_{11}^{\mathcal{O}_1})^2}-2\sum_{\mathcal{O}_2}\frac{p_{DtDt,22}^{\mathcal{O}_2}}{(q_{21}^{\mathcal{O}_2})^2}+\epsilon\Bigg(\frac{g_{2*,0}}{144\pi^2}\Big[18\zeta(3)+\frac{1}{2}-\frac{\pi^2}{3}\Big]-\frac{1}{6}\sum_{\mathcal{O}_1}\frac{p_{DDtt,12}^{\mathcal{O}_1}}{q_{11}^{\mathcal{O}_1}}+\frac{3}{2}\sum_{\mathcal{O}_2}p_{DDtt,21}^{\mathcal{O}_2}\\&+\sum_{\mathcal{O}_3}\frac{p_{DDtt,32}^{\mathcal{O}_3}}{q_{31}^{\mathcal{O}_3}}+\sum_{\mathcal{O}_1}\frac{2p_{DDtt,12}^{\mathcal{O}_1}q_{12}^{\mathcal{O}_1}-p_{DDtt,13}^{\mathcal{O}_1}q_{11}^{\mathcal{O}_1}}{(q_{11}^{\mathcal{O}_1})^3}+2\sum_{\mathcal{O}_2}\frac{2p_{DtDt,22}^{\mathcal{O}_2}q_{22}^{\mathcal{O}_2}-p_{DtDt,23}^{\mathcal{O}_2}q_{21}^{\mathcal{O}_2}}{(q_{21}^{\mathcal{O}_2})^3}\Bigg)\\&+\mathcal{O}(\epsilon^2)
	\end{split}
\end{equation}
We equate this to
\begin{equation}
	\begin{split}
		-\frac{9\Gamma^{(2,2)}}{2C_DC_t}=&-\frac{3\pi^2}{h_{*,0}^2}+\epsilon\Bigg(\frac{\pi^2}{h_{*,0}^2}\Big[\frac{3h_{*,1}^2}{h_{*,0}^2}+\frac{2N_s+N-8}{N+8-2N_s}-1\Big]+\frac{g_{2*,0}}{48\pi^2}\Big[6\zeta(3)+1+\frac{9\pi^2}{2}\Big]\Bigg)+\mathcal{O}(\epsilon^2)
	\end{split}
\end{equation}
Comparing these two expressions to $\mathcal{O}(\epsilon^0)$, we obtain
\begin{equation}
	-\frac{3\pi^2}{h_{*,0}^2}=-\sum_{\mathcal{O}_1}\frac{p_{DDtt,12}^{\mathcal{O}_1}}{(q_{11}^{\mathcal{O}_1})^2}-2\sum_{\mathcal{O}_2}\frac{p_{DtDt,22}^{\mathcal{O}_2}}{(q_{21}^{\mathcal{O}_2})^2}
\end{equation}
We know that there is only one operator $\phi_1$ of dimension near 1 . We also know that
\begin{equation}
	\frac{p_{DDtt,12}^{\phi_1}}{(q_{11}^{\phi_1})^2}=\frac{\pi^2}{h_{*,0}^2}
\end{equation}
Thus, we obtain
\begin{equation}
	\sum_{\mathcal{O}_2}\frac{p_{DtDt,22}^{\mathcal{O}_2}}{(q_{21}^{\mathcal{O}_2})^2}=\frac{\pi^2}{h_{*,0}^2}
\end{equation}
We know that there is only one operator in this theory that gives a non zero OPE coefficient with one displacement and one tilt operator. This operator is $\partial_\perp t$ where $\partial_\perp$ denotes the partial derivative in the same direction as the displacement operator $D$. We can use the OPE data for this operator \cite{Gimenez-Grau:2022czc}, and indeed verify that
\begin{equation}
	\frac{p_{DtDt,22}^{\partial_\perp t}}{(q_{21}^{\partial_\perp t})^2}=\frac{\pi^2}{h_{*,0}^2}
\end{equation}
Next, we look at terms in the identity at $\mathcal{O}(\epsilon)$. We once again utilize the fact that there is only one operator of dimension near 1, and that the $DtDt$ OPE has only one exchanged operator of dimension near $2$, and drop the summations over the corresponding terms. From data, as well as soft sum rules and (refer to insertion identity verification) that
\begin{equation}
	\begin{split}
		&\frac{1}{6}\frac{p_{DDtt,12}^{\phi_1}}{q_{11}^{\phi_1}}=\frac{g_{2*,0}}{288}\\
		&\sum_{\mathcal{O}_3}\frac{p_{DDtt,32}^{\mathcal{O}_3}}{q_{31}^{\mathcal{O}_3}}=0
	\end{split}
\end{equation} 
We obtain
\begin{equation}
	\begin{split}
		\Bigg(\frac{\pi^2}{h_{*,0}^2}\Big[\frac{3h_{*,1}^2}{h_{*,0}^2}&+\frac{2N_s+N-8}{N+8-2N_s}-1\Big]+\frac{g_{2*,0}}{432\pi^2}(43\pi^2-6)\Bigg)\\&=\frac{2p_{DDtt,12}^{\phi_1}q_{12}^{\phi_1}-p_{DDtt,13}^{\phi_1}q_{11}^{\phi_1}}{(q_{11}^{\phi_1})^3}+2\frac{2p_{DtDt,22}^{\partial_\perp t}q_{22}^{\partial_\perp t}-p_{DtDt,23}^{\partial_\perp t}q_{21}^{\partial_\perp t}}{(q_{21}^{\partial_\perp t})^3}
	\end{split}
\end{equation}
We may also apply the identity in the large N limit for Yukawa CFTs. From the cusp anomalous dimension mentioned earlier, we obtain
\begin{equation}
	\Gamma^{(2,2)}=\frac{1}{3}h_*^2\mathcal{N}_\sigma
\end{equation}
As we did earlier, we define the OPE coeffiecients and dimensions in terms of a perturbative expansion in $\frac{1}{N}$
\begin{equation}
	\begin{split}
		C_{DD\mathcal{O}_k}C_{tt\mathcal{O}_k}=\sum_{n=2}u_{DDtt,kn}^{\mathcal{O}_k}\big(\frac{1}{N}\big)^n,\quad
		C_{Dt\mathcal{O}_k}C_{Dt\mathcal{O}_k}=\sum_{n=2}u_{DtDt,kn}^{\mathcal{O}_k}\big(\frac{1}{N}\big)^n
	\end{split}
\end{equation}
as well as
\begin{equation}
	\begin{split}
		\Delta_{\mathcal{O}_k}=k+\sum_{n=1}v_{kn}^{\mathcal{O}_k}\big(\frac{1}{N}\big)^n
	\end{split}
\end{equation}
where $\mathcal{O}_k$ are generic operators of dimension near $k$. Thus, we obtain the identity at $\mathcal{O}(N^0)$ to give
\begin{equation}
	-\frac{3}{4h_*^2\mathcal{N}_\sigma}=-\frac{u_{DDtt,12}^{\sigma_1}}{(v_{11}^{\sigma_1})^2}-2\sum_{\mathcal{O}_2}\frac{u_{DtDt,22}^{\mathcal{O}_2}}{(v_{21}^{\mathcal{O}_2})^2}
\end{equation}
where we use the fact that there is only one operator $\sigma_1$ of dimension near one. This can then be expanded at $d=4-\epsilon$ to obtain a relation between the $u$ and $v$ coefficients at different orders in $\epsilon$. We omit writing the explicit expressions, but they may be obtained by standard series expansion techniques. 
\subsection{$\mathcal{N}=4$ Super Yang-Mills at Strong Coupling}
In this section, we consider the $\frac{1}{2}$ BPS Wilson Line in ${\cal N}=4$ SYM at strong coupling, using results that are known up to three-loop order in the strong coupling expansion combining direct 
string theory calculations, analytic bootstrap, and constraints from superconformal symmetry. 

The strong-coupling displacement calculation in this case illustrates a different role of analytic continuation. The integral representation converges for exchanged dimensions above three, whereas the operator $\varphi_{\parallel}$ approaches dimension two. Its block must therefore be subtracted and added back by continuation. As is explicit in~(\ref{eq:D-coefficients}), the continued folded weight is regular at dimension two, so this exchange does not receive an inverse-anomalous-dimension enhancement. The need to regularize this contribution is distinct from the weak coupling anomaly. We use the independently known dimension and OPE coefficient to implement the subtraction and test the cusp identity.

The $\frac{1}{2}$ BPS Wilson Line in Euclidean signature is given by
\begin{equation}
	W=Tr\Bigg[P\exp \Big(i\int_{\gamma} dx^\mu A_\mu+\int_{\gamma} |dx|n_{I}\Phi^I\Big)\Bigg]
\end{equation}
where the trace is in the fundamental representation, $n_I$ is a unit $SO(6)_R$ vector, and $\gamma$ is the contour supporting the defect, which we consider to be a line. Inserting this defect preserves 16 of the 32 supercharges, and breaks the R-symmetry down from $SO(6)_R$ to $SO(5)_R$. We consider the Wilson line made of two such $\frac{1}{2}$ BPS half-lines that meet at an angle $\varphi$, where $\varphi=0$ is the straight line case. We also take the relative angle between the internal space orientations of the two lines to be $\theta$. For general $\varphi$, $\theta$, such line operator is not globally BPS and it has a generalized cusp anomalous dimension $\Gamma(\varphi,\theta)$. The configurations $\theta=\varphi$ are supersymmetric and in this case one has $\Gamma(\theta,\theta)=0$. 
As in the general setup of our derivations, here we will be interested in the behavior of the cusp anomalous dimension near the configuration $\varphi=\theta=0$. We denote the coupling by $g\equiv \frac{\sqrt{\lambda}}{4\pi}$, where $\lambda$ is the 't Hooft coupling. The expressions for the cusp anomalous dimension and its expansion have been computed in several different papers \cite{Drukker_2011,Correa:2012at,Drukker_1999, Correa_2012_2,Grozin_2016,Correa_2012_3,Kruczenski_2002,Drukker_2013}. We will use the expansion from \cite{Cavaglia:2022yvv} 
\begin{equation}\label{eq:CuspanomSYM}
	\Gamma(\varphi,\theta)=\frac{\cos\varphi-\cos\theta}{\sin\varphi}\frac{2\varphi}{1-\frac{\varphi^2}{\pi^2}}\mathbb{B}(g,\varphi)+\Big(\frac{\cos\varphi-\cos\theta}{\sin\varphi}\Big)^2\varphi^2\mathbb{C}(g,\varphi)+\dots
\end{equation} 
For the purpose of our calculations, this expansion is sufficient, and we don't need the further terms. The coefficients $\mathbb{B}$ and $\mathbb{C}$ are the Bremsstrahlung and the Curvature function respectively. These are functions of the coupling, as well as the real space angle $\varphi$. Since we work with terms up to at most quartic order, we do not need to worry about the angular dependence of the curvature function, and we simply consider $\mathbb{C}(g,\varphi)=\mathbb{C}(g)$ where the latter is the value of the function at $\varphi=0$. We will however, need the angular dependence of the Bremsstrahlung function.  
From supersymmetric localization techniques \cite{Correa:2012at,Fiol_2012} as well as integrability \cite{Drukker_2001,Drukker_2006,Pestun_2012,Erickson_2000}, the Bremsstrahlung function was computed to be
\begin{equation}\label{eq:bremsgen}
	\mathbb{B}(g)=\frac{g}{\pi}\frac{I_2(4\pi g)}{I_1(4 \pi g)}
\end{equation} 
The full function is then given by \cite{Correa:2012at,Correa_2012_2} 
\begin{equation}
	\mathbb{B}(g,\varphi)=\mathbb{B}\Big(g\sqrt{1-\frac{\varphi^2}{\pi^2}}\Big)
\end{equation}
Expanding the near-BPS expression (\ref{eq:CuspanomSYM}) to fourth order in the angles gives the relations
\begin{align}
\Gamma^{(4,0)}
&= 6\mathbb{C}(g)-2\mathbb{B}(g)
-\frac{24}{\pi^2}\left(\mathbb{B}(g)-\frac{g}{2}\mathbb{B}'(g)\right),\\
\Gamma^{(0,4)}
&= 6\mathbb{C}(g)-2\mathbb{B}(g),\\
\Gamma^{(2,2)}
&= -2\mathbb{C}(g)+\frac{2}{3}\mathbb{B}(g)
+\frac{4}{\pi^2}\left(\mathbb{B}(g)-\frac{g}{2}\mathbb{B}'(g)\right),
\end{align}
where $\mathbb{B}'(g)=d\mathbb{B}(g)/dg$. Note that these expressions satisfy
\begin{equation}
\Gamma^{(4,0)}+6\Gamma^{(2,2)}+\Gamma^{(0,4)}=0,
\end{equation}
as required by the BPS condition $\Gamma(\varphi,\varphi)=0$.
At strong coupling $g$, we have 
\begin{equation}
	\mathbb{B}(g)=\frac{g}{\pi}-\frac{3}{8\pi^2}+\frac{3}{128\pi^3g}+\frac{3}{512\pi^4g^2}+\dots
\end{equation}
and
\begin{equation}
	\mathbb{C}(g)=\frac{(2\pi^2-3)g}{6\pi^3}+\frac{-24\zeta(3)+5-4\pi^2}{32\pi^4}+\frac{11+2\pi^2}{256\pi^5 g}+\frac{96\zeta(3)+75+8\pi^2}{4096\pi^6 g^2}+\dots
\end{equation}
Correlators of the protected operators can be written in terms of the reduced correlator function, which we denote by $f(g,x)$ \cite{Liendo:2018ukf, Ferrero:2021bsb}. This function can be computed in different limits of the coupling $g$. This function at strong coupling is presented to three loop order in the supplementary material of \cite{Ferrero:2021bsb}. We write the first few orders here, and direct the reader to the aforementioned resource for higher order terms.
\begin{equation}
	f_{\mathrm{free}}(x)
	=
	x+\frac{x^2}{x-1}
\end{equation}
\begin{equation}
	f_{\mathrm{tree}}(x)
	=
	-\frac{
		2x^3(x-2)\log x
		+x(x-1)(4x-2)
		-2(x-1)^3(x+1)\log(1-x)
	}{
		2(x-1)^2
	}
\end{equation}
\begin{equation}
	\begin{split}
		f_{\mathrm{1\text{-}loop}}(x)
		={}&
		\frac{1}{4x(x-1)^3}
		\Bigg[
		-2(x-1)^4(3+2x+2x^2+3x^3)\log^2(1-x)
		\\
		&\quad
		+(x-2)(x-1)x^2(1-x+6x^2)\log x
		\\
		&\quad
		-2x^4(-10+15x-11x^2+3x^3)\log^2x
		\\
		&\quad
		-(x-1)x\log(1-x)
		\Big(
		(x-1)\bigl(5-5x-2x^2+4x^3+(x-1)^2(1+2x)\bigr)
		\\
		&\hspace{5.8cm}
		-2(1-2x+3x^2-12x^3+15x^4-6x^5)\log x
		\Big)
		\Bigg]
	\end{split}
\end{equation}
The full function is given by
\begin{equation}
	f(g,x)
	=
	f_{\mathrm{free}}(x)
	+\frac{f_{\mathrm{tree}}(x)}{4\pi g}
	+\frac{f_{\mathrm{1\text{-}loop}}(x)}{(4\pi g)^2}
	+\frac{f_{\mathrm{2\text{-}loop}}(x)}{(4\pi g)^3}
	+\frac{f_{\mathrm{3\text{-}loop}}(x)}{(4\pi g)^4}
\end{equation}
We also have another quantity that appears in the four point function 
\begin{equation}
	\mathbb{F}(g)=\frac{3I_1(4\pi g)((2\pi^2g^2+1)I_1(4\pi g)-2\pi gI_0(4\pi g))}{2g^2\pi^2I_2(4\pi g)^2}
\end{equation}
At strong coupling, this quantity becomes
\begin{equation}
	\mathbb{F}(g)=3-\frac{3}{4\pi g}+\frac{45}{512\pi^3g^3}+\frac{45}{1024\pi^4g^4}+\mathcal{O}(\frac{1}{g^5})
\end{equation}
Using these two, all the required four point functions may be constructed, and the exact expressions are mentioned in the relevant section.
\subsubsection*{Tilt Cusp Sum Rule}\label{sec:strSYMtilt}
The verification of the fourth internal space derivative identity in strongly coupled SYM proceeds without issue as there is no unprotected operator of dimension near one. Thus, the integration is straightforward. We use the expression for the four point function of tilt operators as 
\begin{equation}
	G_t(x)=\mathbb{F}(g)x^2+\Big(\frac{2}{x}-1\Big)f(g,x)-(x^2-x+1)\partial_xf(g,x)-1-x^2-\frac{x^2}{(1-x)^2}
\end{equation}
The last three terms come from subtracting the disconnected component of the four point function. Using the expansions of the Bremsstrahlung and Curvature functions, we obtain
\begin{equation}
	\Gamma^{(0,4)}=-\frac{3g}{\pi^3}-\frac{3(24\zeta(3)-5)}{16\pi^4}+\frac{33}{128\pi^5g}+\frac{3(600+768\zeta(3))}{16384\pi^6g^2}+\mathcal{O}(\frac{1}{g^3})
\end{equation}
We can perform direct integration of the obtained four point function to verify the identity. The leading terms can be exactly checked in closed form, but the higher terms are more complicated to integrate in closed form. Thus, we perform numerical verification of the identity, and we do indeed obtain agreement between the two sides of the identity to very high precision ($\sim 10^{-68}\%$).
\subsubsection*{Displacement Cusp Sum Rule}
As we saw in the verification of the identity Eq.(\ref{eq:caddispfourthderiang}) in the case of Yukawa CFTs, we have the integral of the conformal block to be analytic only for the dimension of the exchanged operator $\mathcal{O}$ to obey $\Delta_{\mathcal{O}}>3$. In \cite{Cavaglia:2022yvv}, the verification of the tilt identity Eq.(\ref{eq:cadtilttrig}) was done in the case $\mathcal{N}=4$ SYM at strong coupling without having to worry about any anomalous term. This is because the integral of the conformal block in that case was analytic for all exchanged operator dimensions greater than 1. In strongly coupled  $\mathcal{N}=4$ SYM, we don't have an unprotected operator of dimension near 1. However, we do have an unprotected operator of dimension near $2$ in the theory. This operator presents us with problems in the computation of the integral. While the integral of the conformal block doesn't have a pole at dimension 2, we need to analytically continue the integral below dimension 3 in order to find the value at dimension 2. Thus, the first step is to isolate the conformal block contributed by the unprotected operator of dimension near 2. This operator is $\phi_{||}$. There are two quantities that are important to do this, one is its dimension, and one is its OPE coefficient with displacement operators. They are given by \cite{Ferrero:2021bsb}
\begin{equation}
	\begin{split}
		&\Delta_{\phi_{||}}=2-\frac{5}{4\pi g}+\frac{295}{384\pi^2 g^2}-\frac{305}{1024\pi^3 g^3}+\mathcal{O}(1/g^4)\\&
		C_{DD\phi_{||}}^2=\frac{5}{288\pi^2 g^2}+\frac{5}{768\pi^3 g^3}-\frac{49165}{884736\pi^4 g^4} +\mathcal{O}(1/g^5)
	\end{split}
\end{equation}
The OPE coefficient is obtained here by examining the small $x$ expansions of $G_D$ to different orders. The four point functions of the displacement operators can be given in terms of the functions $f(g,x)$ and $\mathbb{F}(g)$. Using these, we can construct the four point function from some others defined in \cite{Gabai:2025zcs}\footnote{These functions come from the $SO(d-1)$ decomposition of the four point function of four general displacement operators.}. The functions we are concerned with are
\begin{equation}
	\begin{split}
		F_S(g,x)={}&
		-\frac{1}{108}(x-1)^2\bigl((x-3)x+3\bigr)x^4\,
		\partial_x^5 f(g,x)
		\\
		&-\frac{1}{108}(x-1)\Bigl(x\bigl(x(16x-33)+3\bigr)+18\Bigr)x^3\,
		\partial_x^4 f(g,x)
		\\
		&-\frac{1}{54}\Bigl(x\bigl(x\bigl(x(37x-54)+9\bigr)-36\bigr)+45\Bigr)x^2\,
		\partial_x^3 f(g,x)
		\\
		&+\frac{1}{3}\bigl(-3x^4+x^3-6x+9\bigr)x\,
		\partial_x^2 f(g,x)
		\\
		&+\left(-\frac{x^4}{3}+4x-7\right)\partial_x f(g,x)
		+\left(\frac{8}{x}-4\right)f(g,x)
		+\frac{x^4}{3}\mathbb{F}(g)
	\end{split}
\end{equation}
\begin{equation}
	\begin{split}
		F_T(g,x)={}&
		-\frac{1}{72}(x-1)^2x^6\,
		\partial_x^5 f(g,x)
		\\
		&-\frac{1}{18}(x-1)(4x-3)x^5\,
		\partial_x^4 f(g,x)
		\\
		&-\frac{1}{36}\bigl(x(37x-51)+15\bigr)x^4\,
		\partial_x^3 f(g,x)
		\\
		&+\frac{1}{4}(5-6x)x^4\,
		\partial_x^2 f(g,x)
		-\frac{1}{2}x^4\,\partial_x f(g,x)
		+\frac{x^4}{2}\mathbb{F}(g)
	\end{split}
\end{equation}
From these, we can construct the  connected four point function as
\begin{equation}
	G_{D}(g,x)
	=
	F_S(g,x)
	+\frac{4}{3}F_T(g,x)
	-\left(
	1+x^4+\frac{x^4}{(1-x)^4}
	\right)
\end{equation}
We can also compute the expansion of the cusp anomalous dimension at strong coupling using Eq.(\ref{eq:CuspanomSYM}). We obtain
\begin{equation}
	\Gamma^{(4,0)}=-\frac{15g}{\pi^3}
	-\frac{3\bigl(-53+24\zeta(3)\bigr)}{16\pi^4}
	-\frac{75}{128\pi^5 g}
	+\frac{3\bigl(-117+96\zeta(3)\bigr)}{2048\pi^6 g^2}
\end{equation}
If we compute the integrals of $G_D$ at different orders in perturbation theory, the raw integrals are divergent. In order to isolate all the divergences at $x=0$, we compute the integral over $[0,\frac{1}{2}]$. The identity we use is
\begin{equation}
	\Gamma^{(4,0)}=\frac{C_D^2}{15}\int_0^\frac{1}{2}dx\frac{3+2(x^2-x+1)\log(x(1-x))}{x^4}G_D(x)
\end{equation}
We perform the exact check up to leading order i.e. $\mathcal{O}(g)$ in the cusp anomalous dimension, and we perform the check at higher order loops by computing the integrals numerically.
The standard way to regulate the divergence coming from the exchange of $\phi_{||}$ would be to subtract the block $C_{DD\phi_{||}}^2x^{\Delta_{\phi_{||}}}{}_2F_1(\Delta_{\phi_{||}},\Delta_{\phi_{||}};2\Delta_{\phi_{||}};x)$. 
Since the only problematic terms are those whose polynomial factors near $x=0$ are quadratic or cubic, a simpler procedure is to subtract those terms, i.e. we only subtract the terms up to cubic order in the small $x$ expansion of $C_{DD\phi_{||}}^2x^{\Delta_{\phi_{
			||}}}{}_2F_1(\Delta_{\phi_{||}},\Delta_{\phi_{||}};2\Delta_{\phi_{||}};x)$. The general integral can also be trivially calculated in this method, and its continuation to lower dimensions becomes simple. We then compute the integrals of the regulated four point functions, and add back the analytically continued values for the subtracted pieces to verify the identity to very high precision numerically. We see that the identity does indeed hold to very high accuracy ($\sim 10^{-67}\%$), thus providing a verification for the identity in the $\mathcal{N}=4$ Super Yang Mills SCFT at strong coupling. 
\subsubsection*{Mixed Cusp Sum Rule}\label{sec:MixedStrongSYMfourth}
Different components of the identity on this case produce different anomalous dimensions as the conformal blocks associated with the different channels. Overall, we see anomalies coming from operators of dimensions 1,2 and 3. The exact anomalies were described in the last section when we used the identity in Yukawa CFTs, but we descibe them here briefly once more. The integrals $\int_0^1dx \log x  \frac{G_{DDtt}(x)}{x^2}$ and $\int_0^1dx\frac{(1-x)}{x^2}G_{DtDt}(x)$ have anomalous terms produced by operators of dimension near 1. The integrals $\int_0^1dx \log x\frac{G_{DtDt}(x)}{x^3}$ and $\int_0^1dx\log x\frac{G_{DttD}(x)}{x^3}$ have anomalous terms produced by operators of dimensions near 1 and 2. The integral $\int_0^1dx\frac{1-x}{x^4}G_{DDtt}(x)$ has anomalous terms produced by operators of dimensions near 1,2 and 3. The four point functions in the different channels are given by
\begin{equation}
	\begin{split}
		&G_{DDtt}(x)=-\frac{1}{6}\Bigg(12\frac{x-2}{x}f(g,x)-6(2x-3)\partial_x f(g,x)+6x(x-1)\partial_x^2f(g,x)+x^2(x-1)^2\partial_x^3f(g,x)\Bigg)-1\\
		&G_{DtDt}(x)=-\frac{x^3}{6}\Big((x-1)^2\partial_x^3f(g,x)+6(x-1)\partial_x^2f(g,x)+6f(g,x)-6\mathbb{F}(g)\Big)-x^3\\
		&G_{DttD}(x)=-\frac{x^3(1-x)^2}{6}\partial_x^3f(g,x)-\frac{x^3}{(1-x)^2}
	\end{split}
\end{equation}
where $f(g,x)$ and $\mathbb{F}(g)$ are defined as before. In this case of strongly coupled $\mathcal{N}=4$ SYM, we are only concerned with the anomaly coming from the dimension near 2 operator $\phi_{||}$ in the integral  $\int_0^1dx\frac{1-x}{x^4}G_{DDtt}(x)$. As we saw in the displacement identity, we have the dimension of this operator to be
\begin{equation}
	\Delta_{\phi_{||}}=2-\frac{5}{4\pi g}+\frac{295}{384\pi^2 g^2}-\frac{305}{1024\pi^3 g^3}+\mathcal{O}(\frac{1}{g^4})
\end{equation}
The relevant OPE coefficient is obtained by examining the small $x$ expansion of $G_{DDtt}$, and is given by
\begin{equation}
	C_{DD\phi_{||}}C_{tt\phi_{||}}=\frac{1}{12\pi g}-\frac{25}{1152\pi^2g^2}-\frac{8005}{55296\pi^3g^3}+\frac{5(146693+16128\zeta(3))}{3538944\pi^4g^4}+\mathcal{O}(\frac{1}{g^5})
\end{equation}
The rest of the anomalous terms do not contribute as either the operator of the concerned dimension does not exist, or the concerned OPE coefficients vanish by symmetry. We have the cusp anomalous dimension to be
\begin{equation}
	\Gamma^{(2,2)}=\frac{3g}{\pi^3}+\frac{24\zeta(3)-29}{16\pi^4}+\frac{7}{128\pi^5g}+\frac{21-96\zeta(3)}{2048\pi^6g^2}+\mathcal{O}(\frac{1}{g^3})
\end{equation}
We only perform the subtraction on the integral producing the anomalous term. As before, we subtract only the terms in the conformal block up to cubic order rather than the entire block. The numerical verification of the identity done this way works to high accuracy up to $\mathcal{O}(\frac{1}{g^2})$.  
\subsection{$\mathcal{N}=4$ Super Yang-Mills at Weak Coupling}
We now use cusp sum rules in the weak coupling limit in $\mathcal{N}=4$ Super Yang Mills SCFT. In the weak coupling limit, the reduced four-point correlator function is known to be \cite{Cavaglia:2022qpg}
\begin{equation}
	f(x)=2x+\frac{x}{x-1}+\Big(\frac{2x(6\text{Li}_2(x)+3\log(1-x)\log x-\pi^2 x)}{3(1-x)}\Big)g^2+\mathcal{O}(g^4)
\end{equation}
We also have
\begin{equation}
	\mathbb{F}(g)=2+\frac{2g^2\pi^2}{3}-\frac{8g^4\pi^4}{15}+\frac{56g^6\pi^6}{135}+\mathcal{O}(g^8)
\end{equation}
We also have the Bremsstrahlung and Curvature functions in this limit to be \cite{Cavaglia:2022yvv}
\begin{equation}
	\begin{split}
		&\mathbb{B}(g)=g^2-\frac{2\pi^2}{3}g^4+\frac{2\pi^4}{3}g^6+\mathcal{O}(g^8)\\
		&\mathbb{C}(g)=4g^4-\Big(24\zeta(3)+\frac{16\pi^2}{3}\Big)g^6+\mathcal{O}(g^8)
	\end{split}
\end{equation}
We now move on to using the cusp sum rules.
\subsubsection*{Tilt Cusp Sum Rule}
Using the expansions for the Bremsstrahlung and Curvature functions at weak coupling, we obtain
\begin{equation}
	\Gamma^{(0,4)}=-2g^2+\frac{4}{3}(18+\pi^2)g^4-\frac{4}{3}(24\pi^2+\pi^4+108\zeta(3))g^6+\mathcal{O}(g^8)
\end{equation}
Thus, we can use this to obtain
\begin{equation}
	\frac{\Gamma^{(0,4)}}{4C_t^2}=\frac{\Gamma^{(0,4)}}{16\mathbb{B}(g)^2}=-\frac{1}{8g^2}+\frac{18-\pi^2}{12}+\frac{\pi^4-324\zeta(3)}{36}g^2
\end{equation}
We deal with the anomalous terms coming from the integral by subtracting terms up to linear order in the small $x$ expansion of the four point function. We also know that there is a single operator $\phi_1$ of dimension near one, and its data is \cite{Cavaglia:2022qpg}
\begin{equation}
	C_{tt\phi_1}^2=2g^2+\Big(\frac{4\pi^2}{3}-24\Big)g^4+\Big(48\zeta(3)+320-16\pi^2-\frac{76\pi^4}{45}\Big)g^6+\mathcal{O}(g^8)
\end{equation} 
\begin{equation}
	\Delta_{\phi_1}=1+4g^2-16g^4+q_{13}^{\phi_1}g^6+\mathcal{O}(g^8)
\end{equation}
Here, we include the coefficient $q_{13}^{\phi_1}$ as we will be able to compute it using the rest of the information we have. Denote the four point function after subtraction by $\Tilde{G}_t(x)$. We have
\begin{equation}
	\int_0^1dx\frac{\Tilde{G}_t(x)}{x^2}\log x=1+\Big(6-6\zeta(3)-\frac{\pi^2}{3}\Big)g^2+\mathcal{O}(g^4)
\end{equation}
The anomalous term expands to
\begin{equation}
	-\frac{C_{tt\phi_1}^2}{(\Delta_{\phi_1}-1)^2}=-\frac{1}{8g^2}+\frac{6-\pi^2}{12}+\Big(\frac{\pi^2}{3}+\frac{19\pi^4}{180}-3\zeta(3)-14+\frac{q_{13}^{\phi_1}}{16}\Big)g^2+\mathcal{O}(g^4)
\end{equation}
Thus, we see that the identity works to $\mathcal{O}(g^0)$. Equating the terms of $\mathcal{O}(g^2)$, we obtain
\begin{equation}
	q_{13}^{\phi_1}=\frac{8(720-7\pi^4)}{45}
\end{equation}
This matches the coefficient expected from \cite{Grabner:2020nis}, and thus, provides a verification of the identity.
\subsubsection*{Displacement Cusp Sum Rule}
Using the expansions of the Bremsstrahlung and Curvature functions at weak coupling, we obtain
\begin{equation}
	\Gamma^{(4,0)}=-2g^2+\frac{4(\pi^2+6)}{3}g^4-\frac{4(\pi^4+108\zeta(3))}{3}g^6+\mathcal{O}(g^8)
\end{equation}
Thus, we can use this to obtain
\begin{equation}
	\frac{15\Gamma^{(4,0)}}{C_D^2}=\frac{5\Gamma^{(4,0)}}{48\mathbb{B}(g)^2}=-\frac{5}{24g^2}-\frac{5(\pi^2-6)}{36}+\frac{5(24\pi^2+\pi^4-324\zeta(3))}{108}g^2+\mathcal{O}(g^4)
\end{equation}
In order to keep avoid any issues with divergences near $x=1$, we compute all integrals as well as anomalous terms over $(0,\frac{1}{2})$. To regulate divergences, we subtract all terms in the small $x$ expansion of the four point function up to cubic polynomial power. Denote the four point function after this subtraction by $\Tilde{G}_D(x)$. We expand various terms in the conformal data as
\begin{equation}
	\begin{split}
		C_{DD\mathcal{O}_1}^2=\sum_{n=1}p_{1n}^{\mathcal{O}_1}g^{2n},\quad
		C_{DD\mathcal{O}_2}^2=\sum_{n=1}p_{2n}^{\mathcal{O}_2}g^{2n},\quad
		C_{DD\mathcal{O}_3}^2=\sum_{n=1}p_{3n}^{\mathcal{O}_3}g^{2n},\quad
	\end{split}
\end{equation}
as well as
\begin{equation}
	\begin{split}
		\Delta_{\mathcal{O}_1}=1+\sum_{n=1}q_{1n}^{\mathcal{O}_1}g^{2n},\quad
		\Delta_{\mathcal{O}_2}=2+\sum_{n=1}q_{2n}^{\mathcal{O}_2}g^{2n},\quad
		\Delta_{\mathcal{O}_3}=3+\sum_{n=1}q_{3n}^{\mathcal{O}_3}g^{2n},\quad
	\end{split}
\end{equation}
Here, $\mathcal{O}_k$ indicates a generic operator of dimension near $k$, and $\Delta_{\mathcal{O}_k}$ denotes its dimension. We have
\begin{equation}
	\int_0^\frac{1}{2}\frac{3+2(x^2-x+1)\log(x(1-x))}{x^4}\Tilde{G}_D(x)=\frac{2}{9}+\alpha_1g^2+\mathcal{O}(g^4)
\end{equation}
where we were only able to obtain the numerical value of $\alpha_1$ as
\begin{equation}
	\alpha_1\approx2.7244
\end{equation}
We now begin verifying the identity order by order. We use the fact that there is only one operator of dimension near one to simplify our expressions. First, we can look at the terms at $\mathcal{O}(\frac{1}{g^2})$, We obtain (after dropping a factor of $-1$ on both sides of the identity)
\begin{equation}
	\frac{5}{24}=\frac{5p_{11}^{\phi_1}}{3(q_{11}^{\phi_1})^2}+2\sum_{\mathcal{O}_3}\frac{p_{31}^{\mathcal{O}_3}}{(q_{31}^{\mathcal{O}_3})^2}
\end{equation}
Next, we look at the terms at $\mathcal{O}(g^0)$. We obtain
\begin{equation}
	\frac{22-5\pi^2}{36}=-\frac{
		5\left(
		3p_{12}^{\phi_1}q_{11}^{\phi_1}
		-2p_{11}^{\phi_1}\left(q_{11}^{\phi_1}\right)^2
		-6p_{11}^{\phi_1}q_{12}^{\phi_1}
		\right)
	}{
		9\left(q_{11}^{\phi_1}\right)^3
	}+\sum_{\mathcal{O}_3}\Bigg(-\frac{2p_{32}^{\mathcal{O}_3}}
	{\left(q_{31}^{\mathcal{O}_3}\right)^2}
	+
	p_{31}^{\mathcal{O}_3}
	\left(
	\frac{4q_{32}^{\mathcal{O}_3}}
	{\left(q_{31}^{\mathcal{O}_3}\right)^3}
	+
	\frac{3}
	{q_{31}^{\mathcal{O}_3}}
	\right)\Bigg)
\end{equation}
We can also obtain a relation between the expansion coefficients at higher order by comparing the terms at $\mathcal{O}(g^2)$. We do not explicitly do it as the continuation to higher orders is elementary, and the expression at $\mathcal{O}(g^2)$ is not directly relevant to results in this manuscript.
\subsubsection*{Mixed Cusp Sum Rule}
Using the expansions of the Bremsstrahlung and Curvature functions at weak coupling, we obtain
\begin{equation}
	\Gamma^{(2,2)}=\frac{2g^2}{3}-\frac{4(\pi^2+12)}{9}g^4+\frac{4(\pi^4+12\pi^2+108\zeta(3))}{9}g^6+\mathcal{O}(g^8)
\end{equation}
Thus, we obtain
\begin{equation}
	-\frac{9\Gamma^{(2,2)}}{2C_tC_D}=-\frac{9\Gamma^{(2,2)}}{48\mathbb{B}(g)^2}=-\frac{1}{8g^2}+\frac{12-\pi^2}{12}+\frac{12\pi^2+\pi^4-324\zeta(3)}{36}g^2+\mathcal{O}(g^4)
\end{equation}
As before, we use the partial subtraction method to regulate the anomalous terms, where we subtract only terms upto a certain polynomial power from the small $x$ expansion of the four point functions. 
We define
\begin{equation}
	\begin{split}
		C_{DD\mathcal{O}_k}C_{tt\mathcal{O}_k}=\sum_{n=1}p_{DDtt,kn}^{\mathcal{O}_k}g^{2n},\quad
		C_{Dt\mathcal{O}_k}C_{Dt\mathcal{O}_k}=\sum_{n=1}p_{DtDt,kn}^{\mathcal{O}_k}g^{2n}
	\end{split}
\end{equation}
as well as
\begin{equation}
	\begin{split}
		\Delta_{\mathcal{O}_k}=k+\sum_{n=1}q_{kn}^{\mathcal{O}_k}g^{2n}
	\end{split}
\end{equation}
where $\mathcal{O}_k$ are generic operators of dimension near $k$ with dimension $\Delta_{\mathcal{O}_k}$. We will be concerned with anomalies coming from terms with $k=1,2,3$. After performing the appropriate subtractions, we have (make notation better) 
\begin{equation}
	\int_0^1dx\Bigg(\log x \Big(\frac{\Tilde{G}_{DDtt}(x)}{x^2}+\frac{\Tilde{G}_{DtDt}(x)}{x^3}+\frac{\Tilde{G}_{DttD}(x)}{x^3}\Big)+\frac{1-x}{x^2}\Tilde{G}_{DtDt}(x)+\frac{(1-x)}{x^4}\Tilde{G}_{DDtt}(x)\Bigg)=\alpha_2g^2
\end{equation}
where we have a numerical value 
\begin{equation}
	\alpha_2\approx-10.0803
\end{equation}
As we did in the previous section, we will only concern ourselves with the identity verification up to $\mathcal{O}(g^0)$ as doing the verification to higher orders is not directly relevant to the manuscript. We also use the fact that there is only one operator $\phi_1$ of dimension near one to simplify the expressions. At $\mathcal{O}(\frac{1}{g^2})$, we obtain
\begin{equation}
	-\frac{1}{8}=-\frac{p_{DDtt,11}^{\phi_1}}{(q_{11}^{\phi_1})^2}-2\sum_{\mathcal{O}_2}\frac{p_{DtDt,11}^{\mathcal{O}_2}}{(q_{21}^{\mathcal{O}_2})^2}
\end{equation}
Thus, the identity at this order gives
\begin{equation}
	\frac{1}{8}=\frac{p_{DDtt,11}^{\phi_1}}{(q_{11}^{\phi_1})^2}+2\sum_{\mathcal{O}_2}\frac{p_{DtDt,11}^{\mathcal{O}_2}}{(q_{21}^{\mathcal{O}_2})^2}
\end{equation}
Going to the next order, we obtain
\begin{equation}
	\begin{split}
		\frac{12-\pi^2}{12}=&-\frac{p_{DDtt,11}^{\phi_1}}{q_{11}^{\phi_1}}+\sum_{\mathcal{O}_3}\frac{p_{DtDt,31}^{\mathcal{O}_3}}{q_{31}^{\mathcal{O}_3}}+\frac{2p_{DDtt,11}^{\phi}q_{12}^{\phi_1}-p_{DDtt,12}^{\phi_1}q_{11}^{\phi}}{(q_{11}^{\phi_1})^3}\\&+2\sum_{\mathcal{O}_3}\frac{2p_{DDtt,21}^{\mathcal{O}_3}q_{22}^{\mathcal{O}_3}-p_{DDtt,22}^{\mathcal{O}_3}q_{21}^{\mathcal{O}_3}}{(q_{21}^{\mathcal{O}_3})^3}
	\end{split}
\end{equation}
\subsection{2D CFTs with an Interface}
We can also apply the identity Eq.~(\ref{eq:caddispfourthderiang}) to two-dimensional CFTs, where a line defect becomes an interface. We consider the simple situation where the interface separates two identical CFTs with central charge $c$. This description applies for instance to the pinning field defect in the Ising CFT in $d=2$, where one gets an interface between two identical Ising BCFTs with fixed spin boundary conditions \cite{Cuomo:2021kfm}. We consider the displacement cusp sum rule only, since the four-point function of displacement operators in this case has a universal form determined only by the central charge, which can be obtained by folding the corresponding BCFT results. For a 2D CFT with central charge $c$ with such a factorized interface, we have \cite{Lauria:2023uca}
\begin{equation}
	G_D(x)=\frac{2}{c}\Big(x^2 + \frac{x^2+x^4}{(1-x)^2}\Big)
\end{equation}
If we expand this near $x=0$, we get
\begin{equation}
	G_D(x)=\frac{4}{c}x^2+\frac{4}{c}x^3+\mathcal{O}(x^4)
\end{equation}
Thus, we see a contribution coming from a conformal block of an exchanged operator of dimension 2. We need to deal with this contribution by analytic continuation. As before, to keep the evaluation simpler, we subtract only the terms up to order $\mathcal{O}(x^3)$ rather than the full conformal block. We then add back the contribution of the removed component after analytic continuation. The integral of the regulated four point function evaluates to 
\begin{equation}
	\frac{1}{15}\int_0^\frac{1}{2}dx\Big(\frac{3+2(x^2-x+1)\log(x(1-x))}{x^4}\Big)(G_D(x)-\frac{4}{c}x^2-\frac{4}{c}x^3)=\frac{1}{c}-\frac{22\log2}{15c}
\end{equation}
The analytic continuation of the integral of the removed piece evaluates to
\begin{equation}
	\frac{1}{15}\int_0^\frac{1}{2}dx\Big(\frac{3+2(x^2-x+1)\log(x(1-x))}{x^4}\Big)(\frac{4}{c}x^2+\frac{4}{c}x^3)=-\frac{3}{c}+\frac{22\log2}{15c}
\end{equation}
Thus, we obtain
\begin{equation}
	\frac{1}{15}\int_0^\frac{1}{2}dx\Big(\frac{3+2(x^2-x+1)\log(x(1-x))}{x^4}\Big)G_D(x)=-\frac{2}{c}
\end{equation}
We also have
\begin{equation}
	C_D=\frac{c}{\pi^2}
\end{equation}
Thus, we obtain
\begin{equation}
	\Gamma^{(4,0)}=-\frac{2c}{\pi^4}
\end{equation}
We can compare this to the expected value of the fourth derivative of the cusp anomalous dimension \cite{Cuomo:2024psk}
\begin{equation}
	\Gamma(\varphi)=-\frac{c\varphi^2}{12(\pi^2-\varphi^2)}
\end{equation}
We can expand this at $\varphi\approx0$ to obtain
\begin{equation}
	\Gamma=-\frac{c}{12\pi^2}\varphi^2-\frac{c}{12\pi^4}\varphi^4+\dots
\end{equation}
Thus, we see that the expected value of the fourth derivative is 
\begin{equation}
	\Gamma^{(4,0)}=-\frac{2c}{\pi^4}
\end{equation}
Hence, we observe that the identity Eq.(\ref{eq:caddispfourthderiang}) holds in this case.

\section*{Acknowledgements}
We thank A. Sever and D. Zhong for useful discussion and correspondence. This work is supported in part by the  National Science Foundation grant PHY-2210452. 
Artificial intelligence tools were used to assist with some of the calculations; all reported results have been independently verified by the authors.

\appendix
\section{Tabulating Series Expansions of the $I$ blocks}\label{app:aapIbl}
While computing the contributions of the four point functions, we used several expansions of the integral blocks.
\begin{equation}\label{blockdef}
	I_{k,l,m}^{(n,\Delta)}(x)=x^{-n}\int_0^1dy y^{1-n+k}(1-y)^{1-n+l}(x+(1-x)y)^{n-2\Delta+m}
\end{equation}
The exact result of this integral is
\begin{equation}
	I_{k,l,m}^{(n,\Delta)}(x)=x^{m-2\Delta}B(2-n+k,2-n+l){}_2F_1(2-n+k,2\Delta-n-m;4-2n+k+l;1-\frac{1}{x})
\end{equation}
We will expand this integral in $\delta$ by setting $n=2\Delta-2\delta$. We have
\begin{equation}
	I_{k,l,m}^{(\Delta)}=I_{k,l,m}^{(2\Delta-2\delta,\Delta)}=\int_0^1dy y^{k+1-2\Delta+2\delta}(1-y)^{l+1-2\Delta+2\delta}x^{-2\Delta}(x+(1-x)y)^{m}(1+2\delta(\log x-\log(x+(1-x)y))+\mathcal{O}(\delta^2))
\end{equation}
Define
\begin{equation}
	\begin{split}
		&C_0(y)=x^{-2\Delta}(x+(1-x)y)^{m}\\
		&C_1(y)=2x^{-2\Delta}(x+(1-x)y)^{m}(\log x-\log(x+(1-x)y))
	\end{split}
\end{equation}
To obtain the small-$\delta$ expansion of the $I$ blocks, we subtract the divergent terms in the expansion of the integrand each singular endpoint. The remainder can then be expanded inside the integral, while the subtracted terms are integrated analytically with the regulator retained and added back. The endpoint powers in Eq.(\ref{blockdef}) determine the required subtraction order: a weight $y^{-p+2\delta}$, with $p$ a positive integer, requires subtraction through order $y^{p-1}$, including the term responsible for the logarithmic divergence.  The same criterion applies at $y=1$, using powers of $1-y$.

For simple poles, the finite part is the sum of the finite part of the regulated integral of $C_0$ and the pole residue of the regulated integral of $C_1$: the explicit factor of $\delta$ multiplying $C_1$ in Eq.(\ref{blockdef}) combines with its $1/\delta$ pole to give a finite contribution. More generally, the pole structure of the full four-point contribution, including additional integrations and prefactors, determines how far the regulator expansion must be carried. A pole $1/\delta^r$ requires retaining terms through order $\delta^r$ in the regular factors multiplying it when extracting the finite part. This procedure also applies when $k,l,m$ depend on $\delta$, provided their regulator dependence is retained in both the endpoint powers and the integrands' functional divergences. We now list the expansions, beginning with blocks whose indices are independent of $\delta$.
\begin{equation}
	I_{0,0,0}^{(1)}=\frac{1}{\delta x^2}+\frac{\log x}{x^2}+\mathcal{O}(\delta)
\end{equation}
\begin{equation}
	I_{0,0,2}^{(2)}=\frac{x^2+4x+1}{\delta x^4}+\frac{(x^2+4x+1)\log x-3x^2-8x-3}{x^4}+\mathcal{O}(\delta)
\end{equation}
\begin{equation}
	I_{0,1,1}^{(2)}=\frac{x+2}{\delta x^4}+\frac{2x(x+2)\log x-5x^2-8x-1}{2x^5}+\mathcal{O}(\delta)
\end{equation}
\begin{equation}
	I_{0,1,2}^{(2)}=\frac{2x+1}{\delta x^4}+\frac{4x\log x+2\log x-5 -x^2-8x}{2x^4}+\mathcal{O}(\delta)
\end{equation}
\begin{equation}
	I_{0,2,1}^{(2)}=\frac{1}{\delta x^4}+\frac{2x\log x-x^2-4x-1}{2x^5}+\mathcal{O}(\delta)
\end{equation}
\begin{equation}
	I_{0,0,1}^{(2)}=\frac{3(x+1)}{\delta x^4}-\frac{x^3+13x^2+13x+1-6x(x+1)\log x}{2x^5}+\mathcal{O}(\delta)
\end{equation}
\begin{equation}
	I_{0,2,0}^{(2)}(x)=\frac{1}{x^4\delta}+\frac{2x^2\log x-3x^2-4x+1}{2x^6}+\mathcal{O}(\delta)
\end{equation}
\begin{equation}
	I_{0,3,0}^{(2)}(x)=-\frac{x^2+2x-1}{2x^6}+\mathcal{O}(\delta)
\end{equation}
\begin{equation}
	I_{-1,1,2}^{(3/2)}(x)=\frac{1}{x^3\delta}+\mathcal{O}(\delta)
\end{equation}
\begin{equation}
	I_{-1,2,1}^{(3/2)}(x)=\frac{x^2-2x-1}{2x^4}+\mathcal{O}(\delta)
\end{equation}
\begin{equation}
	I_{1,1,0}^{(3/2)}(x)=\frac{1}{\delta x^3}+\frac{\log x}{x^3}+\mathcal{O}(\delta)
\end{equation}
\begin{equation}
	I_{-1,-1,2}^{(3/2)}(x)=\frac{x^2+4x+1}{\delta x^3}+\frac{(x^2+4x+1)\log x-3x^2-8x-3}{x^3}+\mathcal{O}(\delta)
\end{equation}
\begin{equation}
	I_{-1,0,2}^{(3/2)}(x)=\frac{2x+1}{\delta x^3}+\frac{2(2x+1)\log x-x^2-8x-5}{2x^3}+\mathcal{O}(\delta)
\end{equation}
\begin{equation}
	I_{-1,0,1}^{(3/2)}(x)=\frac{x+2}{ \delta x^3}+\frac{2x(x+2)\log x -5x^2-8x-1}{2x^4}+\mathcal{O}(\delta)
\end{equation}
\begin{equation}
	I_{-1,1,1}^{(3/2)}(x)=\frac{1}{\delta x^3}+\frac{2x\log x -x^2-4x-1}{2x^4}
\end{equation}
\begin{equation}
	I_{1,-1,0}^{(3/2)}(x)=\frac{1}{\delta x^3}+\frac{2\log x +x^2-4x-3}{2x^3}+\mathcal{O}(\delta)
\end{equation}
\begin{equation}
	I_{1,0,0}^{(3/2)}(x)=\frac{1}{\delta x^3}+\frac{\log x-x-1}{x^3}+\mathcal{O}(\delta)
\end{equation}
\begin{equation}
	I_{2,0,2}^{(2)}(x)=\frac{1}{\delta x^2}+\frac{2x^2\log x-3x^2-4x+1}{2x^4}+\mathcal{O}(\delta)
\end{equation}
\begin{equation}
	I_{2,1,1}^{(2)}(x)=\frac{1}{\delta x^3}+\frac{x\log x-x-1}{x^4}+\mathcal{O}(\delta)
\end{equation}
Next, we look at blocks with $\delta$ dependent arguments:
\begin{equation}
	I_{-2,2-4\delta,0}^{(1)}(x)=\frac{1-x^2}{2x^4}+\mathcal{O}(\delta)
\end{equation}
\begin{equation}
	I_{-2,1,0}^{(1)}(x)=\frac{-x^2-2x+1}{2x^4}+\mathcal{O}(\delta)
\end{equation}
\begin{equation}
	I_{-2,0,0}^{(1)}(x)=\frac{1}{\delta x^2}+\frac{2x^2\log x-3x^2-4x+1}{2x^4}+\mathcal{O}(\delta)
\end{equation}
\begin{equation}
	I_{1-4\delta,0,-1+4\delta}^{(1)}=\frac{1}{2\delta x^2}+\mathcal{O}(\delta)
\end{equation}
\begin{equation}
	I_{0,4-4\delta,1}^{(2)}=\frac{x-1}{2\delta x^4}-\frac{3x^2-4x+1}{2x^5}+\mathcal{O}(\delta)
\end{equation}
\begin{equation}
	I_{0,5-4\delta,1}^{(2)}=\frac{3x-2}{2\delta x^4}+\frac{-7x^2+8x-1}{2x^5}+\mathcal{O}(\delta)
\end{equation}
\begin{equation}
	I_{0,6-4\delta,1}^{(2)}=\frac{3(2x-1)}{2\delta x^4}+\frac{-14x^2+13x-1}{2x^5}+\mathcal{O}(\delta)
\end{equation}
\begin{equation}
	I_{-2,3-4\delta,0}^{(1)}(x)=\frac{1}{2\delta x^2}+-\frac{(1-x)(3x+1)}{2x^4}+\mathcal{O}(\delta)
\end{equation}
\begin{equation}
	I_{-1,3-4\delta,1}^{(3/2)}(x)=\frac{x-1}{2\delta x^3}+\frac{(1-x)(3x-1)}{2x^4}+\mathcal{O}(\delta)
\end{equation}
\begin{equation}
	I_{-1,3-4\delta,2}^{(3/2)}(x)=\frac{(x-1)(3x-1)}{2\delta x^3}+\frac{(1-x)(7x-5)}{2x^3}+\mathcal{O}(\delta)
\end{equation}
\begin{equation}
	I_{-1,4-4\delta,1}^{(3/2)}(x)=\frac{3x-2}{2\delta x^3}+\frac{(1-x)(7x-1)}{2x^4}+\mathcal{O}(\delta)
\end{equation}
\begin{equation}
	I_{-1,4-4\delta,2}^{(3/2)}(x)=\frac{6x^2-6x+1}{2\delta x^3}+\frac{(1-x)(7x-3)}{x^3}+\mathcal{O}(\delta)
\end{equation}
\begin{equation}
	I_{1,3-4\delta,0}^{(3/2)}(x)=\frac{1}{2\delta x^3}-\frac{1}{x^3}+\mathcal{O}(\delta)
\end{equation}
\begin{equation}
	I_{1,4-4\delta,0}^{(3/2)}(x)=\frac{1}{2\delta x^3}-\frac{3}{2x^3}+\mathcal{O}(\delta)
\end{equation}
\begin{equation}
	I_{-1,2-4\delta,2}^{(3/2)}(x)=\frac{(1-x)^2}{2\delta x^3}-\frac{3(1-x)^2}{2x^3}+\mathcal{O}(\delta)
\end{equation}
\begin{equation}
	I_{-1,2-4\delta,1}^{(3/2)}(x)=-\frac{(1-x)^2}{2x^4}+\mathcal{O}(\delta)
\end{equation}
\begin{equation}
	I_{1,2-4\delta,0}^{(3/2)}(x)=\frac{1}{2\delta x^3}+\mathcal{O}(\delta)
\end{equation}
\begin{equation}
	I_{2,3-4\delta,2}^{(2)}(x)=\frac{1}{2\delta x^2}+\frac{(1-x)(3x+1)}{2x^4}+\mathcal{O}(\delta)
\end{equation}
\begin{equation}
	I_{2,3-4\delta,1}^{(2)}(x)=\frac{1}{2\delta x^3}+\frac{1-x}{x^4}+\mathcal{O}(\delta)
\end{equation}
		\section{Computing the Four Point Integrals}\label{App:AppB}
		In the main sections, we saw several four point integrals come up during the calculation. In this appendix, we compute those integrals in terms of the blocks, and substitute the expansions we derived in App.\ref{app:aapIbl}. We now go one by one, through the different four point functions. 
		\subsection{Tilt Operators}\label{App:AppB1}
		As we saw in Sec.\ref{sec:cuspcalctilt}, we have two types of four point functions we need to compute. We provide the calculations of these here.
		\subsubsection*{Asymmetric Setup}
		In the calculation of $\Gamma^{[0,4]}$ in the asymmetric setup, the four point function contribution is
		\begin{equation}
			\frac{1}{2}\int d\tau_1d\tau_2d\tau_3d\tau_4 \langle t(\tau_1)t(\tau_2)t(\tau_3)t(\tau_4) \rangle_c=12\mu^{-4\delta}\int_{0<p<q<r<s} dpdqdrds\frac{\mathcal{G}_t(x)}{(q-p)^n(s-r)^n}
		\end{equation} 
		Here, $n=2-2\delta$.
		Do the variable change $p\rightarrow bs,q\rightarrow cs,r\rightarrow fs$
		We have
		\begin{equation}
			f=\frac{c-b+xb(1-c)}{c-b+x(1-c)}
		\end{equation}
		The domain is
		\begin{equation}
			0<x<1,0<s<L,0<b<c<1
		\end{equation}
		In these new variables, the integral becomes
		\begin{equation}
			12\mu^{-4\delta}\int_0^1dx\frac{\mathcal{G}_t(x)}{x^n}\int_0^Lds s^{3-2n}\int_0^1db\int_b^1dc(c-b+x(1-c))^{n-2}(c-b)^{1-n}(1-b)^{1-n}(1-c)^{1-n}
		\end{equation}
		We now make another change of variables to get
		\begin{equation}
			c\rightarrow b+(1-b)y
		\end{equation}
		Now, the integral becomes
		\begin{equation}
			\int_0^1db\int_b^1dc(c-b+x(1-c))^{n-2}(c-b)^{1-n}(1-b)^{1-n}(1-c)^{1-n}=\int_0^1 db(1-b)^{2-2n}\int_0^1dyy^{1-n}(1-y)^{1-n}(x+(1-x)y)
		\end{equation}
		This can be written as
		\begin{equation}
			\int_0^1 db(1-b)^{2-2n}\int_0^1dyy^{1-n}(1-y)^{1-n}(x+(1-x)y)=\frac{1}{3-2n}\int_0^1dyy^{1-n}(1-y)^{1-n}(1-(1-x)y)
		\end{equation}
		Thus, we get
		\begin{equation}
			\begin{split}
				&12\mu^{-4\delta}\int_0^1dx\frac{\mathcal{G}_t(x)}{x^n}\int_0^Lds s^{3-2n}\int_0^1db\int_b^1dc(c-b+x(1-c))^{n-2}(c-b)^{1-n}(1-b)^{1-n}(1-c)^{1-n}=\\&12\int_0^Lds s^{3-2n}\int_0^1dx\frac{\mathcal{G}_t(x)}{x^n}B(2-n,2-n){}_2F_1(2-n,2-n;4-2n;1-x)
			\end{split}
		\end{equation}
		This becomes
		\begin{equation}
			12\mu^{-4\delta}\int_0^Lds s^{3-2n}\int_0^1dx\mathcal{G}_t(x)\frac{I_{0,0,0}^{(n,1)}(x)}{3-2n}
		\end{equation}
		This becomes
		\begin{equation}
			12\mu^{-4\delta}\int_0^Lds s^{-1+4\delta}\int_0^1dx\mathcal{G}_t(x)\frac{I_{0,0,0}^{(1)}(x)}{-1+4\delta}
		\end{equation}
		\subsubsection*{Symmetric Setup}
		For the symmetric setup, we have
		\begin{equation}
			\int_{-\infty}^{0} d\tau_1 \int_0^{\infty} d\tau_2d\tau_3d\tau_4\langle t(\tau_1)t(\tau_2)t(\tau_3)t(\tau_4)\rangle_c=6\mu^{-4\delta}\int_{p>0,0<q<r<s} dpdqdrds\frac{\mathcal{G}_t(x)}{(p+q)^{n}(s-r)^n}
		\end{equation}
		We proceed similarly as before. We perform a variable change $p\rightarrow fs,q\rightarrow bs,r\rightarrow cs$
		We obtain
		\begin{equation}
			f=\frac{xc(1-b)-b(1-c)}{1-c-x(1-b)}
		\end{equation}
		Thus, the integral becomes 
		\begin{equation}
			6\mu^{-4\delta}\int_0^1dx\mathcal{G}_t(x)\int_0^Lds s^{3-2n}\int_0^1db\int_{\frac{b}{b+x(1-b)}}^{1-x(1-b)}dcx^{-n}(1-c-x(1-b))^{n-2}(1-b)^{1-n}(c-b)^{1-n}(1-c)^{1-n}
		\end{equation}
		Now, use $b\rightarrow1-u,c\rightarrow1-uz$.The integral becomes
		\begin{equation}
			6\mu^{-4\delta}\int_0^1dx\mathcal{G}_t(x)\int_0^Lds s^{3-2n}\int_x^1dz\int_{\frac{z-x}{z(1-x)}}dux^{-n}u^{2-2n}(z-x)^{n-2}z^{1-n}(1-z)^{1-n}
		\end{equation}
		This simplifies into
		\begin{equation}
			6\mu^{-4\delta}\int_0^1dx\mathcal{G}_t(x)\int_0^Lds s^{3-2n}\int_x^1dz(z-x)^{n-2}z^{1-n}(1-z)^{1-n}(1-(\frac{z-x}{z(1-x)})^{3-2n})
		\end{equation}
		This simplfies into
		\begin{equation}
			6\mu^{-4\delta}\int_0^Ldss^{3-2n}\int_0^1dx\mathcal{G}_t(x)\frac{I_{2n-3,0,3-2n}^{(n,1)}(x)-I_{0,0,0}^{(n,1)}(x)}{3-2n}
		\end{equation}
		Thus, we get
		\begin{equation}
			6\mu^{-4\delta}\int_0^Ldss^{-1+4\delta}\int_0^1dx\mathcal{G}_t(x)\frac{I_{1-4\delta,0,-1+4\delta}^{(1)}(x)-I_{0,0,0}^{(1)}(x)}{-1+4\delta}
		\end{equation}

		\subsection{Displacement Operator}\label{App:AppB2}
		As we saw in Sec.\ref{sec:cuspcalcdisp}, we have two types of four point function integrals we need to compute. We provide them here. The calculations largely follow the same procedure as we saw in App.\ref{App:AppB1}, but naturally result in more complex expressions. 
		\subsubsection*{Asymmetric Setup}
		In the asymmetric setup, we have
		\begin{equation}
			\begin{split}
				\frac{\mu^{-4\delta}}{2}\int_0^\infty d\tau_1d\tau_2d\tau_3d\tau_4 \tau_1\tau_2\tau_3\tau_4\langle D(\tau_1)&D(\tau_2)D(\tau_3)D(\tau_4)\rangle_c\\&=12\mu^{-4\delta}\int_{0<p<q<r<s} dpdqdrds\frac{\mathcal{G}_D(x)pqrs}{(q-p)^n(s-r)^n}
			\end{split}
		\end{equation}
		Do the variable change $p\rightarrow bs,q\rightarrow cs,r\rightarrow fs$
		We have
		\begin{equation}
			f=\frac{c-b+xb(1-c)}{c-b+x(1-c)}
		\end{equation}
		The domain is
		\begin{equation}
			0<x<1,0<s<L,0<b<c<1
		\end{equation}
		In these new variables, the integral becomes
		\begin{equation}
			12\int_0^1dx\frac{\mathcal{G}_D(x)}{x^n}\int_0^Lds s^{7-2n}\int_0^1db\int_b^1dcbc(c-b+xb(1-c))(c-b+x(1-c))^{n-3}(c-b)^{1-n}(1-b)^{1-n}(1-c)^{1-n}
		\end{equation}
		Do $c\rightarrow b+y(1-b),b\rightarrow1-u$. Define $h(y)=x+y(1-x)$. 
		In these new variables, the integral becomes
		\begin{equation}
			12\int_0^1dx\mathcal{G}_D(x)\int_0^Lds s^{7-2n}K_n(x)
		\end{equation}
		Here, 
		\begin{equation}
			K_n(x)=x^{-n}\int_0^1dyy^{1-n}(1-y)^{1-n}h(y)^{h-3}\int_0^1duu^{2-2n}(1-u)(1-u(1-y))(h(y)-xu(1-y))
		\end{equation}
		We get
		\begin{equation}
			\begin{split}
				K_n(x)=&x^{-n}\int_0^1dyy^{1-n}(1-y)^{1-n}h(y)^{h-3}\Big[\frac{h(y)}{3-2n}-\frac{x(1-y)+h(y)(2-y)}{4-2n}\\&+\frac{x(1-y)(2-y)+h(y)(1-y)}{5-2n}-\frac{x(1-y)^2}{6-2n}\Big]
			\end{split}
		\end{equation}
		This simplifies to
		\begin{equation}
			K_n(x)=\frac{I_{0,0,2}^{(2)}(x)}{3-2n}-\frac{xI_{0,1,1}^{(2)}(x)+I_{0,0,2}^{(2)}(x)+I_{0,1,2}^{(2)}(x)}{4-2n}+\frac{x(I_{0,1,1}^{(2)}(x)+I_{0,2,1}^{(2)}(x))+I_{0,1,2}^{(2)}(x)}{5-2n}-\frac{xI_{0,2,1}^{(2)}(x)}{6-2n}
		\end{equation}
		Since we started with the temporary substitution $n=4-2\delta$, we obtain
		\begin{equation}
			K_n(x)=\frac{I_{0,0,2}^{(2)}(x)}{-5+4\delta}-\frac{xI_{0,1,1}^{(2)}(x)+I_{0,0,2}^{(2)}(x)+I_{0,1,2}^{(2)}(x)}{-4+4\delta}+\frac{x(I_{0,1,1}^{(2)}(x)+I_{0,2,1}^{(2)}(x))+I_{0,1,2}^{(2)}(x)}{-3+4\delta}-\frac{xI_{0,2,1}^{(2)}(x)}{-2+4\delta}
		\end{equation}
		\subsubsection*{Symmetric Setup}
		We now look at the symmetric case. We have
		\begin{equation}
			\begin{split}
				\int_{-\infty}^0 d\tau_1\int_0^\infty d\tau_2d\tau_3d\tau_4\tau_1\tau_2\tau_3&\tau_4\langle D(\tau_1)D(\tau_2)D(\tau_3)D(\tau_4)\rangle_c\\&=-6\int_{p>0,0<q<r<s} dpdqdrds\frac{pqrs\mathcal{G}_D(x)}{(p+q)^n(s-r)^n}
			\end{split}
		\end{equation}
		We do the same variable transforms as we did in the tilt case in this setup. We also have an additional minus sign coming from reversing the integral limits.$q\rightarrow bs,r\rightarrow cs, p\rightarrow fs$.
		\begin{equation}
			f=\frac{xc(1-b)-b(1-c)}{1-c-x(1-b)}
		\end{equation}
		Then, do $b\rightarrow1-u,c\rightarrow1-uz$. Then do $z=\frac{x}{1-(1-x)uv}$. The domain is then $0<u<1,0<v<1$. Thus, we get
		\begin{equation}
			K_n(x)=x^{-n}\int_0^1du\int_0^1dvu^{1-n}v^{n-3}(1-u)(1-v)(1-uv)^{1-n}(1-ux-uv(1-x))(1-uv(1-x))^{n-3}
		\end{equation}
		Then do $uv\rightarrow t$. Now, the domain is
		$0<t<1,t<u<1$.
		We get
		\begin{equation}
			\begin{split}
				K_n(x)=&\frac{x(I_{0,2n-4,1}^{(2)}(x))-I_{0,2,1}^{(2)}(x)}{6-2n}\\&+\frac{-(x+1)(I_{0,2n-4,1}^{(2)}(x)-I_{0,1,1}^{(2)}(x))+(1-2x)(I_{0,2n-3,1}^{(2)}(x)-I_{0,2,1}^{(2)}(x))}{5-2n}\\&+\frac{I_{0,2n-4,1}^{(2)}(x)-I_{0,0,1}^{(2)}(x)+2x(I_{0,2n-3,1}^{(2)}(x)-I_{0,1,1}^{(2)}(x))+(x-1)(I_{0,2n-2,1}^{(2)}(x)-I_{0,2,1}^{(2)}(x))}{4-2n}\\&+\frac{-(I_{0,2n-3,1}^{(2)}(x)-I_{0,0,1}^{(2)}(x))+(1-x)(I_{0,2n-2,1}^{(2)}(x)-I_{0,1,1}^{(2)}(x))}{3-2n}
			\end{split}
		\end{equation}
		We can now substitute the temporary variable $n=4-2\delta$ back to its value in terms of $\delta$ to obtain
		\begin{equation}
			\begin{split}
				K_n(x)=&\frac{x(I_{0,4-4\delta,1}^{(2)}(x))-I_{0,2,1}^{(2)}(x)}{-2+4\delta}\\&+\frac{-(x+1)(I_{0,4-4\delta,1}^{(2)}(x)-I_{0,1,1}^{(2)}(x))+(1-2x)(I_{0,5-4\delta,1}^{(2)}(x)-I_{0,2,1}^{(2)}(x))}{-3+4\delta}\\&+\frac{I_{0,4-4\delta,1}^{(2)}(x)-I_{0,0,1}^{(2)}(x)+2x(I_{0,5-4\delta,1}^{(2)}(x)-I_{0,1,1}^{(2)}(x))+(x-1)(I_{0,6-4\delta,1}^{(2)}(x)-I_{0,2,1}^{(2)}(x))}{-4+4\delta}\\&+\frac{-(I_{0,5-4\delta,1}^{(2)}(x)-I_{0,0,1}^{(2)}(x))+(1-x)(I_{0,6-4\delta,1}^{(2)}(x)-I_{0,1,1}^{(2)}(x))}{-5+4\delta}
			\end{split}
		\end{equation}
		\subsection{Mixed Correlators}\label{App:AppB3}
		We briefly specify the integrals we encountered in Sec.\ref{sec:MI4}.
		\subsubsection*{Asymmetric Setup}
		First, we do the asymmetric computation. We make the same substitutions in all the integrals as we did in the last two sections. Doing this, we obtain
		\begin{equation}
			K_{DDtt}(x)=x^2\Big(\frac{I^{(2)}_{0,2,0}(x)}{-3+4\delta}-\frac{I^{(2)}_{0,2,0}(x)+I^{(2)}_{0,3,0}(x)}{-2+4\delta}+\frac{I^{(2)}_{0,3,0}(x)}{-1+4\delta}\Big)
		\end{equation}
		\begin{equation}
			K_{ttDD}(x)=\frac{I_{2,0,2}^{(2)}(x)}{-3+4\delta}-x\frac{I_{2,1,1}^{(2)}(x)}{-2+4\delta}
		\end{equation}
		\begin{equation}
			K_{DtDt}(x)=\frac{I_{-1,1,2}^{(3/2)}(x)}{-3+4\delta}-\frac{I^{(3/2)}_{-1,1,2}(x)+xI^{(3/2)}_{-1,2,1}(x)}{-2+4\delta}+x\frac{I^{(3/2)}_{-1,2,1}(x)}{-1+4\delta}
		\end{equation}
		\begin{equation}
			K_{tDtD}(x)=\frac{I_{1,-1,0}^{(3/2)}(x)}{-3+4\delta}-\frac{I_{1,0,0}^{(3/2)}(x)}{-2+4\delta}
		\end{equation}
		\begin{equation}
			K_{DttD}(x)=\Big(\frac{1}{-3+4\delta}-\frac{1}{-2+4\delta}\Big)I^{(3/2)}_{1,1,0}
		\end{equation}
		\begin{equation}
			K_{tDDt}(x)=\frac{I_{-1,-1,2}^{(3/2)}(x)}{-3+4\delta}-\frac{I_{-1,0,2}^{(3/2)}(x)+xI_{-1,0,1}^{(3/2)}(x)}{-2+4\delta}+x\frac{I_{-1,1,1}^{(3/2)}(x)}{-1+4\delta}
		\end{equation}
		Thus, we get the series expansions
		\begin{equation}
			K_{DDtt}(x)=K_{ttDD}(x)=\frac{1}{6x^2\delta}+\frac{3x^2\log x+10x^2+3x-3}{18x^4}
		\end{equation}
		\begin{equation}
			K_{DtDt}(x)=K_{tDtD}(x)=\frac{1}{6\delta x^3}+\frac{3x-3x^2+3\log x+10}{18x^3}
		\end{equation}
		\begin{equation}
			K_{DttD}(x)=\frac{K_{tDDt}(x)}{(1-x)^2}=\frac{1}{6\delta x^3}+\frac{3\log x +10}{18x^3}
		\end{equation}
		We can now use crossing relations to relate $DDtt$ to $ttDD$ and other combinations like this. The only non trivial one is 
		\begin{equation}
			\mathcal{G}_{DttD}(x)=(1-x)^2\mathcal{G}_{tDDt}(x)
		\end{equation}
		Using these, we get that 
		\begin{equation}
			\begin{split}
				&\frac{1}{2}\int_0^\infty d\tau_1d\tau_2d\tau_3d\tau_4 \tau_1\tau_2\langle D(\tau_1)D(\tau_2)t(\tau_3)t(\tau_4)\rangle_c D(\tau_1)D(\tau_2)t(\tau_3)t(\tau_4)\rangle\\&=\frac{2}{3\delta}\int_0^1 dx (\frac{\mathcal{G}_{DDtt}(x)}{x^2}+\frac{\mathcal{G}_{DtDt}(x)}{x^3}+\frac{\mathcal{G}_{DttD}(x)}{x^3})\\& + \frac{2}{9}\int_0^1dx\Bigg((3\log x+10)(\frac{\mathcal{G}_{DDtt}(x)}{x^2}+\frac{\mathcal{G}_{DtDt}(x)}{x^3}+\frac{\mathcal{G}_{DttD}(x)}{x^3})+3(1-x)(\frac{\mathcal{G}_{DtDt}(x)}{x^2}-\frac{\mathcal{G}_{DDtt}(x)}{x^4})\Bigg)
			\end{split}
		\end{equation}
		We can now use the soft sum rule
		\begin{equation}
			\int_0^1 dx (\frac{\mathcal{G}_{DDtt}(x)}{x^2}+\frac{\mathcal{G}_{DtDt}(x)}{x^3}+\frac{\mathcal{G}_{DttD}(x)}{x^3})=0
		\end{equation}
		And reduce this to
		\begin{equation}
			\begin{split}
				&\frac{1}{2}\int_0^\infty d\tau_1d\tau_2d\tau_3d\tau_4 \tau_1\tau_2\langle D(\tau_1)D(\tau_2)t(\tau_3)t(\tau_4)\rangle_c\\&= \frac{2}{3}\int_0^1dx\Bigg(\log x(\frac{\mathcal{G}_{DDtt}(x)}{x^2}+\frac{\mathcal{G}_{DtDt}(x)}{x^3}+\frac{\mathcal{G}_{DttD}(x)}{x^3})+(1-x)(\frac{\mathcal{G}_{DtDt}(x)}{x^2}-\frac{\mathcal{G}_{DDtt}(x)}{x^4})\Bigg)
			\end{split}
		\end{equation}
		\subsubsection*{Symmetric Setup}
		Next, we look at the symmetric setup. We make the same substitutions as we did in the last two cases in the symmetric setup. Doing this, we obtain
		\begin{equation}
			\begin{split}
				K_{DDtt}(x)=&\frac{I_{-2,1,0}^{(1)}(x)-I_{-2,2-4\delta,0}^{(1)}(x)}{-1+4\delta}+\frac{I_{-2,0,0}^{(1)}(x)-I_{-2,3-4\delta,0}^{(1)}(x)}{-3+4\delta}\\&+\frac{I_{-2,2-4\delta,0}^{(1)}(x)+I_{-2,3-4\delta,0}^{(1)}(x)-I_{-2,0,0}^{(1)}(x)-I_{-2,1,0}^{(1)}(x)}{-2+4\delta}
			\end{split}
		\end{equation}
		\begin{equation}
			\begin{split}
				K_{DtDt}(x)=&x\frac{I_{-1,2,1}^{(3/2)}(x)-I_{-1,3-4\delta,1}^{(3/2)}(x)}{-1+4\delta}+\frac{I_{-1,1,2}^{(3/2)}(x)-I_{-1,4-4\delta,2}^{(3/2)}(x)}{-3+4\delta}\\&+\frac{I_{-1,3-4\delta,2}^{(3/2)}(x)-I_{-1,1,2}^{(3/2)}(x)+xI_{-1,4-4\delta,1}^{(3/2)}(x)-xI_{-1,2,1}^{(3/2)}(x)}{-2+4\delta}
			\end{split}
		\end{equation}
		\begin{equation}
			\begin{split}
				K_{DttD}(x)=\frac{I_{1,3-4\delta,0}^{(3/2)}(x)-I_{1,1,0}^{(3/2)}(x)}{-2+4\delta}+\frac{I_{1,1,0}^{(3/2)}(x)-I_{1,4-4\delta,0}^{(3/2)}}{-3+4\delta}
			\end{split}
		\end{equation}
		\begin{equation}
			\begin{split}
				K_{tDDt}(x)=&x\frac{I_{-1,1,1}^{(3/2)}(x)-I_{-1,2-4\delta,1}^{(3/2)}(x)}{-1+4\delta}+\frac{I_{-1,2-4\delta,2}^{(3/2)}(x)-I_{-1,-1,2}^{(3/2)}(x)}{-3+4\delta}\\&+\frac{I_{-1,0,2}^{(3/2)}(x)-I_{-1,2-4\delta,2}^{(3/2)}(x)+xI_{-1,0,1}^{(3/2)}(x)-xI_{-1,2-4\delta,1}^{(3/2)}(x)}{-2+4\delta}
			\end{split}
		\end{equation}
		\begin{equation}
			K_{tDtD}(x)=\frac{I_{1,2-4\delta,0}^{(3/2)}(x)-I_{1,-1,0}^{(3/2)}(x)}{-3+4\delta}+\frac{I_{1,0,0}^{(3/2)}(x)-I_{1,2-4\delta,0}^{(3/2)}(x)}{-2+4\delta}
		\end{equation}
		\begin{equation}
			K_{ttDD}(x)=\frac{I_{2,3-4\delta,2}^{(2)}(x)-I_{2,0,2}^{(2)}(x)}{-3+4\delta}+x\frac{I_{2,1,1}^{(2)}(x)-I_{2,3-4\delta,1}^{(2)}(x)}{-2+4\delta}
		\end{equation}
		Thus, we get the series expansions
		\begin{equation}
			K_{DDtt}(x)=-K_{ttDD}(x)=\frac{1}{12\delta x^2}+\frac{3\log x+5}{18x^2}
		\end{equation}
		\begin{equation}
			K_{DtDt}(x)=-K_{tDtD}(x)=\frac{1}{12\delta x^3}+\frac{3\log x+5+3x(1-x)}{18x^3}
		\end{equation}
		\begin{equation}
			K_{DttD}(x)=-\frac{K_{tDDt}(x)}{(1-x)^2}=\frac{1}{12\delta x^3}+\frac{3\log x+5}{18x^3}
		\end{equation}
		Once again, using all of these, along with the soft sum rule, we obtain
		\begin{equation}
			\begin{split}
				&\int_0^\infty d\tau_1\int_0^\infty d\tau_2\int_0^\infty d\tau_3 \int_{-\infty}^0d\tau_4 \tau_4\tau_3\langle t(\tau_1)t(\tau_2)D(\tau_3)D(\tau_4)\rangle\\&+2\int_0^\infty d\tau_1\int_0^\infty d\tau_2\int_0^\infty d\tau_3 \int_{-\infty}^0d\tau_4 \tau_1\tau_2\langle D(\tau_1)D(\tau_2)t(\tau_3)t(\tau_4)\rangle \\&=-\frac{4}{3}\int_0^1dx\Bigg(\log x (\frac{\mathcal{G}_{DDtt}(x)}{x^2}+\frac{\mathcal{G}_{DtDt}(x)}{x^3}+\frac{\mathcal{G}_{DttD}(x)}{x^3})+\frac{1-x}{x^2}\mathcal{G}_{DtDt}(x)\Bigg)
			\end{split}
		\end{equation}
		\section{Sum Rules from broken symmetry constraints}\label{App:AppC}
		Throughout the text, we used several so called soft sum rules to simplify expressions at various stages. These rules were derived across different papers, but were put together concisely in \cite{Girault:2025kzt}.For the sake of completeness, we state the rules here, and test them in some example theories. We present all the identities in the notation we used in this text.
		\subsection{Tilt Operator}
		\subsubsection*{Soft Sum Rule}
		The soft sum rule for tilt operators has been stated in several papers \cite{Girault:2025kzt,Cavaglia:2022qpg}. The rule is given by
		\begin{equation}
			\int_0^1dx \frac{G_t(x)}{x^2}=0
		\end{equation}
		This rule was verified in the SYM SCFT in \cite{Cavaglia:2022qpg}. For Yukawa CFTs and the O(N) model CFT, we have \cite{Barrat:2023ivo,Gimenez-Grau:2022czc}
		\begin{equation}
			G_t(x)=\frac{g_{2*}}{8\pi^2}\Big(x\log(1-x)+\frac{x^2}{1-x}\log x\Big)+\mathcal{O}(\epsilon^2)
		\end{equation} 
		If we naively substitute this into the soft sum rule, we get
		\begin{equation}
			\int_0^1dx\frac{G_t(x)}{x^2}=-\frac{g_{2*}}{24}
		\end{equation}
		This seemingly violates the soft sum rule. As we have dealt with in Sec.\ref{sec:WCA}. However, when we look at the four point function in terms of the OPE expansion, we have
		\begin{equation}\label{eq:GOPE}
			G_t(x)=\sum_n x^{\Delta_n}C_{tt\mathcal{O}_n}^2 {}_2F_1(\Delta_n,\Delta_n;2\Delta_n;x)
		\end{equation}
		Note that here, we have this to be the full $G(x)$, not just the connected part. Thus, we have
		\begin{equation}
			G_t(x)=G(x)-\Big(1+x^2+\frac{x^2}{(1-x)^2}\Big)
		\end{equation}
		We have
		\begin{equation}
			\int_0^1dxx^{\Delta_n-2}{}_2F_1(\Delta_n,\Delta_n;2\Delta_n;x)=\frac{4^{\Delta_n}\Gamma(\Delta_n+\frac{1}{2})}{2(\Delta_n-1)\Gamma(1+\Delta_n)\sqrt{\pi}}
		\end{equation}
		As we can see, the source of the issue is the term where the exchanged operator is of dimension near 1. The divergence comes from it's contribution near $x=0$. We can thus separate it out to isolate the problematic part. However, due to crossing, there must be issues around $x=1$ as well. To bypass this issue, we use the crossing relations to keep the domains of the integrals $[0,\frac{1}{2}]$. Doing so, we see the soft sum rule becomes
		\begin{equation}
			\int_0^\frac{1}{2}dx\frac{G_t(x)}{x^2}=0
		\end{equation}
		We separate out the contribution from the $\Delta_n\sim1$ operator and define
		\begin{equation}
			\Tilde{G}_t(x)=G(x)-\Big(1+x^2+\frac{x^2}{(1-x)^2}\Big)-[\text{Contribution from } \Delta_n\sim1]
		\end{equation}
		We know that there is only one operator $\phi_1$ of dimension near one. The soft sum rule now becomes
		\begin{equation}
			C_{tt\phi_1}^2\int_{0}^\frac{1}{2}dx x^{\Delta_{\phi_1}-2}{}_2F_1(\Delta_{\phi_1},\Delta_{\phi_1};2\Delta_{\phi_1};x)+\int_0^\frac{1}{2}dx \frac{\Tilde{G}_t(x)}{x^2}=0
		\end{equation}
		Keeping terms only to $\mathcal{O}(\epsilon)$, we have
		\begin{equation}
			\Tilde{G}_t=G_t+\mathcal{O}(\epsilon^2)
		\end{equation}
		We also have
		\begin{equation}
			C_{tt\phi_1}^2\int_{0}^\frac{1}{2}dx x^{\Delta_{\phi_1}-2}{}_2F_1(\Delta_{\phi_1},\Delta_{\phi_1};2\Delta_{\phi_1};x)=\frac{C_{tt\phi_1}^2}{\Delta_{\phi_1}-1}+\mathcal{O}(\epsilon^2)
		\end{equation}
		Here, we use the fact that
		\begin{equation}\label{eq:epsexpdata}
			\begin{split}
				C_{tt\phi_1}=&\epsilon C_{tt\phi_1}^{(1)}+\epsilon^2C_{tt\phi_1}^{(2)}+\dots\\
				\Delta_{\phi_1}=& 1+\epsilon\Delta_{\phi_1}^{(1)}+\epsilon^2\Delta_{\phi_1}^{(2)}+\dots
			\end{split}
		\end{equation}
		We have
		\begin{equation}
			\int_0^\frac{1}{2}dx\frac{G_t(x)}{x^2}=-\frac{g_{2*}}{48}
		\end{equation}
		We also obtain from the computed values of $\Delta_{\phi_1}$ and $C_{tt\phi_1}$ to $\mathcal{O}(\epsilon)$
		\begin{equation}
			\frac{C_{tt\phi_1}^2}{\Delta_{\phi_1}-1}=\frac{g_{2*}}{48}
		\end{equation}
		We thus see that the soft sum rule does indeed hold, and the calculation highlights the crucial role of the weak coupling anomaly in implementing the integral constraints. The same calculation was performed in \cite{Cavaglia:2022qpg}.
		\subsubsection*{Double Soft Sum Rule}\label{sec:RTI}
\begin{figure}
			\centering
			\includegraphics[width=0.8\linewidth]{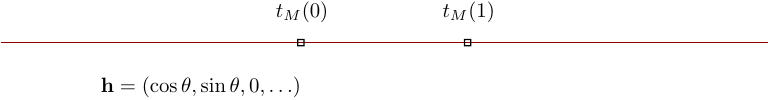}
			\caption{We turn on a uniform internal space deformation over the entire defect. We place tilt insertions $t_M$, where $M$ denotes a direction orthogonal to the deformation. These insertions are places at positions $\tau=0,1$. We require that the two point function of the inserted tilt operators is invariant under the uniform deformation.}
			\label{fig:TiltRTFig}
		\end{figure}

		We also have a double soft sum rule or the Riemann tensor identity. We derive this in our scheme for completeness. Note that we arrived at the identity for the derivatives of the cusp anomalous dimension by noticing that the cusp anomalous dimension is only dependent on the relative angle between the arms of the defect, and not on the particular configuration used in the perturbative expansion. We could however attempt to emulate the method used in \cite{Cavaglia:2022yvv} and attempt to derive a symmetry based constraint to arrive at a value for the three point functions. We consider a line defect with a uniform coupling over its length. We use the fact that the expectation value of the defect as well as correlation functions of operators unaffected by the deformation are independent of the internal space orientation of induced by the coupling\footnote{In \cite{Cavaglia:2022yvv}, the same constraint was derived and used.}.
		The setup is shown in Fig.\ref{fig:TiltRTFig}.
		We have
		\begin{equation}
			\langle t_M(0)t_M(1)e^{-\delta S}\rangle=\langle t_M(0)t_M(1)\rangle
		\end{equation}  
		where $M$ is some direction orthogonal to the internal space deformation, and
		\begin{equation}
			\delta S=\int_{-\infty}^\infty d\tau (\mathbf{s}t(\tau)+\sum_{n,k\geq2}b_{n,k}\mu^{\Delta_n-1}\mathbf{s}^{k}\mathcal{O}_n(\tau))
		\end{equation}
		We use this constraint to $\mathcal{O}(\mathbf{s}^2)$. We thus, get the first non-trivial constraint to be
		\begin{equation}
			\mu^{-2\delta}\frac{1}{2}\int d\tau_1d\tau_2 \langle t_M(0)t_M(1)t(\tau_1)t(\tau_2)\rangle-\sum_{n}b_{n,2}\mu^{\Delta_n-1}\int d\tau \langle t_M(0)t_M(1)\mathcal{O}_n(\tau)\rangle=0
		\end{equation}
		where we also have
		\begin{equation}
			\langle t_M(\tau_1) t(\tau_2)\rangle=0
		\end{equation}
		The three point function contributes exactly $I_{\rm 3pt}$ to the finite part of the right hand side by the same arguments as before. Details on the computation of the four point function are given in App.\ref{App:AppB1}. 
		We obtain
		\begin{equation}
			\mu^{-2\delta}\frac{1}{2}\int d\tau_1d\tau_2 \langle t_M(0)t_M(1)t(\tau_1)t(\tau_2)\rangle=\mu^{-2\delta}\Bigg(\frac{1}{\delta}\int_0^1dx\frac{G_t(x)}{x^2}+2\int_0^1dx\frac{G_{t,1}(x)\log x}{x^2}\Bigg)
		\end{equation}
		where we denote $G_{t_Mt_Mtt}=G_{t,1}$. We provide more details on this notation in the appendix with the calculation. Notice that the pole term in $\delta$ vanishes by the soft sum rule we used earlier. Thus, we can require cancellation of all finite terms to reduce the constraint to
		\begin{equation}\label{eq:tmcons}
			I_{\rm 3pt}=2C_t^2\int_0^1dx\frac{G_{t,1}(x)\log x}{x^2}
		\end{equation}
		We used the tilt operators $t_M$ as they are invariant under the deformation of the line. We can define another such operator, but in the plane of the internal space deformation. We call this operator $t_{\perp}$, and define it as
		\begin{equation}\label{eq:tperpdefRT}
			t_{\perp}(\tau)=\frac{\partial}{\partial\theta_f}\delta\mathcal{L}(\tau)=\sqrt{1-\mathbf{s}^2}\frac{\partial}{\partial\mathbf{s}}\delta\mathcal{L}(\tau)
		\end{equation}
		Where 
		\begin{equation}
			\delta\mathcal{L}(\tau)=\mathbf{s} t(\tau)+\sum_{n}\sum_{k}b_{n,k}a^{\Delta_n-1}\mathbf{s}^k\mathcal{O}_n(\tau)
		\end{equation}
		is the deformation in the defect Lagrangian\footnote{The action over the line is defined as $\delta S=\int_{-\infty}^\infty d\tau \delta\mathcal{L}(\tau)$}. We once again implement the same constraint as before
		\begin{equation}\label{eq:RTtperpcons}
			\langle t_\perp(0)t_\perp(1)e^{-\delta S}\rangle=\langle t_\perp(0)t_\perp(1)\rangle
		\end{equation}
		The operator $t_\perp$ is the tilt operator for the deformed defect. In the case where we set $\mathbf{s}=0$, we get back the tilt operator defined for the original defect. 
		Using the definition Eq.(\ref{eq:tperpdefRT}), we obtain
		\begin{equation}
			t_\perp(\tau)=\sqrt{1-\mathbf{s}^2}t(\tau)+\sum_{n,k}b_{n,k}\mu^{\Delta_n-1}k\sqrt{1-\mathbf{s}^2}s^{k-1}\mathcal{O}_n(\tau)
		\end{equation}
		The constraint Eq.(\ref{eq:RTtperpcons}) is trivially true to $\mathcal{O}(\mathbf{s})$. At $\mathbf{s}^2$, we obtain 
		\begin{equation}
			\begin{split}
				0=&-C_t-2\sum_{n}b_{n,2}\mu^{\Delta_n-1}\int_{-\infty}^\infty d\tau(\langle t(0)\mathcal{O}_n(1) t(\tau) \rangle+\langle t(1)\mathcal{O}_n(0) t(\tau) \rangle)\\&-\sum_{n}\int_{-\infty}^{\infty}d\tau b_{n,2}\mu^{\Delta_n-1}\langle t(0)t(1)\mathcal{O}_n(\tau)\rangle\\&+\frac{1}{2}\int_{-\infty}^{\infty}\int_{-\infty}^{\infty}d\tau_3d\tau_4\langle t(0)t(1)t(\tau_3)t(\tau_4)\rangle
			\end{split}
		\end{equation}
		We will now do the 4 point integral computations used in the Riemann Tensor Identity for the tilt operators. The integral we wish to compute is 
		\begin{equation}
			\mu^{-2\delta}\int d\tau_1d\tau_2 \langle t_M(0)t_M(1)t(\tau_1)t(\tau_2)\rangle
		\end{equation}
		Before proceeding with the calculation, we define
		\begin{equation}
			\langle t_a(\tau_1)t_b(\tau_2)t_c(\tau_3)t_d(\tau_4)\rangle=\frac{C_t^2}{\tau_{12}^{2\Delta_t}\tau_{34}^{2\Delta_t}}G_t(x)
		\end{equation}
		where $\tau_{ij}=\tau_j-\tau_i$, and $x=\frac{\tau_{12}\tau_{34}}{\tau_{13}\tau_{24}}$. We further write 
		\begin{equation}
			G_t(x)=\delta^{ab}\delta^{cd}G_{t,1}(x)+\delta^{ac}\delta^{bd}G_{t,2}(x)+\delta^{ad}\delta^{bc}G_{t,3}(x)
		\end{equation}
		Now, we proceed with the computation of the integral. We exploit the symmetry of the positions of the two tilt operators being integrated over. We enforce an ordering, say $\tau_1<\tau_2$. The line is naturally divided into three regions by the two externally inserted tilt operators, denote them as
		\begin{equation}
			\begin{split}
				1 :& \tau<0\\
				2 :& 0<\tau<1\\
				3 :& 1<\tau
			\end{split}
		\end{equation}
		Thus, the full domain of the ordered variables gets divided into six regions which we denote by $[11],[12],[13],[22],[23],[33]$. The first number denotes the region in which $\tau_1$ lies, and the second denotes the region in which $\tau_2$ lies. We evaluate the integral by subdividing into these six regions so that we can always define the cross ratio to obey $0<x<1$. Denote the contributions from the six regions by $I_{[ij]}$. In each region, we change variables to $t,x$, where $0<t<1,0<x<1$. In region $[11]$, we make the following variable change
		\begin{equation}
			\tau_1=-\frac{t}{x(1-t)}\qquad \tau_2=-\frac{(1-x)t}{x}
		\end{equation}
		From this, we obtain
		\begin{equation}
			I_{[11]}=\int_0^1 dx G_{t,1}(x)x^{2\Delta_t-3}\int_0^1dt(1-t)^{2\Delta_t-2}t^{1-2\Delta_t}(x+(1-x)t)^{1-2\Delta_t}
		\end{equation}
		We can expand in $\delta$ to get
		\begin{equation}
			I_{[11]}=\int_0^1 dx G_{t,1}(x)\Big(\frac{1}{2\delta x^2}+\frac{\log x}{x^2}+\mathcal{O}(\delta)\Big)
		\end{equation}
		Next, we deal with the region $[12]$. We change variables
		\begin{equation}
			\tau_1=-\frac{tx}{1-t}\qquad \tau_2=(1-x)t
		\end{equation}
		This gives us
		\begin{equation}
			I_{[12]}=\int_0^1dxG_{t,2}(x)x^{-2\Delta_t}\int_0^1dt (1-t)^{2\Delta_t-2}t^{1-2\Delta_t}(1-t(1-x))^{1-2\Delta_t}
		\end{equation}
		We can expand in $\delta$ to get 
		\begin{equation}
			I_{[12]}=\int_0^1dx G_{t,2}(x)\Big(\frac{1}{2\delta x^2}+\mathcal{O}(\delta)\Big)
		\end{equation}
		Next, we deal with the region $[13]$. We change variables
		\begin{equation}
			\tau_1=-\frac{x}{t(1-x)}\qquad \tau_2=\frac{1}{(1-x)(1-t)}
		\end{equation}
		This gives us
		\begin{equation}
			I_{[13]}=\int_0^1dxG_{t,3}(x)x^{-2\Delta_t}(1-x)^{(4\Delta-3)}\int_0^1dt(1-t)^{2\Delta_t-2}t^{(2\Delta_t-2)}(x+(1-x)t)^{1-2\Delta_t}
		\end{equation}
		We can expand in $\delta$ to get
		\begin{equation}
			I_{[13]}=\int_0^1dx G_{t,3}(x)\Big(-\frac{\log x}{x^2}+\mathcal{O}(\delta)\Big)
		\end{equation}
		Next, we deal with the region $[22]$. We change variables
		\begin{equation}
			\tau_1=t\qquad \frac{t}{x+(1-x)t}
		\end{equation}
		This gives us
		\begin{equation}
			I_{[22]}=\int_0^1dxG_{t,3}(x)x^{-2\Delta_t}\int_0^1dt(1-t)^{1-2\Delta_t}t^{1-2\Delta_t}(x+(1-x)t)^{2\Delta_t-2}
		\end{equation}
		Expanding in $\delta$ gives us
		\begin{equation}
			I_{[22]}=\int_0^1dx G_{t,3}(x)\Big(\frac{1}{\delta x^2}++\frac{\log x}{x^2}+\mathcal{O}(\delta)\Big)
		\end{equation}
		Next, we deal with region $[23]$. We change variables to
		\begin{equation}
			\tau_1=x+(1-x)t\qquad \tau_2=\frac{x+(1-x)t}{t}
		\end{equation}
		This gives us
		\begin{equation}
			I_{[23]}=\int_0^1dxG_{t,2}(x)x^{-2\Delta_t}\int_0^1 dt (1-t)^{1-2\Delta_t}t^{2\Delta_t-2}(x+(1-x)t)^{1-2\Delta_t}
		\end{equation}
		Expanding in $\delta$ gives us
		\begin{equation}
			I_{[23]}=\int_0^1 dx G_{t,2}(x)\Big(\frac{1}{2\delta x^2}+\mathcal{O}(\delta)\Big)
		\end{equation}
		Lastly, we deal with the region $[33]$. We change variables to
		\begin{equation}
			\tau_1=\frac{1}{x+(1-x)t}\qquad\tau_2=\frac{1}{t}
		\end{equation}
		This gives us
		\begin{equation}
			I_{[33]}=\int_0^1dxG_{t,1}(x)x^{-2\Delta_t}\int_0^1dt(1-t)^{1-2\Delta_t}t^{2\Delta_t-2}(x+(1-x)t)^{2\Delta_t-2}
		\end{equation}
		Expanding in $\delta$ gives
		\begin{equation}
			I_{[33]}=\int_0^1dxG_{t,1}(x)\Big(\frac{1}{2\delta x^2}+\frac{\log x}{x^2}+\mathcal{O}(\delta)\Big)
		\end{equation}
		We can put all of these together to give
		\begin{equation}
			\mu^{-2\delta}\int d\tau_1d\tau_2 \langle t_M(0)t_M(1)t(\tau_1)t(\tau_2)\rangle=2(1-2\delta\log\mu)\int_0^1dx\Big(\frac{G_t(x)}{\delta x^2}+\frac{2G_{t,1}(x)\log x}{x^2}+\mathcal{O}(\delta)\Big)
		\end{equation}
		The $\frac{1}{\delta}$ pole vanishes by the soft sum rule $\int_0^1dx\frac{G_t(x)}{x^2}=0$. Thus, we get
		\begin{equation}
			\mu^{-2\delta}\int d\tau_1d\tau_2 \langle t_M(0)t_M(1)t(\tau_1)t(\tau_2)\rangle=2\int_0^1 dx\frac{2G_{t,1}(x)}{x^2}\log x+\mathcal{O}(\delta)
		\end{equation}
		The four point function integral evaluates similarly as earlier, and we obtain
		\begin{equation}
			\frac{1}{2}\int_{-\infty}^{\infty}\int_{-\infty}^{\infty}d\tau_3d\tau_4\langle t(0)t(1)t(\tau_3)t(\tau_4)\rangle=2C_t^2\int_0^1dx\frac{G_t(x)}{x^2}\log x
		\end{equation}
		The three point function integrals evaluate to 
		\begin{equation}
			\sum_{n}b_{n,2}\mu^{\Delta_n-1}\int_{-\infty}^\infty d\tau(\langle t(0)\mathcal{O}_n(1) t(\tau) \rangle+\langle t(1)\mathcal{O}_n(0) t(\tau) \rangle)=I_{\rm 3pt}^{\rm tilt}
		\end{equation}
		and
		\begin{equation}
			\sum_{n}\int_{-\infty}^{\infty}d\tau b_{n,2}\mu^{\Delta_n-1}\langle t(0)t(1)\mathcal{O}_n(\tau)\rangle=I_{\rm 3pt}^{\rm tilt}
		\end{equation}
		Thus, the constraint becomes
		\begin{equation}\label{eq:tperpcons}
			3I_{\rm 3pt}^{\rm tilt}=-C_t+2C_t^2\int_0^1dx\frac{G_t(x)}{x^2}\log x
		\end{equation}
		We can combine Eq.(\ref{eq:tperpcons}) and Eq.(\ref{eq:tmcons}) to obtain
		\begin{equation}\label{eq:rtid}
			\frac{1}{2C_t}=\int_0^1dx\frac{G_{t}(x)-3G_{t,1}(x)}{x^2}\log x
		\end{equation}
		This is precisely the Riemann Tensor constraint (or tilt double soft sum rule) obtained in \cite{Drukker:2022pxk, Girault:2025kzt}. It can also be obtained by combining either one of Eq.(\ref{eq:tperpcons}) or Eq.(\ref{eq:tmcons}) with Eq.(\ref{eq:cadtiltasym}) or Eq.(\ref{eq:cadtiltsym}) to give us the identity Eq.(\ref{eq:cadtilttrig}). 
		\subsection{Displacement Operator}
		\subsubsection*{Soft Sum Rule}
		The soft sum rule for four displacement operators is given in \cite{Girault:2025kzt}. The rule is given by
		\begin{equation}
			\int_0^1dx\frac{(1-x+x^2)G_{D}(x)}{x^4}=0
		\end{equation}
		As we did earlier, we convert the integral from one over $[0,1]$ to one over $[0,\frac{1}{2}]$. Thus, we use
		\begin{equation}
			\int_0^\frac{1}{2}dx\frac{(1-x+x^2)G_{D}(x)}{x^4}=0
		\end{equation}
		The anomalous terms that arise from this integral are $\frac{5}{6}\frac{C_{DD\phi_1}^2}{\Delta_{\phi_1}-1}+\sum_{\mathcal{O}_3}\frac{C_{DD\mathcal{O}_3}^2}{\Delta_{\mathcal{O}_3}-3}$. Thus, we can use the explicit expression for $G_D$ to obtain
		\begin{equation}
			\frac{5}{6}\frac{C_{DD\phi_1}^2}{\Delta_{\phi_1}-1}+\sum_{\mathcal{O}_3}\frac{C_{DD\mathcal{O}_3}^2}{\Delta_{\mathcal{O}_3}-3}+g_{2,*}\Big(-\frac{1}{96}+\frac{11}{128\pi^2}\Big)=0
		\end{equation}
		This simplifies to
		\begin{equation}
			\sum_{\mathcal{O}_3}\frac{C_{DD\mathcal{O}_3}^2}{\Delta_{\mathcal{O}_3}-3}=-\frac{11g_{2,*}}{128\pi^2}-\frac{g_{2,*}}{144}
		\end{equation}
		\subsubsection*{Double Soft Sum Rules}
		For completeness, we state the double soft sum rules for four displacement operators from \cite{Girault:2025kzt}. Note that we haven't derived these here, but we expect that these should arise from symmetry based conditions as implemented for the tilt operators while deriving the Riemann Tensor Identity. 
		\begin{equation}
			\begin{split}
				&\int_0^1 dx \frac{xG_{1,D}(x)+(1-x)G_{3,D}(x)-G_{2,D}(x)}{x^3}\log x=-\frac{1}{2C_D}\\&
				\int_0^1 dx \frac{(x^2+2x-2)G_{1,D}(x)+(2x-1)G_{3,D}(x)+(x^2-1)G_{2,D}(x)}{x^4}\log x =0\\&
				\int_0^1 dx\frac{(7x^2-2x+2)G_{1,D}(x)-(6x^2-6x+1)G_{3,D}(x)-(x^2+4x+1)G_{2,D}(x)}{x^4}\log x =0
			\end{split}
		\end{equation}
		These were analysed in various theories in \cite{Gabai:2025zcs,Girault:2025kzt}. We provide the results to leading order. One can compute the higher order terms using the same methods used in the main text. We begin with the first rule. We obtain
		\begin{equation}
			-\frac{p_{D_2D_2D_3D_3,12}^{\phi_1}}{(q_{D_2D_2D_3D_3,12}^{\phi_1})^2}=-\frac{\pi^2}{h_{*,0}^2}
		\end{equation}
		This agrees with what we obtain by plugging in the explicit values for the OPE coefficients and dimensions. Next, we look at the second rule. We obtain
		\begin{equation}
			-\frac{4}{3}\frac{p_{D_2D_2D_3D_3,12}^{\phi_1}}{(q_{D_2D_2D_3D_3,12}^{\phi_1})^2}+2\sum_{\mathcal{O}_3}\bigg(\frac{p_{D_2D_2D_3D_3,32}^{\mathcal{O}_3}}{(q_{D_2D_2D_3D_3,32}^{\mathcal{O}_3})^2}+\frac{p_{D_2D_3D_2D_3,32}^{\mathcal{O}_3}}{(q_{D_2D_3D_2D_3,32}^{\mathcal{O}_3})^2}\bigg)=0
		\end{equation}
		Finally, from the third rule, we obtain
		\begin{equation}
			-\frac{16}{3}\frac{p_{D_2D_2D_3D_3,12}^{\phi_1}}{(q_{D_2D_2D_3D_3,12}^{\phi_1})^2}+4\sum_{\mathcal{O}_2}\frac{p_{D_2D_2D_3D_3,22}^{\mathcal{O}_2}}{(q_{D_2D_2D_3D_3,22}^{\mathcal{O}_2})^2}+2\sum_{\mathcal{O}_3}\Bigg(\frac{p_{D_2D_2D_3D_3,32}^{\mathcal{O}_3}}{(q_{D_2D_2D_3D_3,32}^{\mathcal{O}_3})^2}+\frac{p_{D_2D_3D_2D_3,32}^{\mathcal{O}_3}}{(q_{D_2D_3D_2D_3,32}^{\mathcal{O}_3})^2}\Bigg)=0
		\end{equation}
		The cusp sum rules can be used to higher order as well. We can do this the same way as was done in Sec.\ref{sec:WCA}. 
		\subsection{Mixed Correlators}
		\subsubsection*{Soft Sum Rules}
		The soft sum rules in the mixed case are given in \cite{Gabai:2025zcs,Girault:2025kzt}. The soft sum rules with 2 tilts and 2 displacements thus for $n=0,1,2$ are
		\begin{equation}
			\int_0^1dx\Big(\frac{((-1)^{2-n}(1-x)^{2-n}+1)G_{DDtt}(x)}{x^{4-n}}+\frac{G_{DtDt}(x)}{x^{n+1}}\Big)=0
		\end{equation}
		These explicitly read
		\begin{equation}
			\int_0^1dx\Big(\frac{((1-x)^{2}+1)G_{DDtt}(x)}{x^{4}}+\frac{G_{DtDt}(x)}{x^{1}}\Big)=0
		\end{equation}
		\begin{equation}
			\int_0^1dx\Big(\frac{G_{DDtt}(x)}{x^{2}}+\frac{G_{DtDt}(x)}{x^{2}}\Big)=0
		\end{equation}
		\begin{equation}
			\int_0^1dx\Big(2\frac{G_{DDtt}(x)}{x^{2}}+\frac{G_{DtDt}(x)}{x^{3}}\Big)=0
		\end{equation}
		For the purpose of demonstrating how non-analytic behavior around dimensions where we do not have poles, we use these rules in the case of the strongly coupled $\mathcal{N}=4$ Super Yang Mills SCFT. We will have non analytic behavior coming from blocks of dimension near two.\\
		We have
		\begin{equation}
			G_{DDtt}(x)=-\frac{1}{g\pi}\Big(1-(\frac{1}{2}-\frac{1}{x})\log(1-x)\Big)
		\end{equation}
		\begin{equation}
			G_{DtDt}=-\frac{x^3}{g\pi}\Big(1+(\frac{1}{2}-x)\log\frac{x}{1-x}\Big)
		\end{equation}
		We have
		\begin{equation}
			\int_0^1dx\frac{((1-x)^{2}+1)x^{\Delta}{}_2F_1(\Delta,\Delta;2\Delta;x)}{x^{4}}=\frac{2^{2\Delta-1}(\Delta^2-\Delta-4)\Gamma(\Delta+\frac{1}{2})}{\Gamma(1+\Delta)\sqrt{\pi}(\Delta^3-2\Delta^2-5\Delta+6)}\quad \Delta>3
		\end{equation}
		This can be continued to lower dimensions. We get
		\begin{equation}
			\int_0^1dx\frac{((1-x)^{2}+1)x^{2}{}_2F_1(2,2;4;x)}{x^{4}}=\frac{3}{2}
		\end{equation}
		Thus,we have the integrals 
		\begin{equation}
			\int_0^1dx \frac{((1-x)^{2}+1)G_{DDtt}(x)}{x^{4}}=\frac{1}{8\pi g}
		\end{equation}
		\begin{equation}
			\int_0^1dx\frac{G_{DtDt}(x)}{x^{1}}=-\frac{1}{8\pi g}
		\end{equation}
		\begin{equation}
			\int_0^1dx\frac{G_{DDtt}(x)}{x^{2}}=\frac{1}{4\pi g}
		\end{equation}
		\begin{equation}
			\int_0^1dx \frac{G_{DtDt}(x)}{x^{2}}=-\frac{1}{4\pi g}
		\end{equation}
		\begin{equation}
			\int_0^1dx \frac{G_{DtDt}(x)}{x^{3}}=-\frac{1}{2\pi g}
		\end{equation}
		Thus, we see all the rules are obeyed as expected in the strongly coupled $\mathcal{N}=4$ Super Yang Mills SCFT. Next, we deal with using the rules in the case of Yukawa and the critical O(N) model CFTs. We first convert the rules to be integrals over the interval $[0,\frac{1}{2}]$ in order to deal with the weak coupling anomaly properly. The second and third rules are equivalent once we convert to the new interval using crossing. Now, the rules are
		\begin{equation}
			\int_0^\frac{1}{2}dx\frac{xG_{DDtt}(x)+G_{DttD}(x)+G_{DtDt}(x)}{x^3}=0
		\end{equation}
		\begin{equation}
			\int_0^\frac{1}{2}dx\Big[\frac{(1-x)G_{DDtt}(x)}{x^4}+\frac{G_{DttD}(x)}{x^2(1-x)^2}-\frac{(1-x)G_{DtDt}(x)}{x^2}\Big]=0
		\end{equation}
		The last rule can be written as
		\begin{equation}
			\int_0^1dx\Big[\frac{(1-x)G_{DDtt}(x)}{x^4}-\frac{(1-x)G_{DtDt}(x)}{x^2}\Big]=0
		\end{equation}
		We can also write the last rule as
		\begin{equation}
			\int_0^\frac{1}{2}dx\Big[\frac{(1-x)G_{DDtt}(x)}{x^4}+\frac{G_{tDDt}(x)}{x^2}-\frac{(1-x)G_{DtDt}(x)}{x^2}\Big]=0
		\end{equation}
		Just for the purpose of decluttering this appendix, denote the anomalies coming from $G_{abcd}$ due to operators of dimension $\Delta$ to be
		\begin{equation}
			\Sigma_{abcd}^{(\Delta)}=\sum_{\Delta_{\mathcal{O}}\sim\Delta}\frac{C_{ab\mathcal{O}}C_{cd\mathcal{O}}}{\Delta_{\mathcal{O}}-\Delta}
		\end{equation}
		The conformal blocks are as follows
		\begin{equation}
			G_{DDtt}: \quad x^{\Delta}{}_2F_1(\Delta,\Delta;2\Delta;x)
		\end{equation}
		\begin{equation}
			G_{tDDt}: \quad x^{\Delta}{}_2F_1(\Delta+1,\Delta+1;2\Delta;x)
		\end{equation}
		\begin{equation}
			G_{DttD}: \quad x^{\Delta}{}_2F_1(\Delta-1,\Delta-1;2\Delta;x)
		\end{equation}
		\begin{equation}
			G_{DtDt}:\quad x^{\Delta}{}_2F_1(\Delta-1,\Delta+1;2\Delta;x)
		\end{equation}
		We look at the different blocks and integrals to find the anomalous terms
		First, look at $\Delta\sim1$
		\begin{equation}
			\int_0^\frac{1}{2}dx\frac{1}{x^2}x^{\Delta}{}_2F_1(\Delta,\Delta;2\Delta;x)=\frac{1}{\Delta-1}+\dots
		\end{equation}
		\begin{equation}
			\int_0^\frac{1}{2}dx\frac{1-x}{x^4}x^{\Delta}{}_2F_1(\Delta,\Delta;2\Delta;x)=-\frac{1}{6(\Delta-1)}+\dots
		\end{equation}
		\begin{equation}
			\int_0^1dx\frac{1-x}{x^4}x^{\Delta}{}_2F_1(\Delta,\Delta;2\Delta;x)=-\frac{1}{6(\Delta-1)}+\dots
		\end{equation}
		\begin{equation}
			\int_0^\frac{1}{2}dx\frac{(1-x)}{x^2}x^{\Delta}{}_2F_1(\Delta-1,\Delta+1;2\Delta;x)=\frac{1}{\Delta-1}+\dots
		\end{equation}
		\begin{equation}
			\int_0^\frac{1}{2}dx\frac{1}{x^2}x^{\Delta}{}_2F_1(\Delta+1,\Delta+1;2\Delta;x)=\frac{1}{\Delta-1}+\dots
		\end{equation}
		Next, we look at $\Delta\sim2$
		\begin{equation}
			\int_0^\frac{1}{2}dx\frac{1}{x^3}x^{\Delta}{}_2F_1(\Delta-1,\Delta-1;2\Delta;x)=\frac{1}{\Delta-2}+\dots
		\end{equation}
		\begin{equation}
			\int_0^\frac{1}{2}dx\frac{1}{x^3}x^{\Delta}{}_2F_1(\Delta-1,\Delta+1;2\Delta;x)=\frac{1}{\Delta-2}+\dots
		\end{equation}
		Now, we can look at $\Delta\sim3$
		\begin{equation}
			\int_0^\frac{1}{2}dx\frac{1-x}{x^4}x^{\Delta}{}_2F_1(\Delta,\Delta;2\Delta;x)=\frac{1}{(\Delta-3)}+\dots
		\end{equation}
		\begin{equation}
			\int_0^1dx\frac{1-x}{x^4}x^{\Delta}{}_2F_1(\Delta,\Delta;2\Delta;x)=\frac{1}{(\Delta-3)}+\dots
		\end{equation}
		Also, denote
		\begin{equation}
			\int_0^\frac{1}{2}dx\frac{1-x}{x^4}x^{2}{}_2F_1(2,2;2;x)=u
		\end{equation}
		Now, we use the soft sum rules
		The first rule we use is 
		\begin{equation}
			\int_0^\frac{1}{2}dx\frac{xG_{DDtt}(x)+G_{DttD}(x)+G_{DtDt}(x)}{x^3}=0
		\end{equation}
		This gives us
		\begin{equation}
			\Sigma_{DDtt}^{(1)}+\Sigma_{DtDt}^{(2)}+\Sigma_{DttD}^{(2)}-\frac{g_{2*}}{144}=0
		\end{equation}
		We can use the fact that $\Sigma_{DttD}^{(2)}=\Sigma_{DtDt}^{(2)}$.Thus we get
		\begin{equation}
			\Sigma_{DDtt}^{(1)}+2\Sigma_{DtDt}^{(2)}=\frac{g_{2*}}{144}
		\end{equation}
		Using $	\Sigma_{DDtt}^{(1)}=\frac{g_{2*}}{48}$, we get
		\begin{equation}
			\Sigma_{DtDt}^{(2)}=-\frac{g_{2*}}{144}
		\end{equation}
		Thus, we can use the fact that there is only one operator $\partial_\perp t$ of dimension near two that has a non-zero coefficient in the $D\times t$ OPE, and its explicit data computed in \cite{Gimenez-Grau:2022czc} to verify
		\begin{equation}
			\frac{C_{Dt\partial_\perp t}^2}{\Delta_{\partial_\perp t}-2}=-\frac{g_{2*}}{144}
		\end{equation}
		The second rule we use is
		\begin{equation}
			\int_0^\frac{1}{2}dx\Big[\frac{(1-x)G_{DDtt}(x)}{x^4}+\frac{G_{tDDt}(x)}{x^2}-\frac{(1-x)G_{DtDt}(x)}{x^2}\Big]=0
		\end{equation}
		We get
		\begin{equation}
			-\frac{\Sigma_{DDtt}^{(1)}}{6}+\Sigma_{DDtt}^{(3)}-\frac{g_{2*}u}{48\pi^2}-\frac{g_{2*}}{576\pi^2}(-81-2\pi^2+144\log2)=0
		\end{equation}
		We can solve for $u$ to obtain 
		\begin{equation}
			u=\frac{27}{4}-12\log2
		\end{equation}
		This gives us
		\begin{equation}
			\Sigma_{DDtt}^{(3)}=0
		\end{equation}
		We use this fact in Sec.\ref{sec:WCA} to simplify our expressions. We can obtain this another way as well. We use
		\begin{equation}
			\int_0^1dx\frac{(1-x)}{x^4}G_{DDtt}(x)-\int_0^\frac{1}{2}dx\frac{(1-x)}{x^2}G_{DtDt}(x)=0
		\end{equation}
		This gives
		\begin{equation}
			2(-\frac{\Sigma_{DDtt}}{6}+\Sigma_{DDtt}^{(3)}+\frac{g_{2*}}{64\pi^2}-\frac{g_{2*}(15-4\pi^2)}{1728\pi^2})-2\Sigma_{DtDt}^{(1)}+\frac{g_{2*}(\pi^2-6)}{432\pi^2}=0
		\end{equation}
		Using the value of $\Sigma_{DDtt}^{(1)}$ 
		\begin{equation}
			\Sigma_{DDtt}^{(3)}=\Sigma_{DtDt}^{(1)}
		\end{equation}
		Using $\Sigma_{DtDt}^{(1)}=0$, we get
		\begin{equation}
			\Sigma_{DDtt}^{(3)}=0
		\end{equation}
		\subsubsection*{Double Soft Sum Rule}
		We state one of the double soft sum rules from \cite{Girault:2025kzt} in the case where we have mixed four point functions of two displacement operators, and two generic operators $\mathcal{O}$ of dimension $\Delta_{\mathcal{O}}$.
		\begin{equation}
			\int_0^1dx \Bigg(\frac{(x^2-1)}{x^{\Delta_{\mathcal{O}}+2}}G_{\mathcal{O}DD\mathcal{O}}(x)+\frac{(2x-1)}{x^{2+\Delta_{\mathcal{O}}}}G_{D\mathcal{O}D\mathcal{O}}(x)\Bigg)\log x=\frac{\Delta_{\mathcal{O}}}{C_D}
		\end{equation} 
		For the case where the operator is the tilt operator, the identity becomes
		\begin{equation}
			\int_0^1dx \Bigg(\frac{(x^2-1)}{x^{3}}G_{tDDt}(x)+\frac{(2x-1)}{x^{3}}G_{DtDt}(x)\Bigg)\log x=\frac{1}{C_D}
		\end{equation}
		Computing the integral as we did in the main text, we obtain at $\mathcal{O}(\epsilon^0)$
		\begin{equation}
			\frac{p_{DtDt,22}^{\partial_\perp t}}{(q_{21}^{\partial_\perp t})^2}=\frac{\pi^2}{h_{*,0}^2}
		\end{equation}
		Going to $\mathcal{O}(\epsilon)$, we obtain
		\begin{equation}
			\frac{p_{DtDt,23}^{\partial_\perp t}q_{22}^{\partial_\perp t}-2p_{DtDt,22}^{\partial_\perp t}q_{22}^{\partial_\perp t}}{(q_{21}^{\partial_\perp t})^3}=-\frac{\pi^2}{h_{*,0}^2}\Big(\frac{h_{*,1}^2}{h_{*,0}^2}+\frac{4-N_s}{3(8+N-2N_s)}\Big)+\frac{g_{2*,0}}{144\pi^2}\Big(\frac{29}{12}+\frac{11\pi^2}{36}+\zeta(3)\Big)
		\end{equation}
		We also have another rule for two tilts and two displacements given by
		\begin{equation}
			\int_0^1dx\Big(\frac{G_{DtDt}(x)+G_{DttD}(x)}{x^3}-2\frac{G_{DDtt}(x)}{x^2}\Big)\log x=0
		\end{equation}
		We can once more compute this integral, and we obtain at $\mathcal{O}(\epsilon^0)$
		\begin{equation}
			\frac{p_{DtDt,22}^{\partial_\perp t}}{(q_{21}^{\partial_\perp t})^2}=\frac{p_{DDtt,12}^{\phi_1}}{(q_{11}^{\phi_1})^2}
		\end{equation}
		This is true explicitly as 
		\begin{equation}
			\frac{p_{DtDt,22}^{\partial_\perp t}}{(q_{21}^{\partial_\perp t})^2}=\frac{p_{DDtt,12}^{\phi_1}}{(q_{11}^{\phi_1})^2}=\frac{\pi^2}{h_{*,0}}
		\end{equation}
		Going to $\mathcal{O}(\epsilon)$, we obtain
		\begin{equation}
			\frac{p_{DtDt,23}^{\partial_\perp t}q_{22}^{\partial_\perp t}-2p_{DtDt,22}^{\partial_\perp t}q_{22}^{\partial_\perp t}}{(q_{21}^{\partial_\perp t})^3}=\frac{g_{2*,0}}{288}+\frac{p_{DDtt,13}^{\phi_1}q_{12}^{\phi_1}-2p_{DDtt,12}^{\phi_1}q_{12}^{\phi_1}}{(q_{11}^{\phi_1})^3}
		\end{equation}
		Thus, we obtain
		\begin{equation}
			\frac{p_{DDtt,13}^{\phi_1}q_{12}^{\phi_1}-2p_{DDtt,12}^{\phi_1}q_{12}^{\phi_1}}{(q_{11}^{\phi_1})^3}=-\frac{\pi^2}{h_{*,0}^2}\Big(\frac{h_{*,1}^2}{h_{*,0}^2}+\frac{4-N_s}{3(8+N-2N_s)}\Big)+\frac{g_{2*,0}}{144\pi^2}\Big(\frac{29}{12}-\frac{7\pi^2}{36}+\zeta(3)\Big)
		\end{equation}

\section{Technical details of integrated conformal blocks}
\label{app:weights}
This appendix contains some technical details and the explicit expressions for the weights in the spectral sum rule which are defined 
by integrating the conformal blocks times the relevant kernels appearing in the integrated correlator identities. The case of the tilt is worked out explicitly in the main text. In this appendix we collect the details for the displacement 
and mixed cases. 

Let $\mathcal C_\Delta=\Delta(\Delta-1)$ be the Casimir eigenvalue, and set $\ell=\log4$ for brevity. 
All four weights introduced after the tilt example take the form
\begin{equation}
W_j(\Delta)=\alpha_j(\mathcal C_\Delta)h'_{j,\Delta}\!\left(\tfrac12\right)
+\beta_j(\mathcal C_\Delta)h_{j,\Delta}\!\left(\tfrac12\right),
\qquad j=D,A,B,C,
\label{eq:boundary-weights}
\end{equation}
with
\begin{equation}
h_{D,\Delta}=h_{A,\Delta}=g_\Delta,
\qquad h_{B,\Delta}=g_\Delta^{1,1},
\qquad h_{C,\Delta}=g_\Delta^{1,-1}.
\end{equation}
For displacement,
\begin{align}
\alpha_D(\mathcal C_\Delta)&=-\frac{(3\mathcal C_\Delta-5)\ell}{\mathcal C_\Delta(\mathcal C_\Delta-6)}
+\frac{3(2\mathcal C_\Delta^3-17\mathcal C_\Delta^2+10\mathcal C_\Delta-10)}{\mathcal C_\Delta^2(\mathcal C_\Delta-6)^2},\notag\\
\beta_D(\mathcal C_\Delta)&=-\frac{12\ell}{\mathcal C_\Delta-6}
+\frac{12(2\mathcal C_\Delta-17)}{(\mathcal C_\Delta-6)^2}.
\label{eq:D-coefficients}
\end{align}
For the three mixed kernels,
\begin{align}
\alpha_A(\mathcal C_\Delta)&=-\frac{\ell}{2\mathcal C_\Delta}+\frac{\mathcal C_\Delta^2+3}{\mathcal C_\Delta^2(\mathcal C_\Delta-6)},
&\beta_A(\mathcal C_\Delta)&=\frac6{\mathcal C_\Delta-6},\label{eq:A-coefficients}\\[3pt]
\alpha_B(\mathcal C_\Delta)&=-\frac{\ell}{\mathcal C_\Delta-2}
+\frac{(\mathcal C_\Delta-6)(\mathcal C_\Delta+1)}{2\mathcal C_\Delta(\mathcal C_\Delta-2)^2},
&\beta_B(\mathcal C_\Delta)&=-\frac{2\ell}{\mathcal C_\Delta-2}
+\frac{\mathcal C_\Delta^2-11\mathcal C_\Delta+6}{\mathcal C_\Delta(\mathcal C_\Delta-2)^2},\label{eq:B-coefficients}\\[3pt]
\alpha_C(\mathcal C_\Delta)&=-\frac{\ell}{\mathcal C_\Delta-2}
+\frac{2(\mathcal C_\Delta^2-5\mathcal C_\Delta+3)}{\mathcal C_\Delta(\mathcal C_\Delta-2)^2},
&\beta_C(\mathcal C_\Delta)&=-\frac{6\ell}{\mathcal C_\Delta-2}
-\frac{12(\mathcal C_\Delta+1)}{\mathcal C_\Delta(\mathcal C_\Delta-2)^2}.
\label{eq:C-coefficients}
\end{align}
These expressions agree with the ordinary integrals in their respective convergence domains and define their meromorphic continuations. Apparent singularities must be assessed in the complete weight, including the block and derivative. A finite value at a removable singularity is obtained by taking the limit; a genuine pole requires the prescribed limiting or subtraction procedure.

These results can be derived by making use of the Casimir equation satisfied by the conformal blocks.  For 
the general unequal-dimension case, the block satisfies
\begin{equation}
\mathcal D_{a,b}g_\Delta^{a,b}=\mathcal C_\Delta\,g_\Delta^{a,b},
\qquad
\mathcal D_{a,b}
=x^2(1-x)\partial_x^2+(a-b-1)x^2\partial_x+abx.
\end{equation}
Defining
\begin{equation}
\mu_{a,b}(x)=x^{-2}(1-x)^{b-a},
\qquad p_{a,b}(x)=(1-x)^{1+b-a},
\end{equation}
one may write $\mathcal D_{a,b}=\mu_{a,b}^{-1}\partial_x(p_{a,b}\partial_x)+abx$. For a kernel $K_j$, choose $H_j$ satisfying
\begin{equation}
(\mathcal C_\Delta-\mathcal D_{a,b})H_j(x)=\frac{K_j(x)}{\mu_{a,b}(x)}.
\end{equation}
Then integration by parts allows one to obtain
\begin{equation}
\int_0^{1/2}dx\,K_j(x)g_\Delta^{a,b}(x)
=\left[p_{a,b}(x)
\bigl(H_j(g_\Delta^{a,b})'-H'_jg_\Delta^{a,b}\bigr)\right]_0^{1/2}.
\end{equation}
For the present kernels, $H_j$ can be found within rational functions of $x$ plus rational functions times $\log[x(1-x)]$. The lower boundary term vanishes for values of $\Delta$ where the integral converges. Evaluating the upper term, where $\log[x(1-x)]=-\ell$ and its derivative vanishes, yields~(\ref{eq:D-coefficients})--(\ref{eq:C-coefficients}). Analytic continuation in $\Delta$ can be performed after evaluating 
the integrals. 

\section{Relevant Data in Yukawa CFTs and the O(N) model}\label{App:AppD}
From \cite{Giombi:2025evu}, we quote the fixed point values of the couplings and dimension of the dimension one operator.\\
The dimension of the dimension one operator is given as
\begin{align}\label{dphihat}
	\Delta_{1}=& 1-\frac{\epsilon }{2} + \frac{1}{(4\pi)^2} \left(\frac{g_{1*}^2N}{2}+\frac{g_{2*} h_*^2}{2}\right) + \frac{1}{(4\pi)^4} \Bigg\{g_{2*}^2  \left(\frac{(2 + N_s)}{36} - \frac{h_*^2 (N_s+8)}{12} - \frac{5h_*^4}{12}\right) - \frac{3g_{2*} g_{1*}^2 h_*^2 N}{4} \notag \\
	& + g^4_{1*}  \left(- \frac{(N_s+4)N}{4} + 3h_*^2 N \left(1 - \frac{\pi^2}{6}\right)\right)\Bigg\}
\end{align}
Where we have
\begin{equation}
	g_{1*}^2=g_{1*,0}^2\epsilon+g_{1*,1}^2\epsilon^2
\end{equation}
With
\begin{equation}
	g_{1*,0}^2=(4\pi)^2\frac{1}{N+8-2N_s}
\end{equation}
\begin{equation}
	\begin{split}
		g_{1*,1}^2=\frac{4\pi^2}{(8+N_s)^2(8+N-2N_s)^3}\Big(&N^2 \big(2 + N_s\big) \big(-1 + \xi\big) \\
		&\quad + 4 N \big(328 + 58 N_s + N_s^2 + 32 \xi + 20 N_s \xi + 2 N_s^2 \xi\big) \\
		&\quad + 2 \Big(9 N_s^4 + N_s^3 \big(94 - 10 \xi\big) + 192 N_s \big(-9 + \xi\big) \\
		&\quad\quad - 12 N_s^2 \big(5 + 3 \xi\big) + 64 \big(47 + 7 \xi\big)\Big)
	\end{split}
\end{equation}
and
\begin{equation}
	g_{2*}=g_{2*,0}\epsilon + g_{2*,1}\epsilon^2
\end{equation}
With
\begin{equation}
	g_{2*,0}=\frac{24 \pi^2
		\Big( 8 - N - 2 N_s + \sqrt{ N^2 + 4 (-4 + N_s)^2 + 4 N (28 + 5 N_s) } \Big)
	}
	{ \Big( 8 + N - 2 N_s \Big) \Big( 8 + N_s \Big) }
\end{equation}
\begin{equation}
	\begin{split}
		g_{2*,1}=-\frac{
			24 \pi^2 
		}{
			\big(8 + N - 2 N_s\big)^4 \big(8 + N_s\big)^3 
			\xi
		}\Big[&
		N^4 \big(20 + 6 N_s + N_s^2\big) \big(-1 + \xi\big) \\
		&\quad - 48 \big(-4 + N_s\big)^4 \big(14 + 3 N_s\big) \big(1 + \xi\big) \\
		&\quad - 6 N \Big(
		N_s^5 \big(17 + 5 \xi\big) + 8 N_s^4 \big(46 + 5 \xi\big) + 
		896 N_s \big(-19 + 7 \xi\big) \\
		&\quad\quad - 16 N_s^3 \big(-78 + 19 \xi\big) + 
		512 \big(33 + 23 \xi\big) - 64 N_s^2 \big(83 + 32 \xi\big)
		\Big) \\
		&\quad + N^2 \Big(
		-48 N_s^2 \big(-62 + 5 \xi\big) + N_s^4 \big(11 + 25 \xi\big) - 
		128 \big(229 + 29 \xi\big) \\
		&\quad\quad - 64 N_s \big(-19 + 199 \xi\big) + 
		N_s^3 \big(404 + 436 \xi\big)
		\Big) \\
		&\quad - N^3 \Big(
		1424 - 464 \xi + N_s^3 \big(5 + 7 \xi\big) \\&+ 
		2 N_s^2 \big(-7 + 67 \xi\big) + N_s \big(-20 + 548 \xi\big)
		\Big)
		\Big]
	\end{split}
\end{equation}
as well as
\begin{equation}
	h_{*}^2=h_{*,0}^2+h_{*,1}^2\epsilon
\end{equation}
With
\begin{equation}
	\begin{split}
		h_{*,0}^2=\frac{4(4-N_s)(N_s+8)}{\Big( 8 - N - 2 N_s + \sqrt{ N^2 + 4 (-4 + N_s)^2 + 4 N (28 + 5 N_s) } \Big)}
	\end{split}
\end{equation}
\begin{equation}
	\begin{split}
		h_{*,1}^2=&\frac{1}{
			3 \big(8 + N - 2 N_s\big)^2 \big(8 + N_s\big) 
			\xi  \big(
			N \big(-1 + \xi\big) - 2 \big(-4 + N_s\big) \big(1 + \xi\big)
			\big)^2
		}\times\\&\Big[
		-3 N^3 \big(304 - 4 N_s - 22 N_s^2 + N_s^3\big) \big(-1 + \xi\big) \\
		&\quad + 48 \big(-4 + N_s\big)^4 \big(170 + 45 N_s + 4 N_s^2\big) \big(1 + \xi\big) \\
		&\quad - N^2 \Big(
		N_s^4 \big(75 - 39 \xi + 8 \pi^2 \xi\big) + 
		48 N_s^2 \big(246 + 15 \xi + 16 \pi^2 \xi\big) \\
		&\quad\quad - 64 N_s \big(759 - 597 \xi + 32 \pi^2 \xi\big) + 
		4 N_s^3 \big(777 - 231 \xi + 40 \pi^2 \xi\big) \\
		&\quad\quad - 128 \big(1581 - 471 \xi + 128 \pi^2 \xi\big)
		\Big) \\
		&\quad + 2 N \Big(
		N_s^5 \big(183 - 81 \xi + 8 \pi^2 \xi\big) + 
		16 N_s^3 \big(-1353 + 480 \xi + 8 \pi^2 \xi\big) \\
		&\quad\quad + 8 N_s^4 \big(-45 - 114 \xi + 16 \pi^2 \xi\big) - 
		128 N_s \big(-387 + 1335 \xi + 64 \pi^2 \xi\big) \\
		&\quad\quad - 64 N_s^2 \big(2415 - 576 \xi + 80 \pi^2 \xi\big) + 
		512 \big(5019 - 159 \xi + 128 \pi^2 \xi\big)
		\Big)
		\Big]
	\end{split}
\end{equation}
Here, we have defined
\begin{equation}
	\xi=\sqrt{\frac{N^2+4(N_s-4)^2+4N(28+5N_s)}{(8+N-2N_s)^2}}
\end{equation}
From the results obtained in Sec. \ref{sec:WCAsimpCusp}, we obtain the following structure constants in the Nambu-Jona Lasinio-Yukawa model and the Chiral Heisenberg model.\\
For the NJLY model, define
\begin{equation}
	\xi_{NJLY}=\sqrt{\frac{16+N(152+N)}{(4+N)^2}}
\end{equation}
We get
\begin{equation}
	\begin{split}
		C_{tt\mathcal{O}_1}^{(2)}=&-\frac{1}{150 \sqrt{5}\,(4+N)^3\,(16+N(152+N))}
		\left(
		\frac{1}{
			N\!\left(-1+\xi_{NJLY}\right)
			+4\!\left(1+\xi_{NJLY}\right)
		}
		\right)^{\!\frac{5}{2}}
		\pi
		\\[6pt]
		&\quad\times
		\Bigg[
		3N^7\!\left(-1+\xi_{NJLY}\right)
		+19267584\!\left(1+\xi_{NJLY}\right)
		\\[4pt]
		&\qquad
		+2N^6\!\left(
		-4617
		+4509\xi_{NJLY}
		-500\!\left(-1+\xi_{NJLY}\right)\pi^2
		\right)
		\\[4pt]
		&\qquad
		+2048N\!\left(
		27\!\left(6091+4523\xi_{NJLY}\right)
		+500\!\left(1+\xi_{NJLY}\right)\pi^2
		\right)
		\\[4pt]
		&\qquad
		-24N^5\!\left(
		70419
		-43761\xi_{NJLY}
		+500\!\left(-19+13\xi_{NJLY}\right)\pi^2
		\right)
		\\[4pt]
		&\qquad
		+1536N^2\!\left(
		924987
		+347493\xi_{NJLY}
		+500\!\left(19+13\xi_{NJLY}\right)\pi^2
		\right)
		\\[4pt]
		&\qquad
		-640N^4\!\left(
		88734
		-59133\xi_{NJLY}
		+50\!\left(-371+19\xi_{NJLY}\right)\pi^2
		\right)
		\\[4pt]
		&\qquad
		+1280N^3\!\left(
		-302721
		+197859\xi_{NJLY}
		+100\!\left(371+19\xi_{NJLY}\right)\pi^2
		\right)
		\Bigg]
	\end{split}
\end{equation}
For the chiral Heisenberg model, define
\begin{equation}
	\xi_{\chi H}=\sqrt{\frac{4+N(172+N)}{(2+N)^2}}
\end{equation}
We get
\begin{equation}
	\begin{split}
		C_{tt\mathcal{O}_1}^{(2)}=&-\frac{1}{726\sqrt{11}\,(2+N)^3\,(4+N(172+N))}
		\left(
		\frac{1}{
			N\!\left(-1+\xi_{\chi H}\right)
			+2\!\left(1+\xi_{\chi H}\right)
		}
		\right)^{\frac{5}{2}}
		\pi
		\\[6pt]
		&\quad\times
		\Bigg[
		-39N^7\!\left(-1+\xi_{\chi H}\right)
		+734208\!\left(1+\xi_{\chi H}\right)
		\\[4pt]
		&\qquad
		+N^6\!\left(
		9\!\left(53+311\xi_{\chi H}\right)
		-5324\!\left(-1+\xi_{\chi H}\right)\pi^2
		\right)
		\\[4pt]
		&\qquad
		+32N\!\left(
		3\!\left(615841+455233\xi_{\chi H}\right)
		+5324\!\left(1+\xi_{\chi H}\right)\pi^2
		\right)
		\\[4pt]
		&\qquad
		+6N^5\!\left(
		113571
		-177873\xi_{\chi H}
		-5324\!\left(-43+29\xi_{\chi H}\right)\pi^2
		\right)
		\\[4pt]
		&\qquad
		+48N^2\!\left(
		23618445
		+8192643\xi_{\chi H}
		+5324\!\left(43+29\xi_{\chi H}\right)\pi^2
		\right)
		\\[4pt]
		&\qquad
		+16N^4\!\left(
		18044163
		+8354526\xi_{\chi H}
		-2662\!\left(-1871+43\xi_{\chi H}\right)\pi^2
		\right)
		\\[4pt]
		&\qquad
		+16N^3\!\left(
		3\!\left(-45522671
		+9529717\xi_{\chi H}\right)
		+5324\!\left(1871+43\xi_{\chi H}\right)\pi^2
		\right)
		\Bigg]
	\end{split}
\end{equation}

\bibliography{refs}
\bibliographystyle{utphys}

\end{document}